%% file: main.tex
\pdfoutput=1
\documentclass[11pt]{article}
\input{preamble}
\input{template_core/generic_macros}
\input{macros}
\usepackage{gradient-text}
\renewcommand{\PaperShortTitle}{The $\kap\rhoPar^2=1$ Threshold}
\hypersetup{pdftitle={The kappa rho squared = 1 Threshold: Noise Breaks the Birthday Scale},pdfauthor={Mingda Wan, Liuming Xu}}
\begin{document}
% Optional 4:1 banner above the title; figures/banner.png replaces the placeholder when present.
\IfFileExists{figures/banner.png}{%
  \begin{center}\vspace*{-1.4em}\includegraphics[width=\textwidth]{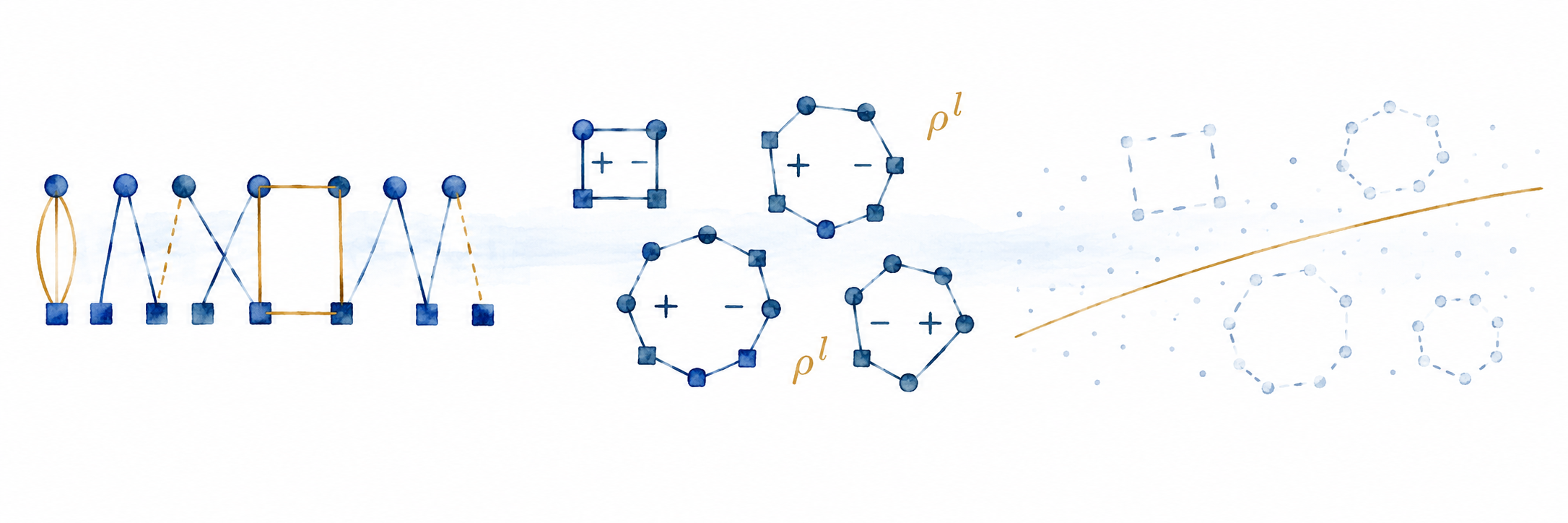}\end{center}\vspace{-0.8em}%
}{%
  \begin{center}\vspace*{-0.8em}\input{figures/banner-placeholder}\end{center}\vspace{-0.4em}%
}
% Two authors: one centered row of name / affiliation / email cells (template v1.5.0).
\PaperUseCenteredAuthors
    {\PaperCenteredAuthor{Mingda Wan}{Westlake University}{wanmingda@westlake.edu.cn}}
    {\PaperCenteredAuthor{Liuming Xu}{Independent Researcher}{no.2.cottonmill@gmail.com}}
    {}
\renewcommand{\PaperTitleBlockSep}{1.25em}
\PaperReferenceTitle
    {{\huge\bfseries
      \gradientRGB{The }{0,34,61}{74,118,154}$\kap\rhoPar^2=1$\gradientRGB{ Threshold}{74,118,154}{0,34,61}}\\[0.22em]{\large\mdseries\itshape Noise Breaks the Birthday Scale}}
    {\PaperAuthorBlock}
\PaperReferenceAbstract{\input{sections/abstract}}
% The contents occupy a page of their own; the main text starts after them.
\PaperContentsStretchtrue
\PaperPrintContents
\input{sections/introduction}
\input{sections/preliminaries}
\input{sections/results}
\input{sections/local}
\input{sections/experiments}
\input{sections/discussion}
\clearpage
{\small\setlength{\bibsep}{3pt}
\bibliographystyle{plainnat}
\bibliography{refs}}
\clearpage
\appendix
\crefalias{section}{appendix}
\crefalias{subsection}{appendix}
\input{sections/appendix}
\end{document}

%% file: template_core/generic_macros.tex
\DeclareMathOperator{\tr}{tr}

\DeclarePairedDelimiter{\abs}{\lvert}{\rvert}

\DeclarePairedDelimiterX{\inner}[2]{\langle}{\rangle}{#1,#2}

\newcommand{\E}{\mathbb{E}}
\newcommand{\Prob}{\mathbb{P}}
\newcommand{\ind}{\mathbf{1}}
\newcommand{\T}{^{\mathsf{T}}}

%% file: macros.tex
\newcommand{\Z}{\mathbb{Z}}
\newcommand{\ffact}[2]{(#1)_{#2}}
\newcommand{\YES}{\mathsf{YES}}
\newcommand{\NO}{\mathsf{NO}}
\newcommand{\Pyes}{\Prob_{\YES}}
\newcommand{\Pno}{\Prob_{\NO}}
\newcommand{\PH}{\Prob_{H}}
\newcommand{\ChiSq}{\chi^2}
\newcommand{\TV}{\mathsf{TV}}
\DeclareMathOperator{\Var}{Var}
\DeclareMathOperator{\Cov}{Cov}
\DeclareMathOperator{\Unif}{Unif}
\newcommand{\rhoPar}{\rho}
\newcommand{\lam}{\lambda}
\newcommand{\kap}{\kappa}
\newcommand{\degF}{\deg_F}
\newcommand{\crank}{\beta}
\newcommand{\Cyc}{\mathcal{C}}
\newcommand{\Col}{\mathrm{Col}}
\newcommand{\Trail}{\mathcal{T}}
\newcommand{\Bchi}{B_{\chi^2}}
\newcommand{\Ball}{B_H}
\newcommand{\distH}{\operatorname{dist}_H}

\definecolor{PaperDefinition}{HTML}{52645D}

%% file: figures/banner-placeholder.tex
% Shown only until figures/banner.png (4:1, >=2500px wide) is dropped in; see figures/banner-prompt.txt.
\begin{tikzpicture}[x=1cm,y=1cm]
  \shade[top color=PaperNavigationLight,bottom color=white,rounded corners=4pt] (0,0) rectangle (16.6,3.6);
  \draw[PaperRule,line width=.5pt,rounded corners=4pt] (0,0) rectangle (16.6,3.6);
  \draw[PaperGold,line width=1.0pt] (1.0,.75)--(15.6,.75);
  \node[font=\scriptsize\color{PaperMutedInk},align=center] at (8.3,2.15) {banner placeholder\\[2pt]{\tiny drop a 4:1 image at \texttt{figures/banner.png}; prompt in \texttt{figures/banner-prompt.txt}}};
\end{tikzpicture}%

%% file: sections/abstract.tex
We study testing for planted $\mathbb Z_2$ vertex labels on a union of $K$ independent uniformly random bipartite matchings of size $\lfloor\alpha n\rfloor$ between two $n$-vertex parts, each edge occurrence carrying a sign whose conditional mean is $\rhoPar\sigma_u\sigma_v$ under the planted model and uniform under the null. Marginalizing the likelihood ratio over the hidden signs imposes a mod-$2$ conservation law---open paths cancel and only Eulerian edge subsets survive---and the matching support gives every prescribed edge set an explicit exposure probability, making second moments exactly computable at every density. With $\kap=\alpha(K-1)$, centralized detection (full support and all labels observed) has a sharp threshold at $\kap\rhoPar^2=1$. Below it, for all $K\ge2$, $\alpha\in(0,1]$, and $\rhoPar\in[0,1]$, the likelihood ratio converges in law to an explicit Poisson product $W$ and $\ChiSq$ to the explicit constant $\Bchi=\Var(W)$, with the sharp $n$-uniform bound when $\alpha\le1/2$ or $K=2$; this fixes the exact asymptotic testing error, mutual contiguity for $\rhoPar<1$, and one-sided contiguity at $\rhoPar=1$. Detection is strong above and on the line: for $\kap\rhoPar^2>1$ a signed-cycle statistic of length $\Theta(\log\log n)$ has vanishing error in $O_K(n\log n\log\log n)$ time; on the line $\TV\to1$, the log of the truncated likelihood ratio is Gaussian on the $\sqrt{\log\log n}$ scale ($K\ge3$, $\rhoPar<1$), and $1+\ChiSq=\Theta(n^{1/4})$ when $K\ge3$ and $\alpha\le1/2$. We then hide the support: one query reveals all $K$ matching slots of a chosen vertex and their labels. Blind radius-$R$ probes require $\Omega_{\alpha,K,R}(n)$ roots when $\alpha\le1/2$. Adaptive neighbor queries are governed by a birthday mechanism with a sharp noise dependence: at $\rhoPar=1$ the complexity is $\Theta_{\alpha,K}(\sqrt n)$ ($K\ge3$, $\kap>1$); every fixed $\rhoPar\in(0,1)$ forces $\Omega_{K,\rhoPar}(\sqrt{n\log n})$ queries for constant advantage, with constant $c_{K,\rhoPar}=\Theta_K(\sqrt{\log(1/\rhoPar)/\log(e/(1-\rhoPar))})\to0$ as $\rhoPar\uparrow1$; and $K=2$ costs $\Theta(n)$ for every $\rhoPar>0$. Conversely, when $\kap\rhoPar^4>1$ a label-blind exploration harvesting vertex-disjoint short cycles detects with vanishing error in $n^{1/2+2c+\varepsilon}$ queries, where $c=\log(1/\rhoPar)/\log\kap<1/4$: sublinear---polynomially below the linear-query scale, though still above the birthday scale. For $\rhoPar=\rhoPar_n\uparrow1$, constant advantage costs $\Theta(\sqrt n)$ once $1-\rhoPar_n=O(1/\log n)$, whereas $(1-\rhoPar_n)\log n/\log(1/(1-\rhoPar_n))\to\infty$ forces $\omega(\sqrt n)$ queries. Noise thus breaks the birthday scale by a logarithm at every fixed noise level, yet above $\kap\rhoPar^4=1$ leaves the linear barrier broken; the sharp fixed-noise exponent for $K\ge3$ and any sublinear upper bound when $\kap\rhoPar^4\le1$ remain open.

%% file: sections/introduction.tex
\section{Introduction}
\label{sec:introduction}

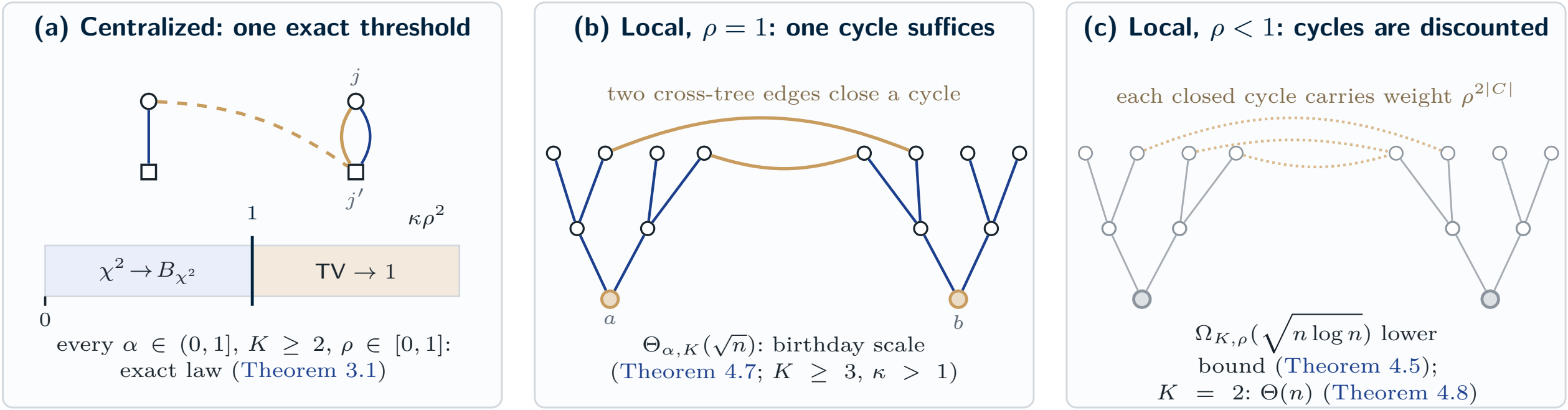
\begin{figure}[!htb]
  \centering
  \input{figures/thesis-map}
  \caption{The two halves of the paper in one picture. (a)~For centralized observers receiving the full support and all labels, the threshold is $\kap\rhoPar^2=1$: below it the law is explicit and the testing error stays bounded away from zero (\Cref{thm:sharp-subcritical}); above it a fixed-length signed-cycle test has arbitrarily small asymptotic error, and a slowly growing cycle length gives vanishing error (\Cref{thm:centralized-positive,cor:strong-detection-limit}). (b)~With hidden support and noiseless signs, two growing trees meet after $\Theta(\sqrt n)$ queries and the first closed cycle is already conclusive (\Cref{thm:adaptive-noiseless-upper}). (c)~With fixed noise $\rhoPar<1$, a cycle $C$ carries $\chi^2$-weight $\rhoPar^{2\abs C}$, so long cycles are discounted and the explorer must pay for many of them; \Cref{thm:adaptive-noisy-log-barrier} turns this into an $\Omega_{K,\rhoPar}(\sqrt{n\log n})$ lower bound, while $K=2$ costs $\Theta(n)$ (\Cref{thm:two-perfect-query}); when $\kap\rhoPar^4>1$, $n^{1/2+2c+\varepsilon}$ queries suffice (\Cref{thm:adaptive-noisy-upper}). Schematic, not to scale.}
  \label{fig:thesis}
\end{figure}

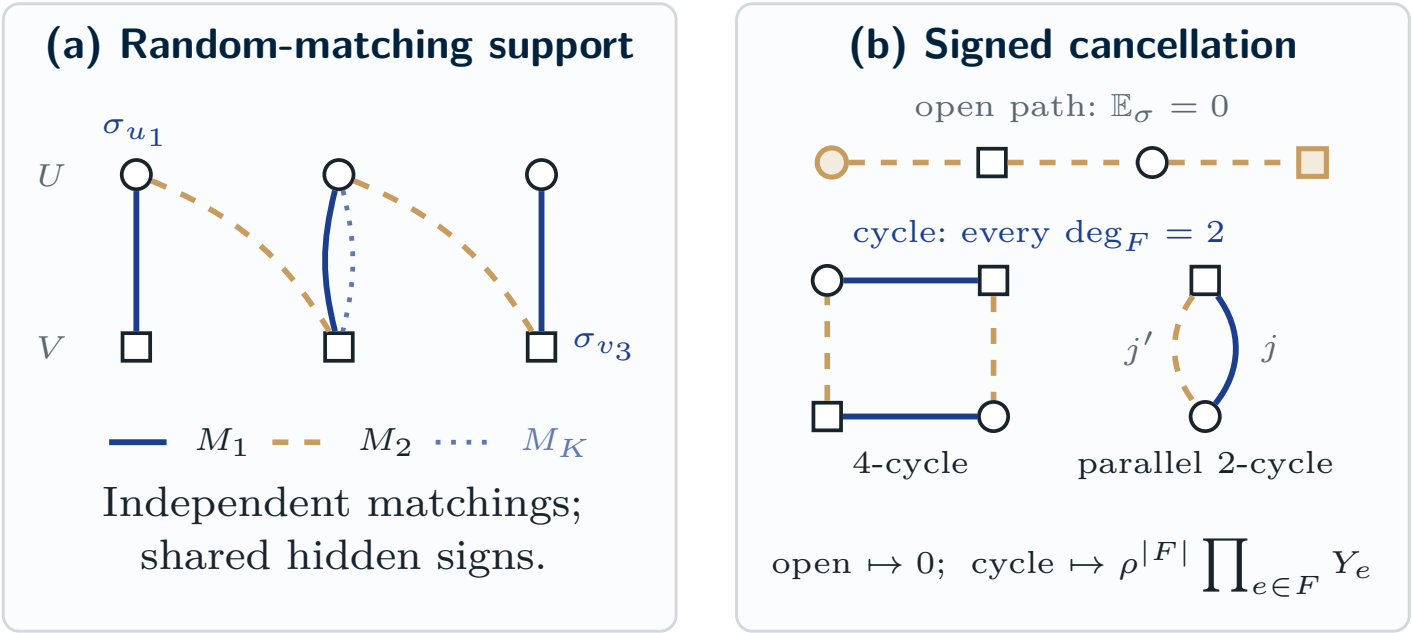
\begin{figure}[t]
  \centering
  \input{figures/eulerian-mechanism}
  \caption{Signed conservation in the binary model. Left: independent matching slots share hidden vertex signs. Right: an open path has odd-degree endpoints and cancels, whereas an Eulerian cycle survives with weight $\rho^{\abs F}\prod_{e\in F}Y_e$.}
  \label{fig:mechanism}
\end{figure}

We study a planted hypothesis-testing problem in which noisy pairwise observations of latent binary labels are supported on a random union of sparse bipartite matchings: the slot-labeled union of $K$ independent matchings, where each edge occurrence carries a noisy sign of the product of its endpoint labels. The model is related to censored binary synchronization and two-community block models \citep{ABBS14,HLM12}, but differs in that its observation support is generated by independent fixed-size matchings with visible layer labels. The fixed-size constraints imply a deterministic maximum degree $K$ and yield explicit falling-factorial exposure probabilities for prescribed slot-labeled edge sets; these properties enable the cycle enumeration and second-moment analysis developed below. \Cref{fig:thesis} previews the two halves---an exact centralized threshold and a noise-dependent local barrier---and \Cref{fig:mechanism} explains the signed-cancellation mechanism behind both.

Our starting point is the Fourier expansion of the conditional likelihood ratio. Averaging over the hidden Rademacher labels eliminates every edge subset with a nonempty odd-degree boundary, leaving precisely the Eulerian edge subsets: open paths and forests disappear, while cycles and their disjoint unions survive. The parity constraint is standard in high-temperature expansions; the model-specific challenge is to enumerate Eulerian subsets subject to the slot-wise matching constraints and to control their exact exposure probabilities. The resulting analysis connects a sharp centralized threshold to the information accessible to support-independent local probes.

\subsection{Model, access models, and contributions}
\label{sec:intro-results}

Let $U,V$ be disjoint vertex sets of size $n$. Fix $K\ge1$, $\alpha\in(0,1]$, $m:=\lfloor\alpha n\rfloor$, and $\rho\in[0,1]$. The support $H$ consists of $K$ independent uniformly random size-$m$ matchings $M_1,\dots,M_K\subseteq U\times V$. Edge occurrences are triples $(u,v,j)$, so two copies of $(u,v)$ in different slots form a parallel $2$-cycle. Under $\Pno$, all edge labels are independent uniform signs. Under $\Pyes$, hidden vertex signs $\sigma$ are uniform and $Y_{(u,v,j)}$ has conditional mean $\rho\sigma_u\sigma_v$. Put $\kap:=\alpha(K-1)$.

\begin{enumerate}[leftmargin=2.1em,itemsep=3pt,topsep=2pt]
  \item \textbf{Exact subcritical second moment and likelihood law (\Cref{thm:sharp-subcritical}).}
  Throughout $\kap\rhoPar^2<1$, for all $K\ge2$, $\alpha\in(0,1]$, and $\rhoPar\in[0,1]$, the joint $\ChiSq$-divergence converges to the explicit constant $\Bchi(\alpha,K,\rhoPar)$ and the likelihood ratio converges in law to a Poisson product $W$, which yields the exact asymptotic TV and a contiguity bifurcation at $\rhoPar=1$; no observer achieves vanishing testing error in this regime. The $n$-uniform bound $\ChiSq\le\Bchi$ holds whenever $\alpha\le1/2$ or $K=2$. The proof combines canonical closed-trail decompositions at $\alpha\le1/2$, a saddle-point and hypergeometric sampling inequality at dense regimes $\alpha\in(1/2,1]$, and an exact Eulerian-count identity at $K=2$ (\Cref{thm:perfect-two-matchings}). For two perfect matchings, no estimator achieves nonvanishing component-wise overlap when $\rhoPar<1$ (\Cref{thm:no-weak-recovery-two}).
  \item \textbf{Centralized supercritical detection (\Cref{thm:centralized-positive,cor:strong-detection-limit}).}
  When $\kap\rho^2>1$, fixed-length signed-cycle sums detect the planted model with arbitrarily small error, including perfect matchings with $K=3$. The signed-cycle statistic uses the full support and all labels. Bounded-degree enumeration is linear in $n$ for each fixed target error. An explicit $O(\log\log n)$ cycle-length schedule runs in $O_K(n\log n\log\log n)$ time with a polynomial-in-$\log n$ error rate.
  On the critical line, when $\kap\rhoPar^2=1$, \Cref{thm:critical-detection} gives $\ChiSq\to\infty$ and $\TV\to1$; \Cref{thm:critical-scale} gives a log-scale Gaussian limit for the truncated likelihood ratio, and \Cref{cor:critical-bracket} gives $1+\ChiSq=\Theta(n^{1/4})$ for $K\ge3$ and $\alpha\le1/2$.
  \item \textbf{Support-independent and adaptive local probes (\Cref{thm:vertex-probe,thm:adaptive-probe,thm:adaptive-noisy-log-barrier,thm:adaptive-noiseless-upper}).}
  Support-independent radius-$R$ probes have advantage $O_{\alpha,K,R}(s/n+s^2/n^2)$, so constant advantage requires linearly many roots. In the hidden-support adaptive neighbor-query model, forest indistinguishability gives advantage $O_K(q^2/n)$, a birthday-scale $\Omega_K(\sqrt n)$ barrier that is tight at the noiseless endpoint: at $\rhoPar=1$, a two-root BFS finds a signed cycle with constant probability after $O_{\alpha,K}(\sqrt n)$ queries ($K\ge3$, $\kap>1$). For every fixed $\rhoPar<1$, forest indistinguishability cannot go further: at $q\asymp\sqrt{n\log n}$ the birthday mechanism has already closed $\Theta(\log n)$ cycles, so the posterior second moment must be controlled on histories containing many cycles rather than avoided. Posterior-kernel estimates on girth- and cycle-rank-controlled histories therefore give $\Omega_{K,\rhoPar}(\sqrt{n\log n})$, which strictly separates noisy from noiseless exploration. In the reverse direction (\Cref{thm:adaptive-noisy-upper}), when $\kap\rhoPar^4>1$ a label-blind exploration with $n^{1/2+2c+\varepsilon}$ queries, $c=\log(1/\rhoPar)/\log\kap<1/4$, harvests $\asymp n^{2c+\varepsilon}$ vertex-disjoint cycles of length $O(\log n)$ and tests their signed products, achieving vanishing error: the linear barrier $O(n)$ is beaten by a polynomial factor (the exponent is still above the birthday scale), and \Cref{cor:noise-window} gives $\Theta(\sqrt n)$ as soon as $1-\rhoPar=O(1/\log n)$. This exponent is certifiably weaker than the two-root heuristic of \Cref{sec:two-root-heuristic}, which suggests $n^{1/(2-4c)}$; no sublinear upper bound is known for $\kap\rhoPar^4\le1$, so the logarithm is a certified barrier, not a conjectured tight rate. The partial-permutation representation additionally gives $\Theta(n)$ adaptive complexity for every $\rhoPar>0$ and every $\alpha\in(0,1]$ in the $K=2$ case.
\end{enumerate}

\paragraph{Two access models.}
The centralized results concern observers who see the entire support $H$ and all edge labels $Y$. The local-query results address a different access model in which $H$ is hidden and a query reveals all $K$ matching slots incident to a selected vertex, together with their labels. The local results are access bounds, not computational ones: for fixed $K\ge3$ and $0<\rhoPar<1$ we prove a lower bound of order $\sqrt{n\log n}$ and, when $\kap\rhoPar^4>1$, an upper bound of order $n^{1/2+2c+\varepsilon}$ with $c=\log(1/\rhoPar)/\log\kap$, but no matching upper bound in general.

\Cref{tab:regimes} collects the resulting phase picture and query barriers; the precise constants and parameter ranges are those of the statements cited in each entry. In panel~(b), $c=\log(1/\rhoPar)/\log\kap$ and $\varepsilon>0$ is arbitrary.

\begin{table}[t]
  \centering\footnotesize
  \setlength{\tabcolsep}{4pt}
  \caption{Summary of the phase picture and of the proved local-query barriers. In panel~(a), $\Bchi$ and $W$ are the constant and Poisson-product limit of \Cref{thm:sharp-subcritical}, which covers the whole subcritical row; $\Pyes\prec\Pno$ means $\Pno(A_n)\to0\Rightarrow\Pyes(A_n)\to0$; in the critical row, $\TV\to1$ and the failure of contiguity hold for all $K\ge2$ and $\alpha\in(0,1]$, while $1+\ChiSq=\Theta(n^{1/4})$$^{\dagger}$ requires $K\ge3$ and $\alpha\le1/2$. In the supercritical row, $\ChiSq\to\infty$ follows from $\TV\to1$ and $\ChiSq\ge4\TV^2$. In panel~(b), the blind row assumes $\alpha\le1/2$ and the adaptive rows cover every $\alpha\in(0,1]$.}
  \label{tab:regimes}
  \begin{tabular}{@{}llll@{}}
    \toprule
    \multicolumn{4}{@{}l}{\emph{(a) Centralized phase picture}} \\
    Regime & $\ChiSq(\Pyes\,\|\,\Pno)$ & $\TV(\Pyes,\Pno)$ & Contiguity \\
    \midrule
    $\kap\rhoPar^2<1$ & $\to\Bchi<\infty$ & $\to\tfrac12\E\abs{W-1}<1$ & mutual if $\rhoPar<1$; $\Pyes\prec\Pno$ if $\rhoPar=1$ \\
    $\kap\rhoPar^2=1$ & $1+\ChiSq=\Theta(n^{1/4})$\textsuperscript{$\dagger$} & $\to1$ & fails \\
    $\kap\rhoPar^2>1$ & $\to\infty$ & $\to1$ & fails \\
    \midrule
    \multicolumn{4}{@{}l}{\emph{(b) Known bounds on constant-advantage query complexity}} \\
    Access model & $K\ge3$, $\rhoPar<1$ & $K\ge3$, $\rhoPar=1$ ($\kap>1$) & $K=2$, $\rhoPar>0$ \\
    \midrule
    Blind radius-$R$ probes & $\Omega_{\alpha,K,R}(n)$ & $\Omega_{\alpha,K,R}(n)$ & $\Omega_{\alpha,R}(n)$ \\
    Hidden-support adaptive & \makecell[l]{$\Omega_{K,\rhoPar}(\sqrt{n\log n})$;\\$n^{1/2+2c+\varepsilon}$ if $\kap\rhoPar^4>1$} & $\Theta_{\alpha,K}(\sqrt n)$ & $\Theta(n)$ \\
    \bottomrule
  \end{tabular}
\end{table}

We now outline the proof architecture behind each entry.

\subsection{Proof techniques and the exponent landscape}
\label{sec:intro-overview}

\paragraph{Closed trails and cycle packings.}
Every realizable Eulerian set decomposes greedily into closed trails. Matching consistency makes consecutive slot labels a proper cyclic coloring, counted by $(K-1)^{2\ell}+K-1$. Distinct edge occurrences give dihedral orbits of size $2\ell$, and ordering the trails eliminates another factor $h!$. Matching exposure then exponentiates the single-trail generating function into $\Bchi$; for $\alpha\in(1/2,1]$ exposure loses submultiplicativity, and a hypergeometric sampling inequality $J_p(u)\ge\beta D(u)-\gamma D(p)$ recovers the same critical exponent $\kap\rhoPar^2\le1$.  For the matching lower bound, we keep only packs of vertex-disjoint simple cycles. Their joint factorial moments converge to those of independent Poisson variables, yielding $\exp(\sum_{\ell\ge1}\mu_\ell\rho^{4\ell})-1=\Bchi$, where $\mu_\ell$ is the asymptotic expected number of $2\ell$-cycles.

\paragraph{Signed cycles and the critical line.}
Above threshold, two distinct cycles sharing a vertex form a connected multigraph of cycle rank at least $2$, so their expected overlap contribution is $O(n^{-1})$; disjoint pairs factorize up to $1+O(n^{-1})$. This controls the signed-cycle variance and yields strong detection by fixed or slowly growing cycle lengths. On the critical line $\kap\rhoPar^2=1$ the short-cycle sum diverges logarithmically while disjoint cycle packings still control the null second moment, which gives $\TV\to1$, a log-scale Gaussian limit for the truncated likelihood ratio, and $1+\ChiSq=\Theta(n^{1/4})$ at low density (\Cref{thm:critical-detection,thm:critical-scale,cor:critical-bracket}). We also define a signed nonbacktracking operator whose gauge invariance and trace formula connect it to the cycle statistic (\Cref{prop:nonbacktracking}).

\paragraph{Local observability and posterior kernels.}
Local access changes the question from what the full support reveals to whether a sublinear observer can locate a cycle at all. For support-independent fixed-radius probes, a multi-source BFS forest separates within-tree cycles from cross-tree cycles. Counting contracted cycle witnesses gives $O(s/n+s^2/n^2)$. For hidden-support adaptive queries, sequential matching exposure gives an $O_K(q^2/n)$ cycle probability. For fixed $\rhoPar<1$, only cycle-rank-increasing rounds contribute to the transcript likelihood ratio. A weighted-kernel bound controls their posterior moments, while short-cycle and cycle-rank truncation yields the $\Omega(\sqrt{n\log n})$ barrier in \Cref{thm:adaptive-noisy-log-barrier}. At $\rhoPar=1$, two supercritical exploration trees supply a matching upper bound: a two-sided Galton--Watson coupling gives linear frontiers after $O(q)$ queries, and two cross-tree edges close a cycle with constant probability when $q=\Theta(\sqrt n)$. On any acyclic observation, the planted and null label laws coincide exactly. When $\kap\rhoPar^4>1$, the heuristic is certifiable up to the exponent: a skeleton of $\kap^d$ roots, each carrying a subtree of size $\kap^s\asymp\sqrt n$, yields $\asymp\kap^d$ vertex-disjoint cycles of length $O(s)$ with $\rhoPar^{-4s}\asymp n^{2c}$, so a signed-cycle test needs $\kap^d\gg n^{2c}\log n$ and $n^{1/2+2c+\varepsilon}$ queries (\Cref{thm:adaptive-noisy-upper}).

\subsection{Related work}
\label{sec:intro-related}

\paragraph{Planted partitions and signed synchronization.}
Censored block models established recovery transitions for binary node labels from censored edges \citep{ABBS14}; labelled stochastic block models provide closely related formulations \citep{HLM12,LMX15}. Spectral methods for censored and general sparse graphs are developed in \citet{SLKZ15,BLM15,SM22}. Our model replaces independent-edge randomness by layered fixed-size matchings, making slot coloring and exact matching exposure central to the analysis. Signed nonbacktracking eigenvectors also underpin recent robust community detection \citep{HopkinsHuaMohantyRajaramanSteurer2026}; our \Cref{prop:nonbacktracking} records the gauge and trace identities such a spectral approach would need.

\paragraph{Second moments, cycles, and contiguity.}
Signed-cycle statistics and Poisson-cycle limits are fundamental to sparse planted detection \citep{MNS15,BMNN16,Janson1995}; contiguity and non-reconstruction for planted partitions are studied by \citet{Banerjee2018}, and optimal hypothesis testing with growing degrees and sparse {Ising} alternatives by \citet{BanerjeeMa2017,MukherjeeMukherjeeYuan2017}; see also \citet{KWB22} for likelihood-ratio methods and \citet{MSS24} for recent work on weak recovery and hypothesis testing. The centralized threshold $\kap\rhoPar^2=1$ matches the Kesten--Stigum prediction for locally tree-like planted models \citep{MNS15,Janson1995,ChinMosselSohnWein2025}; rigorous implications of the low-degree heuristic for estimation and for contiguity are developed in \citet{SohnWein2025}, \citet{HsiehKaneKothariLiMohantyTiegel2026}, and \citet{Li2026}. At $\alpha=1$ the support is a slot-colored random $K$-regular bipartite multigraph, and our short-cycle projection is a planted analogue of the small-subgraph conditioning analysis of random regular graphs as unions of random perfect matchings \citep{RobinsonWormald1992,RobinsonWormald1994,MolloyRobalewskaRobinsonWormald1997}; the model also links to the random regular Ising and SBM literature \citep{BritoDumitriuGangulyHoffmanTran2016,BencsHuangLeeLiuRegts2026,PaliySohn2026} and to nonbacktracking spectra of random regular graphs \citep{ZhuZhu2027}, with zero-freeness and short-cycle fluctuations below the replica threshold analyzed by \citet{ChenWangZhang2026}; layered dependence of a similar kind arises in contextual multi-layer block models \citep{GongHuangLi2026}, and low-degree polynomial transitions for correlated stochastic block models are established by \citet{ChenDingGongLi2026}. The matching-specific contributions are the exact exposure combinatorics, the full-density sampling inequality, and the critical-line second-moment scaling. Likelihood-ratio cluster expansions for planted matching detection are developed by \citet{WeeMao2025}, with multi-view and Bayesian posterior extensions in \citet{WeeYangFanMao2026,FanWeeYang2026}; their model plants a matching in an Erd\H{o}s--R\'enyi graph rather than vertex signs on a union of matchings, but the cycle/cluster-expansion methodology is analogous. Planted-star detection in sparse Erd\H{o}s--R\'enyi graphs, with exact total-variation windows, is analyzed by \citet{NarangPerkinsWee2026}; our layers are fixed-size matchings rather than Erd\H{o}s--R\'enyi graphs, and the planted object is a global spin assignment rather than a planted subgraph. \Cref{thm:subcritical} uses matching-specific trail counting to obtain an $n$-uniform bound, while \Cref{thm:subcritical-limit} closes its asymptotic constant using disjoint cycle packings. The comparison between cycle statistics and spectral thresholds also arises for smooth-kernel random geometric graphs \citep{MaoWuXu2026}, and log-likelihood-ratio asymptotics at critical thresholds of related random-graph models are analyzed by \citet{MaoWee2026}; there the critical log-likelihood ratio is Gaussian with bounded variance on a dense random geometric graph, whereas \Cref{thm:critical-scale} sits on a sparse critical line with diverging variance $\tfrac12\log L_n=\Theta(\log\log n)$, so the mechanisms differ.

\paragraph{Bounded-degree local queries.}
Cycle-exposure and birthday-query arguments are classical in bounded-degree property testing \citep{GR02}; the birthday mechanism is that of the bounded-degree bipartiteness testers of \citet{GR99,KaufmanKrivelevichRon2004}, where an odd cycle plays the role of a negative cycle in our noiseless model; \citet{FeiRubinfeld2026} improve the random-walk tester of \citet{GR99} from $O(\sqrt{n\log n})$ walks of length $O(\log^6 n)$ to $O(\sqrt n)$ walks of length $O(\log n)$, a known-graph cost of $O(\sqrt n\log n)$, via a Goemans--Williamson SDP analysis; tolerant bipartiteness testing in the adjacency-list model is studied by \citet{Yoshida2026}, whose tester separates graphs $\varepsilon$-close to bipartite from those a constant fraction away under a tolerance condition of the form $\varepsilon\log n\le c\lambda^2$, so the constant violation rate $(1-\rhoPar)/2$ of our fixed-noise model lies outside its range, and the near-noiseless scale $\rhoPar(n)\to1$ is a natural open comparison; multi-pass streaming space lower bounds for constraint problems with a similar logarithmic-round structure are proved by \citet{FeiMinzerWang2026}, correlation testing through bounded-degree motifs and under graph sampling is studied by \citet{HuangYang2025,HuangYang2026}, and online and low-degree algorithms for induced matchings in random graphs by \citet{DhawanKizildagMaitraMaoWee2026}. Our noiseless upper bound instead uses adaptive breadth-first exposure of a locally tree-like random matching union, revealing all $K$ slots of each explored vertex at once, so its total cost is a genuine $\Theta(\sqrt n)$; our lower bound shows that fixed noise $\rhoPar<1$ changes that birthday scale. Sublinear clustering oracles for signed graphs \citep{NeumannPeng2022} query a visible signed graph for balanced structure. In the quantum query model, \citet{KayalSenSzabo2026} prove $\widetilde\Omega(N^{1/3})$ lower bounds for bipartiteness and expansion testing in the bounded-degree graph model, routing the bipartiteness bound through signed-graph balancedness and cancelling forest monomials in the acceptance gap; their setting is quantum and noiseless on an explicit graph, whereas our forest indistinguishability is classical, noisy, and sits on a hidden support. The classical moment-matching mechanism behind such forest cancellation is lifted to the quantum query model in general form by \citet{KayalMagniezSenSzabo2026}. Signed-graph property testing with neighbor and sign queries is studied by \citet{AdriaensApers2021} for balance and clusterability; our negative-cycle certificate is the noisy, hidden-support analogue of a signed triangle. Our birthday-bound statement applies the same forest-indistinguishability mechanism to hidden-support layered matchings. The fixed-noise improvement further uses sequential posterior moments and weighted-kernel reductions to retain the signal decay of long cycles. The separate support-independent probe model instead requires a contracted-cycle analysis. Query-limited planted detection with sublinear-time low-degree algorithms is studied by \citet{MardiaVerchandWein2024}, and adaptive probing for planted cliques by \citet{RaczSchiffer2019}; their queries inspect edges or cliques rather than neighborhoods of a hidden matching support. Information-theoretic limits for query-based planted subgraph detection under non-adaptive edge queries are established by \citet{Huleihel2026}; our adaptive lower bound instead follows from weighted-kernel posterior moments on the hidden support. Exact community recovery with neighborhood oracles in logarithmic-degree stochastic block models is studied by \citet{BasuMukherjeeOettershagenThejaswi2026}, which needs $\Theta(n)$ queries, as does noisy-oracle clustering \citep{MazumdarSaha2017,PengZhang2021}; our task is instead sublinear detection on a bounded-degree hidden union of matchings, and our lower bounds separate noisy from noiseless exploration.

\paragraph{Organization.}
\Cref{sec:preliminaries} defines the model and derives the exact Eulerian expansion. \Cref{sec:results} treats centralized detection, where the full support and all labels are observed, regime by regime: the subcritical law (\Cref{sec:subcritical}) together with its proof architecture (\Cref{sec:subcritical-modules}), two matchings (\Cref{sec:two-matchings}), supercritical signed-cycle detection (\Cref{sec:positive}), and the critical line (\Cref{sec:critical}). \Cref{sec:local} turns to hidden support and asks how much a local observer must explore: blind probes (\Cref{sec:blind-probes}), the adaptive birthday barrier (\Cref{sec:adaptive-birthday}), the fixed-noise logarithmic barrier (\Cref{sec:adaptive-noisy}), a sublinear adaptive detector when $\kap\rhoPar^4>1$ (\Cref{sec:adaptive-noisy-upper}), the tight endpoint complexities and the vanishing-noise window (\Cref{sec:adaptive-endpoints}), and the certified-versus-heuristic exponent landscape (\Cref{sec:two-root-heuristic}). \Cref{sec:experiments} presents finite-scale diagnostics and \Cref{sec:discussion} states open problems; complete proofs appear in \Cref{app:deferred-proofs}, grouped so that each subsection serves one statement of the main text.

%% file: figures/thesis-map.tex
\begin{tikzpicture}[
    x=1cm,y=1cm,>=Latex,font=\scriptsize,
    panel/.style={rounded corners=3pt,draw=PaperRule,line width=.55pt},
    hdr/.style={font=\scriptsize\PaperHeadingFont\bfseries\color{PaperAccentDark}},
    unode/.style={circle,draw=PaperInk,fill=white,inner sep=1.2pt,minimum size=4.6pt,line width=.65pt},
    vnode/.style={rectangle,draw=PaperInk,fill=white,inner sep=1.2pt,minimum size=4.4pt,line width=.65pt},
    root/.style={circle,draw=PaperGold,fill=PaperGold!35,inner sep=1.2pt,minimum size=5pt,line width=.9pt},
    tnode/.style={circle,draw=PaperInk,fill=white,inner sep=1pt,minimum size=4pt,line width=.6pt},
    fnode/.style={circle,draw=PaperMutedInk!70,fill=white,inner sep=1pt,minimum size=4pt,line width=.5pt},
    enav/.style={draw=PaperNavigation,line width=.8pt},
    egold/.style={draw=PaperGold,line width=1.0pt},
    efaded/.style={draw=PaperMutedInk!55,line width=.55pt},
    efade/.style={draw=PaperGold!70,line width=.8pt,densely dotted},
    slot/.style={font=\tiny\color{PaperMutedInk}},
    note/.style={font=\fontsize{6.5pt}{7.6pt}\selectfont\color{PaperInk}},
    tag/.style={font=\fontsize{6.5pt}{7.6pt}\selectfont\color{PaperInk},align=center,text width=4.9cm},
]
% ---------- (a) Centralized: one exact threshold ----------
\draw[panel,fill=PaperNavigationLight!18] (0,0) rectangle (5.3,4.3);
\node[hdr] at (2.65,4.02) {(a) Centralized: one exact threshold};
\node[unode] (ua) at (1.55,3.25) {}; \node[vnode] (va) at (1.55,2.5) {};
\node[unode] (ub) at (3.75,3.25) {}; \node[vnode] (vb) at (3.75,2.5) {};
\draw[enav] (ua)--(va);
\draw[egold,dashed] (ua) to[bend left=16] (vb);
\draw[enav] (ub) to[bend left=34] (vb);
\draw[egold] (ub) to[bend right=34] (vb);
\node[slot,above=1pt] at (ub) {$j$}; \node[slot,below=1pt] at (vb) {$j'$};
\fill[PaperNavigationLight] (.45,1.18) rectangle (2.65,1.72);
\fill[PaperGold!22] (2.65,1.18) rectangle (4.85,1.72);
\draw[PaperRule,line width=.5pt] (.45,1.18) rectangle (4.85,1.72);
\draw[PaperInk,line width=.7pt] (.45,1.08)--(.45,1.18) node[below=1pt,font=\tiny] {$0$};
\draw[PaperAccentDark,line width=.9pt] (2.65,1.08)--(2.65,1.82) node[above=1pt,font=\tiny\bfseries] {$1$};
\node[note] at (1.55,1.45) {$\ChiSq\!\to\!\Bchi$};
\node[note] at (3.75,1.45) {$\TV\to1$};
\node[note,anchor=east] at (4.85,2.02) {$\kap\rhoPar^2$};
\node[tag] at (2.65,.52) {every $\alpha\in(0,1]$, $K\ge2$, $\rhoPar\in[0,1]$:\\exact law (\Cref{thm:sharp-subcritical})};

% ---------- (b) Local, noiseless: close one cycle ----------
\draw[panel,fill=PaperNavigationLight!18] (5.65,0) rectangle (10.95,4.3);
\node[hdr] at (8.3,4.02) {(b) Local, $\rhoPar=1$: one cycle suffices};
\node[root] (ra) at (6.45,1.15) {}; \node[root] (rb) at (10.15,1.15) {};
\node[slot,below=1pt] at (ra) {$a$}; \node[slot,below=1pt] at (rb) {$b$};
\node[tnode] (a1) at (6.1,1.9) {}; \node[tnode] (a2) at (6.85,1.9) {};
\node[tnode] (a3) at (5.85,2.7) {}; \node[tnode] (a4) at (6.4,2.7) {}; \node[tnode] (a5) at (6.95,2.7) {}; \node[tnode] (a6) at (7.45,2.7) {};
\draw[enav] (ra)--(a1) (ra)--(a2) (a1)--(a3) (a1)--(a4) (a2)--(a5) (a2)--(a6);
\node[tnode] (b1) at (9.75,1.9) {}; \node[tnode] (b2) at (10.5,1.9) {};
\node[tnode] (b3) at (9.15,2.7) {}; \node[tnode] (b4) at (9.7,2.7) {}; \node[tnode] (b5) at (10.25,2.7) {}; \node[tnode] (b6) at (10.8,2.7) {};
\draw[enav] (rb)--(b1) (rb)--(b2) (b1)--(b3) (b1)--(b4) (b2)--(b5) (b2)--(b6);
\draw[egold] (a6) to[bend right=18] (b3);
\draw[egold] (a4) to[out=22,in=158] (b4);
\node[note,text=PaperGold!60!PaperInk] at (8.3,3.32) {two cross-tree edges close a cycle};
\node[tag] at (8.3,.52) {$\Theta_{\alpha,K}(\sqrt n)$: birthday scale\\(\Cref{thm:adaptive-noiseless-upper}; $K\ge3$, $\kap>1$)};

% ---------- (c) Local, noisy: cycles are discounted ----------
\draw[panel,fill=PaperNavigationLight!18] (11.3,0) rectangle (16.6,4.3);
\node[hdr] at (13.95,4.02) {(c) Local, $\rhoPar<1$: cycles are discounted};
\node[root,draw=PaperMutedInk!70,fill=PaperMutedInk!20] (ra) at (12.1,1.15) {}; \node[root,draw=PaperMutedInk!70,fill=PaperMutedInk!20] (rb) at (15.8,1.15) {};
\node[tnode,draw=PaperMutedInk!70] (a1) at (11.75,1.9) {}; \node[tnode,draw=PaperMutedInk!70] (a2) at (12.5,1.9) {};
\node[fnode] (a3) at (11.5,2.7) {}; \node[fnode] (a4) at (12.05,2.7) {}; \node[fnode] (a5) at (12.6,2.7) {}; \node[fnode] (a6) at (13.1,2.7) {};
\draw[efaded] (ra)--(a1) (ra)--(a2) (a1)--(a3) (a1)--(a4) (a2)--(a5) (a2)--(a6);
\node[tnode,draw=PaperMutedInk!70] (b1) at (15.4,1.9) {}; \node[tnode,draw=PaperMutedInk!70] (b2) at (16.15,1.9) {};
\node[fnode] (b3) at (14.8,2.7) {}; \node[fnode] (b4) at (15.35,2.7) {}; \node[fnode] (b5) at (15.9,2.7) {}; \node[fnode] (b6) at (16.45,2.7) {};
\draw[efaded] (rb)--(b1) (rb)--(b2) (b1)--(b3) (b1)--(b4) (b2)--(b5) (b2)--(b6);
\draw[efade] (a6) to[bend right=16] (b3);
\draw[efade] (a4) to[out=22,in=158] (b4);
\draw[efade] (a5) to[bend left=12] (b3);
\node[note,text=PaperGold!60!PaperInk] at (13.95,3.32) {each closed cycle carries weight $\rhoPar^{2\abs C}$};
\node[tag] at (13.95,.52) {$\Omega_{K,\rhoPar}(\sqrt{n\log n})$ lower bound (\Cref{thm:adaptive-noisy-log-barrier});\\$K=2$: $\Theta(n)$ (\Cref{thm:two-perfect-query})};
\end{tikzpicture}

%% file: figures/eulerian-mechanism.tex
\begin{tikzpicture}[
    x=1cm,y=1cm,>=Latex,font=\scriptsize,
    panel/.style={rounded corners=3pt,draw=PaperRule,line width=.55pt},
    hdr/.style={font=\scriptsize\PaperHeadingFont\bfseries\color{PaperAccentDark}},
    unode/.style={circle,draw=PaperInk,fill=white,inner sep=1.5pt,minimum size=5.5pt,line width=.7pt},
    vnode/.style={rectangle,draw=PaperInk,fill=white,inner sep=1.5pt,minimum size=5.2pt,line width=.7pt},
    goldnode/.style={draw=PaperGold,fill=PaperGold!20,line width=.95pt},
    enav/.style={draw=PaperNavigation,line width=1.1pt},
    egold/.style={draw=PaperGold,line width=1.05pt,dashed},
    slot/.style={font=\tiny\color{PaperMutedInk}},
    note/.style={font=\tiny\color{PaperInk}},
    foot/.style={anchor=south,align=center,text width=4.05cm,font=\scriptsize\color{PaperInk}}
]
% (a) Slot-labeled support.
\draw[panel,fill=PaperNavigationLight!20] (0,0) rectangle (4.45,4.15);
\node[hdr] at (2.225,3.86) {(a) Random-matching support};
\node[slot] at (.32,3.02) {$U$};
\node[slot] at (.32,1.88) {$V$};
\foreach \x/\name in {.88/a,2.22/b,3.56/c}{
  \node[unode] (u\name) at (\x,3.02) {};
  \node[vnode] (v\name) at (\x,1.88) {};
}
\node[font=\tiny\color{PaperNavigation},above=1.5pt] at (ua) {$\sigma_{u_1}$};
\node[font=\tiny\color{PaperNavigation},right=2pt] at (vc) {$\sigma_{v_3}$};
\draw[enav] (ua)--(va) (uc)--(vc);
\draw[enav] (ub) to[bend right=14] (vb);
\draw[egold] (ua) to[bend left=18] (vb);
\draw[egold] (ub) to[bend left=18] (vc);
\draw[PaperNavigation!70,line width=.9pt,dotted] (ub) to[bend left=14] (vb);
\draw[enav] (.70,1.25)--(1.08,1.25) node[note,right=1pt] {$M_1$};
\draw[egold] (1.78,1.25)--(2.16,1.25) node[note,right=1pt] {$M_2$};
\draw[PaperNavigation!70,line width=.9pt,dotted] (2.86,1.25)--(3.24,1.25) node[note,right=1pt] {$M_K$};
\node[foot] at (2.225,.22) {Independent matchings; shared hidden signs.};

% (b) Open path cancels; Eulerian cycle survives.
\draw[panel,fill=PaperNavigationLight!20] (4.85,0) rectangle (9.30,4.15);
\node[hdr] at (7.075,3.86) {(b) Signed cancellation};
\node[unode,goldnode] (p1) at (5.48,3.10) {};
\node[vnode] (p2) at (6.54,3.10) {};
\node[unode] (p3) at (7.60,3.10) {};
\node[vnode,goldnode] (p4) at (8.66,3.10) {};
\draw[egold] (p1)--(p2)--(p3)--(p4);
\node[slot,above=2pt] at (7.07,3.16) {open path: $\E_\sigma=0$};
\node[unode] (c1) at (5.45,2.32) {};
\node[vnode] (c2) at (6.55,2.32) {};
\node[unode] (c3) at (6.55,1.42) {};
\node[vnode] (c4) at (5.45,1.42) {};
\draw[enav] (c1)--(c2) (c3)--(c4);
\draw[egold] (c2)--(c3) (c4)--(c1);
\node[vnode] (d1) at (7.95,2.32) {};
\node[unode] (d2) at (7.95,1.42) {};
\draw[enav] (d1) to[bend left=38] (d2);
\draw[egold] (d1) to[bend right=38] (d2);
\node[slot] at (8.38,1.87) {$j$};
\node[slot] at (7.52,1.87) {$j'$};
\node[note,text=PaperNavigation] at (6.85,2.62) {cycle: every $\degF=2$};
\node[note] at (6.00,1.10) {$4$-cycle};
\node[note] at (7.95,1.10) {parallel $2$-cycle};
\node[note] at (7.075,.42) {open $\mapsto0$;\; cycle $\mapsto\rhoPar^{\abs F}\prod_{e\in F}Y_e$};
\end{tikzpicture}

%% file: sections/preliminaries.tex
\section{Model, exposure bounds, and the exact Eulerian expansion}
\label{sec:preliminaries}

We formalize the binary pair observation model on a slot-labeled union of random bipartite matchings and derive the signed likelihood expansion that underpins the paper. Retaining the slot index as part of every edge occurrence is essential: two copies of the same vertex pair in distinct slots form a genuine length-$2$ cycle whose labels carry planted correlation.

\subsection{The layered matching model and signed observations}
\label{sec:model}

\paragraph{Standing conventions.}
For $a \in \Z_{\ge 1}$, write $[a] := \{1, \dots, a\}$. For $a, b \in \Z_{\ge 0}$, the falling factorial is $\ffact{a}{b} := \prod_{i=0}^{b-1}(a - i)$, with $\ffact{a}{0} := 1$ and $\ffact{a}{b} := 0$ whenever $b > a$. For probability distributions $P, Q$ on a finite space $\Omega$ with $P \ll Q$, define
\[
  \TV(P, Q) := \frac{1}{2}\sum_{\omega \in \Omega} \abs{P(\omega) - Q(\omega)} = \sup_{A \subseteq \Omega}\bigl(P(A) - Q(A)\bigr),
  \qquad
  \ChiSq(P \,\|\, Q) := \E_Q\!\left[\left(\frac{P}{Q}\right)^2\right] - 1.
\]
A \emph{forest} means an acyclic multigraph: it contains neither a self-loop nor a cycle, including a length-$2$ cycle formed by parallel edge occurrences. The conditional label laws and likelihood ratio $L_H$ are defined by the same product formula for every finite slot-labeled bipartite multigraph $H$, not only for the random support in \Cref{def:matching-support}.
Subscripted asymptotic notation such as $O_{\alpha, K, \ell}(\cdot)$ and $\Omega_{\alpha,K}(\cdot)$ hides positive constants depending only on the listed parameters, independent of $n$. Unless stated otherwise, all limits are taken as $n\to\infty$ with $K$, $\alpha$, and $\rhoPar$ (and the probe radius $R$, where applicable) fixed; no uniformity in these parameters is claimed.

\begin{definition}[Slot-labeled bipartite matching support and binary pair observation model]
\label{def:matching-support}
Fix integers $n, K \ge 1$, a matching density $\alpha \in (0, 1]$, and an edge correlation $\rhoPar \in [0, 1]$. Put $m := \lfloor \alpha n \rfloor$ (so $0 \le m \le n$), $\lam := K\alpha$, and $\kap := \alpha(K - 1)$. Let $U$ and $V$ be disjoint vertex sets with $\abs{U} = \abs{V} = n$.
\begin{enumerate}[label=\textup{(\alph*)}]
  \item \textbf{Random support.} For each slot $j \in [K]$, draw an independent uniformly random matching $M_j \subseteq U \times V$ of size $m$. Define
  \[
    E(H) := \{(u, v, j) \in U \times V \times [K] : (u, v) \in M_j\},
  \]
  and call $H := (U \cup V, E(H))$ the \emph{slot-labeled bipartite matching support}. Denote its law by $\PH$. Two occurrences of the same pair $(u, v)$ in distinct slots are distinct elements of $E(H)$ forming a length-$2$ cycle.
  \item \textbf{Conditional label laws.} Conditional on $H$, edge labels $Y = (Y_e)_{e \in E(H)} \in \{-1, +1\}^{E(H)}$ are generated under two hypotheses:
  \begin{itemize}
    \item Under $\Pno(\cdot \mid H)$, the signs $(Y_e)_{e \in E(H)}$ are i.i.d.\ $\Unif(\{-1, +1\})$.
    \item Under $\Pyes(\cdot \mid H)$, draw $\sigma \sim \Unif(\{-1, +1\}^{U \cup V})$; conditional on $(\sigma, H)$, draw $(Y_e)_{e \in E(H)}$ independently with $\Pyes(Y_{(u,v,j)} = y \mid \sigma, H) = \frac{1}{2}(1 + \rhoPar y \sigma_u \sigma_v)$ for $y \in \{-1, +1\}$.
  \end{itemize}
  Write $\Pyes, \Pno$ for the joint laws of $(H, Y)$, sharing marginal $\PH$.
\end{enumerate}
\end{definition}

Averaging over the hidden signs leaves only edge subsets of even degree, and the next definition records the counting function that every second-moment estimate uses.

\begin{definition}[Eulerian edge sets and counting function]
\label{def:eulerian}
Let $n, K \ge 1$ and let $H = (U \cup V, E(H))$ be a slot-labeled bipartite multigraph on disjoint $n$-vertex parts $U, V$ with $E(H) \subseteq U \times V \times [K]$ as in \Cref{def:matching-support}.
\begin{enumerate}[label=\textup{(\alph*)}]
  \item For any $F \subseteq E(H)$ and $w \in U \cup V$, let $\degF(w) := \abs{\{e \in F : w \text{ is incident to } e\}}$. We call $F$ \emph{Eulerian} if $\degF(w)$ is even for every $w \in U \cup V$.
  \item For every integer $p \ge 0$, define
  \[
    N_p(H) := \bigl|\{F \subseteq E(H) : \abs{F} = p \text{ and } F \text{ is Eulerian}\}\bigr|.
  \]
\end{enumerate}
Because $H$ is bipartite, every Eulerian $F$ satisfies $\abs{F} = \sum_{u \in U} \degF(u) \equiv 0 \pmod{2}$; hence $N_p(H) = 0$ for every odd $p \ge 1$.
\end{definition}

The two definitions above fix the observation model and the combinatorial objects that its likelihood expansion produces.

\subsection{Matching exposure and the exact Eulerian expansion}
\label{sec:expansion}

Every second-moment bound in \Cref{sec:results,sec:local} sums over Eulerian edge sets, each weighted by the probability that $H$ contains it; the next lemma computes that exposure probability exactly and records the crude uniform bound that suffices at density $\alpha\le1/2$.

\needspace{12\baselineskip}
\begin{restatable}[Matching exposure probability]{lemma}{MatchingExposure}
\label{lem:matching-exposure}
Fix integers $n, K \ge 1$, $\alpha \in (0, 1]$, and $m := \lfloor \alpha n \rfloor$, and let $H \sim \PH$ as in \Cref{def:matching-support}. Let $F \subseteq U \times V \times [K]$ be finite, and for each $j \in [K]$ put $F_j := \{(u, v) : (u, v, j) \in F\}$ and $d_j := \abs{F_j}$.
\begin{enumerate}[label=\textup{(\alph*)}]
  \item If the pairs in every $F_j$ are pairwise vertex-disjoint and $d_j \le m$, then
  \[
    \PH\bigl(F \subseteq E(H)\bigr) = \prod_{j=1}^K \frac{\ffact{m}{d_j}}{\ffact{n}{d_j}^2}.
  \]
  Otherwise, $\PH(F \subseteq E(H)) = 0$.
  \item If $\alpha\le1/2$, then in all cases $\PH(F \subseteq E(H)) \le (\alpha/n)^{\abs{F}}$.
\end{enumerate}
\end{restatable}

\begin{proof}[Proof sketch]
Slot independence gives a product over $j$. The exact ratio counts matchings containing $d_j$ prescribed disjoint pairs. For~(b), $(m-i)/(n-i)^2\le m/n^2\le\alpha/n$ for $0\le i<m$ because $m\le n/2$; multiplying proves the bound. The counting display is in \Cref{app:deferred-proofs}.
\end{proof}

Exposure controls how often a prescribed Eulerian set occurs in $H$. Which sets survive averaging over the hidden signs is a separate question, and the next lemma answers it: the likelihood ratio is supported on Eulerian sets, the conditional $\ChiSq$ divergence is their fourth-moment sum, and marginalizing to a subgraph simply restricts the expansion to it.

\begin{restatable}[Exact signed likelihood expansion and subset marginalization]{lemma}{ExactExpansion}
\label{lem:exact-expansion}
Fix integers $n, K \ge 1$, $\alpha \in (0, 1]$, and $\rhoPar \in [0, 1]$, and let $(H,Y)$ follow \Cref{def:matching-support}. For fixed $H$ and $Y$, let $L_H(Y) := \Pyes(Y \mid H)/\Pno(Y \mid H)$. Then:
\begin{enumerate}[label=\textup{(\alph*)}]
  \item \textbf{Eulerian expansion.}
  \[
    L_H(Y) = \sum_{\substack{F \subseteq E(H) \\ F \text{ Eulerian}}} \rhoPar^{\abs{F}} \prod_{e \in F} Y_e.
  \]
  \item \textbf{Conditional $\ChiSq$ divergence.} With $N_{2k}(H)$ as in \Cref{def:eulerian},
  \[
    \ChiSq\bigl(\Pyes(\cdot \mid H) \,\|\, \Pno(\cdot \mid H)\bigr)
    = \E_{\NO}\bigl[L_H(Y)^2 \mid H\bigr] - 1
    = \sum_{k \ge 1} \rhoPar^{4k} N_{2k}(H).
  \]
  \item \textbf{Subset marginalization.} For every $E' \subseteq E(H)$ with $H' := (U \cup V,E')$ and $Y_{E'} := (Y_e)_{e \in E'}$,
  \[
    \frac{\Pyes(Y_{E'} \mid H)}{\Pno(Y_{E'} \mid H)}
    = \E_{\NO}\bigl[L_H(Y) \mid H,Y_{E'}\bigr]
    = \sum_{\substack{F \subseteq E' \\ F \text{ Eulerian}}}\rhoPar^{\abs{F}}\prod_{e \in F}Y_e
    = L_{H'}(Y_{E'}).
  \]
  In particular, if $H'$ is a forest, then $\Pyes(Y_{E'} \mid H) = \Pno(Y_{E'} \mid H)$.
\end{enumerate}
\end{restatable}

\begin{proof}[Proof sketch]
Expand $\E_\sigma[\prod_e(1+\rhoPar Y_e\sigma_u\sigma_v)]$. Independent Rademacher signs leave exactly the subsets with even degree at every vertex, proving~(a). Orthonormality under the null gives~(b), and averaging out unrevealed uniform labels kills every $F\not\subseteq E'$, proving~(c). A forest admits only the empty Eulerian subset. The full termwise calculation is in \Cref{app:deferred-proofs}.
\end{proof}

The vanishing of open paths in part~(a) is worth isolating: it is what keeps the local probes in \Cref{sec:local} blind until a cycle is closed.

\begin{remark}[Paths vanish under hidden-sign averaging]
\label{rmk:paths-disappear}
An unaveraged (termwise) Fourier expansion retains nonbacktracking paths because their endpoints carry nonzero weight before averaging over $\sigma$. Signed averaging imposes a mod-$2$ conservation law at every vertex: any open path has two odd-degree endpoints and cancels in \Cref{lem:exact-expansion}(a). The minimal surviving configurations are cycles, beginning with length-$2$ parallel-edge cycles across distinct slots.
\end{remark}

%% file: sections/results.tex
\section{Centralized detection: a sharp threshold at $\kap\rhoPar^2=1$}
\label{sec:results}

\begin{figure}[!htb]
  \centering
  \input{figures/regime-map}
  \caption{The $(\alpha,\rhoPar)$ plane for $K=4$ (schematic, $\kap=3\alpha$). Centralized strong detection changes at $\kap\rhoPar^2=1$ (\Cref{thm:sharp-subcritical,thm:centralized-positive}); the sharp $n$-uniform bound $\ChiSq\le\Bchi$ is proved on the deep-gold region ($\alpha\le\tfrac12$ and $\kap\rhoPar^2<1$; also for $K=2$; \Cref{thm:sharp-subcritical,thm:perfect-three-matchings}), and the $e$-scaled bound on the light-gold region ($\alpha>\tfrac12$ and $e\kap\rhoPar^2<1$, with a larger constant; \Cref{thm:exposure-e}); the lavender region has the asymptotic limit only; the horizontal line $(K-1)\rhoPar^2=1$ is the perfect-matching threshold (\Cref{thm:perfect-all-matchings}). Local-access query complexity is not a function of $\kap\rhoPar^2$: blind fixed-radius probes require linearly many roots; hidden-support adaptive neighbor queries require $\Omega_{K,\rhoPar}(\sqrt{n\log n})$ for every fixed $\rhoPar<1$, but $n^{1/2+2c+\varepsilon}$ queries suffice above $\kap\rhoPar^4=1$ (\Cref{thm:adaptive-noisy-upper}; this curve is a sufficient condition for the certified upper bound, not a proven adaptive threshold, and between the two $\kap$-curves only the lower bound is certified), the complexity is $\Theta_{\alpha,K}(\sqrt n)$ at $\rhoPar=1$ ($K\ge3$, $\kap>1$), and $\Theta(n)$ for $K=2$ (\Cref{thm:vertex-probe,thm:adaptive-probe,thm:adaptive-noisy-log-barrier,thm:adaptive-noiseless-upper,thm:two-perfect-query}).}
  \label{fig:regime-map}
\end{figure}
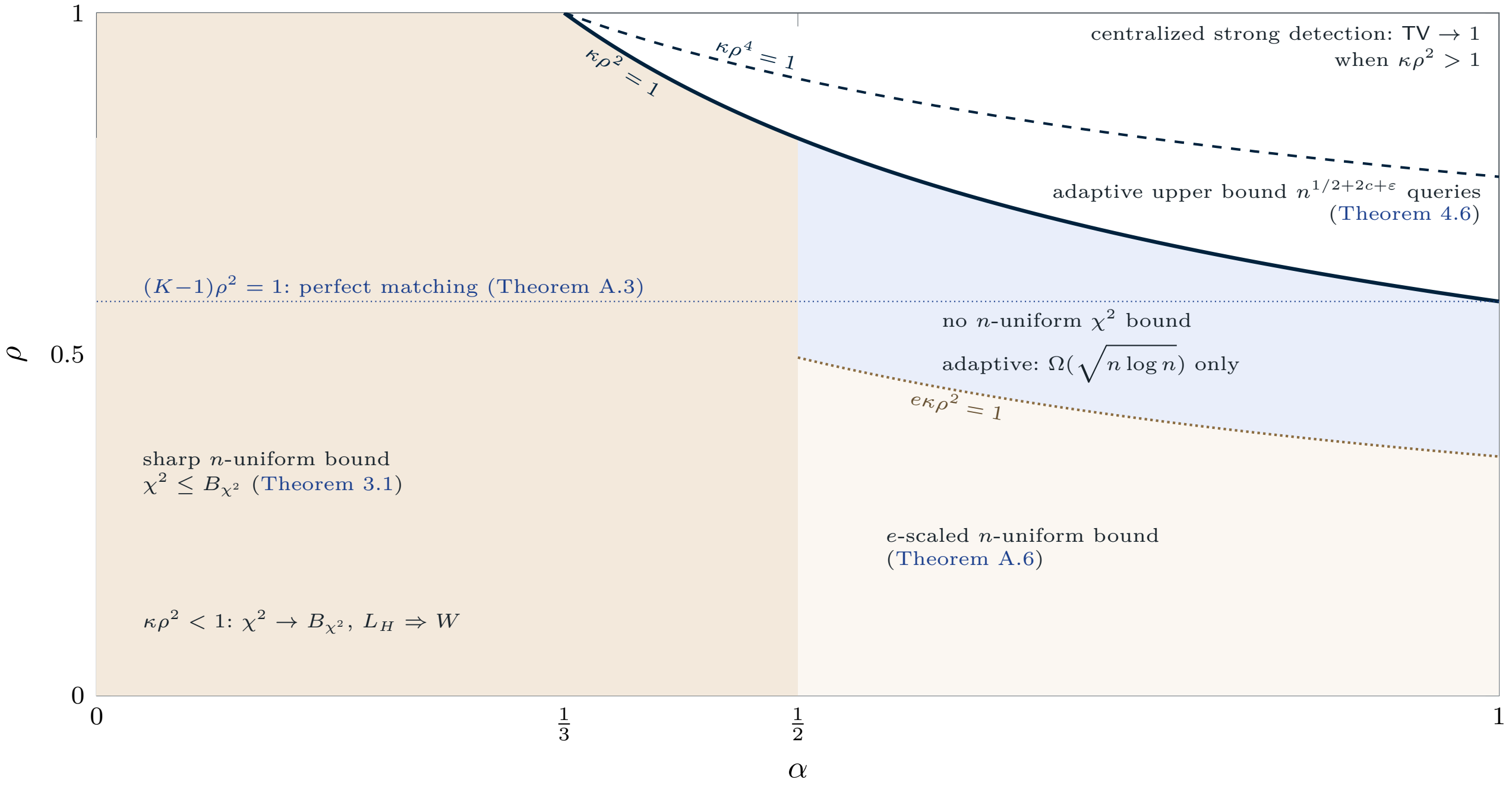

This section treats centralized detection, where the full support and all labels are available, and proceeds regime by regime: the subcritical law (\Cref{sec:subcritical}), two matchings (\Cref{sec:two-matchings}), supercritical signed-cycle detection (\Cref{sec:positive}), and the critical line (\Cref{sec:critical}). Local observability, where the support is hidden, is a separate question deferred to \Cref{sec:local}. \Cref{fig:regime-map} summarizes the centralized phase diagram and the local-access barriers in the $(\alpha,\rhoPar)$ plane.

We start with the exact subcritical law.

\subsection{The subcritical law: Poisson-product limit and exact testing error}
\label{sec:subcritical}

The second moment of $L_H$ is governed by the Eulerian sets of $H$ (\Cref{lem:exact-expansion}(b)), and below $\kap\rhoPar^2=1$ their total weight stays bounded. The law is then explicit:

Trail decomposition turns the second moment into a sum over closed trails, each charged by its exposure probability. That is the only model-specific input needed for the subcritical law, which we now state in its final form.

\begin{theorem}[Sharp subcritical law at every density]
\label{thm:sharp-subcritical}
Take $K\ge2$, $\alpha\in(0,1]$, and $\rhoPar\in[0,1]$ with $\kap\rhoPar^2<1$. Let
\begin{align*}
  \mu_\ell&:=\frac{\alpha^{2\ell}}{2\ell}\bigl((K-1)^{2\ell}+K-1\bigr),\\
  \Bchi=\Bchi(\alpha,K,\rhoPar)&:=\exp\!\Bigl(\sum_{\ell\ge1}\mu_\ell\rhoPar^{4\ell}\Bigr)-1
  =(1-(\kap\rhoPar^2)^2)^{-1/2}(1-(\alpha\rhoPar^2)^2)^{-(K-1)/2}-1,
\end{align*}
where $\mu_\ell\rhoPar^{4\ell}=\bigl((\kap\rhoPar^2)^{2\ell}+(K-1)(\alpha\rhoPar^2)^{2\ell}\bigr)/(2\ell)$. Let $Z_\ell^+,Z_\ell^-\sim\mathrm{Pois}(\mu_\ell/2)$ be independent over $\ell\ge1$ and define the Poisson product
\[
  W:=\prod_{\ell=1}^{\infty}(1+\rhoPar^{2\ell})^{Z_\ell^+}(1-\rhoPar^{2\ell})^{Z_\ell^-}.
\]
Then:
\begin{enumerate}[label=\textup{(\alph*)}]
  \item $\displaystyle\lim_{n\to\infty}\ChiSq(\Pyes\,\|\,\Pno)=\Bchi$ and $L_H(Y)\xrightarrow{d}W$ under $\Pno$, with $\E W=1$ and $\Var(W)=\Bchi$.
  \item $\displaystyle\lim_{n\to\infty}\TV(\Pyes,\Pno)=\tfrac12\E\abs{W-1}<1$. For $\rhoPar<1$ the two laws are mutually contiguous. For $\rhoPar=1$, $\Pyes$ is contiguous to $\Pno$ but not conversely: $W=0$ with positive probability, $\Pr(W=0)=1-(1-\kap^2)^{1/4}(1-\alpha^2)^{(K-1)/4}$, and the negative-cycle test has zero planted error and null error tending to $\Pr(W>0)$.
  \item The $n$-uniform bound $\ChiSq(\Pyes\,\|\,\Pno)\le\Bchi$ holds for all $n$ when $\alpha\le1/2$ or $K=2$; above half density a finite $n$-uniform bound with a larger constant also holds for $K=3$ or whenever $e\kap\rhoPar^2<1$ (\Cref{thm:perfect-three-matchings,thm:exposure-e}).
\end{enumerate}
\end{theorem}

\paragraph{Proof overview.}
The proof has four modules; complete proofs are in \Cref{app:deferred-proofs}.
(i) \emph{$\alpha\le1/2$.} Every nonempty Eulerian set decomposes into closed trails (\Cref{lem:trail-decomp}), and matching exposure (\Cref{lem:matching-exposure}) charges each trail by $(\alpha\rhoPar^2)^{\abs{e}}$ per step, giving $\ChiSq\le\exp(\sum_\ell(\alpha\rhoPar^2)^{2\ell}\abs{\Col_{2\ell}(K)}/(2\ell))-1=\Bchi$ for every $n$. Vertex-disjoint cycle packings give the matching asymptotic lower bound $\exp(\sum\mu_\ell\rhoPar^{4\ell})-1$, and the orthogonal projection onto short cycles yields $L_H\xrightarrow{d}W$ (\Cref{thm:subcritical,thm:subcritical-limit,thm:likelihood-limit}).
(ii) \emph{$\alpha=1$.} A two-replica expansion writes $1+\ChiSq=2^{-2n}\sum\binom n{n_+}\binom n{m_+}f^K$ with a hypergeometric one-matching factor $f$. Its exponent $\Lambda(p,q)$ has positive mixed partial $\partial_q\partial_p\Lambda>0$, and along the diagonal $d\Lambda/dt\le2c\,dD/dt$ with $c=\rhoPar^2/(1+\rhoPar^2)$, so the sum is bounded exactly when $Kc\le1$, i.e. $(K-1)\rhoPar^2\le1$.
(iii) \emph{$\alpha\in(1/2,1)$.} The trail bound fails because matching exposure loses submultiplicativity. Instead, the hypergeometric sampling inequality (\Cref{lem:sampling-inequality}) $J_p(u)=\alpha\,\mathrm{KL}(u\|p)+(1-\alpha)\,\mathrm{KL}(r\|p)\ge\beta D(u)-\gamma D(p)$, with $\beta=\alpha c$ and $\gamma=\alpha\rhoPar^2/(1+\alpha\rhoPar^2)$, bounds each sign class by $(n+1)^{O(K)}$ provided $K\gamma\le1$, which is precisely $\kap\rhoPar^2\le1$.
(iv) \emph{$K=2$.} An exact Eulerian-count identity (\Cref{thm:perfect-two-matchings}) gives the sharp $n$-uniform bound at every density.

\subsection{Proof architecture for the subcritical law}
\label{sec:subcritical-modules}

We record the modules in the form in which \Cref{app:deferred-proofs} uses them: the trail decomposition and orbit count that fix $\mu_\ell$, the hypergeometric sampling inequality that drives module (iii), and the three statements into which \Cref{thm:sharp-subcritical} is split for the proof.

\begin{restatable}[Canonical closed-trail decomposition and orbit counting]{lemma}{TrailDecomp}
\label{lem:trail-decomp}
Fix $n,K\ge1$, disjoint $n$-vertex parts $U,V$, and a total order $\prec$ on $U\times V\times[K]$. For $\ell\ge1$, let $\Col_{2\ell}(K):=\{\mathbf c=(c_0,\dots,c_{2\ell-1})\in[K]^{2\ell}:c_i\ne c_{i+1\bmod2\ell}\text{ for all }0\le i<2\ell\}$. Let $\Trail_{2\ell}$ be sequences $\mathbf e=(e_0,\dots,e_{2\ell-1})$ of distinct edge occurrences satisfying, for some $u_a\in U$, $v_a\in V$, and $\mathbf c\in\Col_{2\ell}(K)$,
\[
  e_{2a}=(u_a,v_a,c_{2a}),\qquad e_{2a+1}=(u_{a+1\bmod\ell},v_a,c_{2a+1})\qquad(0\le a<\ell).
\]
Write $E(\mathbf e)$ for its edge set, $\Trail_{2\ell}^{\min}$ for representatives with $e_0=\min_\prec E(\mathbf e)$, and $\Trail^{\min}:=\bigsqcup_{\ell\ge1}\Trail_{2\ell}^{\min}$. Then: \textup{(a)}~$\abs{\Col_{2\ell}(K)}=(K-1)^{2\ell}+K-1$ and
\[
  \abs{\Trail_{2\ell}^{\min}}=\frac{\abs{\Trail_{2\ell}}}{2\ell}\le\frac{n^{2\ell}}{2\ell}\bigl((K-1)^{2\ell}+K-1\bigr);
\]
\textup{(b)}~every nonempty Eulerian $F\subseteq U\times V\times[K]$ (\Cref{def:eulerian}) whose same-slot edges are vertex-disjoint decomposes injectively into an ordered tuple of $h\ge1$ edge-disjoint trails $\mathbf e^{(i)}\in\Trail^{\min}$ whose minimum edges strictly increase.
\end{restatable}

\begin{proof}[Proof sketch]
For~(a), $\abs{\Col_{2\ell}(K)}=\tr((\mathbf1_K\mathbf1_K\T-I_K)^{2\ell})$, and distinct edge occurrences make even-shift/reversal orbits have size $2\ell$. For~(b), greedily close each trail from the least remaining edge: parity prevents stalling, deletion ensures distinct entries, and matching consistency yields proper cyclic slot coloring. Full details are in \Cref{app:deferred-proofs}.
\end{proof}
The engine of module (iii) is a stand-alone inequality for hypergeometric sampling; we isolate it in the main text because it is what pins the critical line above half density.

\begin{restatable}[Hypergeometric sampling inequality]{lemma}{SamplingInequality}
\label{lem:sampling-inequality}
Let $\alpha\in(0,1)$, $s\in[0,1]$, and $p\in(0,1)$, let $h$ be the binary entropy in nats, and put $D(x):=\ln2-h(x)$. For $u\in[0,1]$ with $r:=(p-\alpha u)/(1-\alpha)\in[0,1]$, define
\[
  J_p(u):=h(\alpha)-p\,h\!\Bigl(\frac{\alpha u}{p}\Bigr)-(1-p)\,h\!\Bigl(\frac{\alpha(1-u)}{1-p}\Bigr)
  =\alpha\,\mathrm{KL}(u\|p)+(1-\alpha)\,\mathrm{KL}(r\|p).
\]
Then
\[
  J_p(u)\ \ge\ \beta D(u)-\gamma D(p),
  \qquad \beta:=\frac{\alpha s}{1+s},\qquad \gamma:=\frac{\alpha s}{1+\alpha s}.
\]
In the application $s=\rhoPar^2$, and $K\gamma\le1$ is then exactly $\kap\rhoPar^2\le1$.
\end{restatable}

\begin{remark}[$J_p$ is a mutual information]
\label{rmk:sampling-mi}
Both expressions for $J_p(u)$ equal $I(A;X)$, in nats, for the binary channel $\Pr(A=1)=\alpha$, $\Pr(X=1\mid A=1)=u$, $\Pr(X=1\mid A=0)=r$, whose output marginal is $\Pr(X=1)=\alpha u+(1-\alpha)r=p$: $I(A;X)=H(A)-H(A\mid X)=h(\alpha)-p\,h\!\bigl(\tfrac{\alpha u}{p}\bigr)-(1-p)\,h\!\bigl(\tfrac{\alpha(1-u)}{1-p}\bigr)$ and $I(A;X)=H(X)-H(X\mid A)=h(p)-\alpha h(u)-(1-\alpha)h(r)=\alpha\,\mathrm{KL}(u\|p)+(1-\alpha)\,\mathrm{KL}(r\|p)$. The feasible domain $r\in[0,1]$ is exactly the condition that the channel is defined, and \Cref{lem:sampling-inequality} says $I(A;X)\ge\beta D(u)-\gamma D(p)$. The channel form also gives $\partial_pJ_p(u)=\ln\frac{1-r_1}{1-s_1}$, $r_1=\alpha u/p$, $s_1=\alpha(1-u)/(1-p)$, the envelope derivative used in \Cref{app:subcritical-dense}.
\end{remark}

Of the four modules, only the first holds uniformly in $n$. We record that module separately because the uniform upper bound, rather than the asymptotic limit, is what rules out any test with vanishing error at a fixed finite $n$.

\begin{restatable}[Subcritical second-moment bound and nonvanishing testing error]{proposition}{SubcriticalBound}
\label{thm:subcritical}
In \Cref{def:matching-support}, fix $n,K\ge1$, $\alpha\in(0,1/2]$, and $\rhoPar\in[0,1]$ with $\kap\rhoPar^2<1$. Let $\Bchi=\Bchi(\alpha,K,\rhoPar)$ be the constant of \Cref{thm:sharp-subcritical}. Uniformly in $n$: \textup{(a)}~$\ChiSq(\Pyes\,\|\,\Pno)=\E_H[\ChiSq(\Pyes(\cdot\mid H)\,\|\,\Pno(\cdot\mid H))]\le\Bchi<\infty$; and \textup{(b)}~$1-\TV(\Pyes,\Pno)\ge(2+\Bchi)^{-1}>0$, so no test achieves vanishing Type~I plus Type~II error.
\end{restatable}

\begin{proof}[Proof sketch]
Canonical charging and matching exposure give $\ChiSq\le\exp(\sum_{\ell\ge1}(\alpha\rhoPar^2)^{2\ell}((K-1)^{2\ell}+K-1)/(2\ell))-1=\Bchi$. Also $\Pno(A)\ge\Pyes(A)^2/(1+\ChiSq)$; minimizing $1-x+x^2/M$ proves the testing bound. See \Cref{app:deferred-proofs}.
\end{proof}

\Cref{thm:subcritical} is one-sided: it bounds $\ChiSq$ above by $\Bchi$ but does not show that the bound is approached. The matching lower bound comes from counting vertex-disjoint cycle packings, whose expected number converges to the Poisson-product exponent.

\begin{restatable}[Exact subcritical $\ChiSq$ limit]{proposition}{SubcriticalLimit}
\label{thm:subcritical-limit}
Under the hypotheses and notation of \Cref{thm:subcritical},
\[
  \lim_{n\to\infty}\ChiSq(\Pyes\,\|\,\Pno)
  =\exp\!\left(\sum_{\ell=1}^{\infty}\mu_\ell\rhoPar^{4\ell}\right)-1
  =\Bchi(\alpha,K,\rhoPar),
\]
where $\mu_\ell=\frac{\alpha^{2\ell}}{2\ell}((K-1)^{2\ell}+K-1)$ as in \Cref{thm:subcritical}.
\end{restatable}

\begin{proof}[Proof sketch]
For fixed $L,R$, retain only Eulerian sets formed by at most $R$ vertex-disjoint simple cycles of lengths at most $2L$. Their expected number, divided by the symmetry factors of each cycle, converges to $\prod_{\ell=1}^L\mu_\ell^{r_\ell}/r_\ell!$ when the pack contains $r_\ell$ cycles of length $2\ell$. Summing these contributions and using $\rhoPar^{2\abs F}$ gives a lower bound tending to $\sum_{1\le\abs{\mathbf r}\le R}\prod_\ell(\mu_\ell\rhoPar^{4\ell})^{r_\ell}/r_\ell!$. Taking $n,R,L\to\infty$ in that order yields $\liminf_n\ChiSq\ge\exp(\sum_{\ell\ge1}\mu_\ell\rhoPar^{4\ell})-1$. \Cref{thm:subcritical} supplies the matching upper bound. The packing calculation is in \Cref{app:cycle-packings}.
\end{proof}

A second-moment limit determines $\Var(W)$ but not the law of $W$. The law is obtained by projecting $L_H$ onto the $\sigma$-algebra generated by short cycles, on which the limit is an explicit product of independent Poisson factors; contiguity and the exact $\TV$ are then read off from $W$.

\begin{restatable}[Subcritical likelihood-ratio limit, contiguity, and exact $\TV$]{proposition}{LikelihoodLimit}
\label{thm:likelihood-limit}
Under the hypotheses and notation of \Cref{thm:subcritical-limit}, let $W$ be the Poisson product of \Cref{thm:sharp-subcritical}. Let $\Cyc_\ell(H)$ be the set of vertex-simple $2\ell$-cycles, $\chi_C:=\prod_{e\in C}Y_e$, and let $X_\ell^\pm$ count cycles $C\in\Cyc_\ell(H)$ with $\chi_C=\pm1$, let $\mathcal D_L(H)$ be the set of vertex-disjoint unions of simple cycles of lengths at most $2L$, including the empty set, and define $\widetilde L_H^{(L)}(Y):=\sum_{F\in\mathcal D_L(H)}\rhoPar^{\abs F}\prod_{e\in F}Y_e$. On the event $\mathcal G_{n,L}$ that all simple cycles of lengths at most $2L$ are pairwise vertex-disjoint, $\widetilde L_H^{(L)}=\prod_{\ell=1}^L(1+\rhoPar^{2\ell})^{X_\ell^+}(1-\rhoPar^{2\ell})^{X_\ell^-}$. Then:
\begin{enumerate}[label=\textup{(\alph*)}]
  \item Under $\Pno$, $L_H(Y)\xrightarrow{d}W$. The product converges almost surely, $\E W=1$, and $\Var(W)=\Bchi$.
  \item $\displaystyle\lim_{n\to\infty}\TV(\Pyes,\Pno)=\tfrac12\E\abs{W-1}<1$.
  \item Suppose $K\ge2$. If $\rhoPar<1$, then $W>0$ almost surely and $\Pyes,\Pno$ are mutually contiguous. If $\rhoPar=1$, then $\Pyes$ is contiguous to $\Pno$, but
  \[
    \Pr(W=0)=1-\exp\!\left(-\frac12\sum_{\ell=1}^{\infty}\mu_\ell\right)>0.
  \]
  In this case,
  \[
    \Pr(W=0)=1-(1-\kap^2)^{1/4}(1-\alpha^2)^{(K-1)/4},
    \qquad \lim_{n\to\infty}\TV(\Pyes,\Pno)=\Pr(W=0).
  \]
  Rejecting $\Pyes$ upon observing a negative simple cycle has zero planted error; its null correct-rejection probability tends to $\Pr(W=0)$, and hence its null error tends to $\Pr(W>0)=1-\Pr(W=0)$.
  \item The short-cycle approximations satisfy
  \[
    \lim_{L\to\infty}\limsup_{n\to\infty}\E_{\NO}\!\left[(L_H-\widetilde L_H^{(L)})^2\right]=0.
  \]
\end{enumerate}
\end{restatable}

\begin{proof}[Proof sketch]
Orthogonality of the Fourier characters gives $\E_{\NO}[(L_H-\widetilde L_H^{(L)})^2]=\E_{\NO}[L_H^2]-\E_{\NO}[(\widetilde L_H^{(L)})^2]$. Cycle-packing moments give the required asymptotic lower bound $\exp(\sum_{\ell\le L}\mu_\ell\rhoPar^{4\ell})$ for the second term, while the first converges to $\exp(\sum_{\ell\ge1}\mu_\ell\rhoPar^{4\ell})$. Their difference tends to zero as $L\to\infty$. For fixed $L$, intersecting short cycles have probability $O_L(n^{-1})$, so the product formula holds on a high-probability event and the joint Poisson limit follows. The independent factors of $W_L$ form an $L^2$-bounded martingale, which handles the full product without any tail-sum assumption on $\rhoPar^{2\ell}$. Full details are in \Cref{app:deferred-proofs}.
\end{proof}

\Cref{sec:two-matchings} closes the one case left open above: $K=2$ with $\alpha>1/2$, where the trail bound loses submultiplicativity and the sampling inequality has no room. There the degree bound $2$ replaces both by an exact count, and the same degree bound governs what can be recovered; \Cref{sec:two-matchings} isolates this case.

\subsection{Two matchings: exact identity and vanishing component overlap}
\label{sec:two-matchings}

Module~(iv) of the proof overview is an exact identity and needs no density restriction.

\begin{restatable}[Two matchings at every density]{proposition}{PerfectTwoMatchings}
\label{thm:perfect-two-matchings}
Take $K=2$ and $\alpha\in(0,1]$ in \Cref{def:matching-support}, so $H$ is the union of two independent matchings, and write $W$ for the Poisson product of \Cref{thm:sharp-subcritical} at $K=2$, where $\mu_\ell=\alpha^{2\ell}/\ell$. Then for every $n\ge1$ and every $\rhoPar\in[0,1]$, with $+\infty$ understood when $\alpha^2\rhoPar^4=1$,
\[
  1+\ChiSq(\Pyes\,\|\,\Pno)=\sum_{\ell=0}^{m}\rhoPar^{4\ell}\Bigl(\frac{\ffact{m}{\ell}}{\ffact{n}{\ell}}\Bigr)^{2}\le\frac{1}{1-\alpha^2\rhoPar^4}.
\]
Consequently $\lim_n\ChiSq(\Pyes\,\|\,\Pno)=\Bchi(\alpha,2,\rhoPar)$ whenever $\alpha^2\rhoPar^4<1$, and conclusions~(a)--(b) of \Cref{thm:sharp-subcritical} hold verbatim. At $\rhoPar=1$ and $\alpha<1$, $\Pr(W=0)=1-(1-\alpha^2)^{1/2}$. At $\alpha=\rhoPar=1$, $\ChiSq=n$ for every $n$ and $\TV(\Pyes,\Pno)\to1$; the negative-cycle test has total error tending to zero.
\end{restatable}

\begin{proof}[Proof sketch]
Every vertex has degree at most $2$, so a nonempty Eulerian set with $2\ell$ edges is a pair of bijections between $\ell$-subsets of $U$ and $V$, one from each matching. Counting these pairs and applying \Cref{lem:matching-exposure}(a) gives the identity. The remaining conclusions follow from the short-cycle projection as in \Cref{thm:likelihood-limit}. At $\alpha=1$, writing the matchings as bijections $f,g:U\to V$ makes $\pi=g^{-1}\circ f$ a uniform permutation whose $\ell$-cycles are the $2\ell$-cycles of $H$; the permutation cycle index gives $\ChiSq=n$ at $\rhoPar=1$, and the number of cycles of $\pi$ tends to infinity in probability, so the null probability of no negative cycle vanishes. The complete argument is in \Cref{app:deferred-proofs}.
\end{proof}

At $K=2$ and $\alpha=1$ every component of $H$ is a cycle, so there are no isolated vertices and no giant component, and recovery reduces to per-component overlap as measured by $\mathcal R_n$; for general $\alpha$, weak recovery should instead be defined on the giant component (\Cref{sec:discussion}). The next theorem shows that this overlap vanishes for every estimator when $\rhoPar<1$.

\begin{restatable}[Vanishing component-wise overlap under fixed noise]{theorem}{NoWeakRecoveryTwo}
\label{thm:no-weak-recovery-two}
Take $K=2$, $\alpha=1$, and $\rhoPar\in[0,1)$ in \Cref{def:matching-support}. For any estimator $\tau=\tau(H,Y)\in\{\pm1\}^{U\cup V}$, define the mean absolute component overlap
\[
  \mathcal R_n(\tau):=\frac1n\sum_{C\text{ component of }H}
  \left|\sum_{v\in C}\sigma_v\tau_v\right|.
\]
Then $\E_{\YES}\mathcal R_n(\tau)\to0$ for every sequence of estimators, including randomized ones. At $\rhoPar=1$, propagating edge labels within each component gives $\mathcal R_n(\tau)=2$, since $|U\cup V|=2n$.
\end{restatable}

\begin{proof}[Proof sketch]
Indexing the vertices of a component consecutively, the high-temperature expansion on a path gives $\abs{\E(\sigma_i\sigma_j\mid Y)}\le\rhoPar^{\operatorname{dist}_P(i,j)}$ for the path distance $\operatorname{dist}_P$, and on a cycle gives the sum of the two path contributions. Consequently, each component has $\sum_{i,j\in C}\abs{\E(\sigma_i\sigma_j\mid Y)}\le C_{\rhoPar}\abs C$. Cauchy--Schwarz bounds its absolute overlap by $O_{\rhoPar}(\sqrt{\abs C})$. The result follows since a uniform permutation has $O(\log n)$ components in expectation. The full correlation and overlap calculation is in \Cref{app:deferred-proofs}.
\end{proof}

The proof uses that $\alpha=1$ leaves no isolated vertices. The next remark records why this matters: at $\alpha<1$ the same functional is positive under the null as well.

\begin{remark}[Component overlap is not weak recovery]
\label{rmk:overlap-not-recovery}
The functional in \Cref{thm:no-weak-recovery-two} is specific to $\alpha=1$, where $H$ has no isolated vertices. When $\alpha<1$, the absolute value sits inside the component sum, so the constant estimator $\tau\equiv+1$ satisfies
\[
  \E\mathcal R_n(\tau)\ge\frac1n\E[\#\{\text{isolated vertices}\}]\to2(1-\alpha)^K>0
\]
under both laws, including at $\rhoPar=0$; a positive value is therefore not planted signal. Raw absolute vertex overlap is gauge-zero for every estimator, since the planted law is invariant under $\sigma\mapsto-\sigma$. Weak recovery for $\alpha<1$ requires a giant-component overlap functional, which we do not analyze.
\end{remark}

This settles the subcritical side of \Cref{fig:regime-map}. We now cross the threshold and show that a signed-cycle statistic detects strongly whenever $\kap\rhoPar^2>1$.

\subsection{The supercritical regime: signed-cycle detection}
\label{sec:positive}

Above the threshold the likelihood ratio is no longer bounded, so we test a single fixed-length statistic $T_\ell$ instead. The argument has three steps: the null mean of $T_\ell$ is the expected cycle count (\Cref{prop:cycle-count}), its variance under both laws is of the same order as that count (\Cref{lem:signed-cycle-moments}), and a length with $\rhoPar^{4\ell}\mu_\ell\to\infty$ separates the two laws (\Cref{thm:centralized-positive}).

\begin{restatable}[Expected number of slot-colored vertex-simple cycles]{proposition}{CycleCount}
\label{prop:cycle-count}
Fix $K,\ell\ge1$ and $\alpha\in(0,1]$. In \Cref{def:matching-support}, let $\Cyc_\ell(H)$ be vertex-simple $2\ell$-cycles, with two distinct-slot occurrences of one pair forming a $2$-cycle. For $\mathbf c\in\Col_{2\ell}(K)$, let $d_j(\mathbf c):=\abs{\{0\le i<2\ell:c_i=j\}}$. Then: \textup{(a)}~for every $n\ge1$,
\[
  \E_H\abs{\Cyc_\ell(H)}=\frac{\ffact n\ell^2}{2\ell}
  \sum_{\substack{\mathbf c\in\Col_{2\ell}(K)\\\max_jd_j(\mathbf c)\le m}}
  \prod_{j=1}^K\frac{\ffact m{d_j(\mathbf c)}}{\ffact n{d_j(\mathbf c)}^2};
\]
and \textup{(b)}~defining $\mu_\ell:=\frac{\alpha^{2\ell}}{2\ell}((K-1)^{2\ell}+K-1)$, there is $A=A(\alpha,K)\ge1$ such that, for $n\ge A$ and $1\le\ell\le\min(m/4,\lfloor\sqrt n\rfloor)$,
\[
  \abs{\mu_\ell-\E_H\abs{\Cyc_\ell(H)}}\le\frac{A\ell^2}{n}\mu_\ell.
\]
For $\alpha\le1/2$, the error in~(b) is one-sided: $0\le\mu_\ell-\E_H\abs{\Cyc_\ell(H)}$. For every $\alpha\in(0,1]$ and every $\ell\ge1$, \Cref{lem:sharp-cycle-weight} gives the one-sided bound $\E_H\abs{\Cyc_\ell(H)}\le\mu_\ell$.
\end{restatable}

\begin{proof}[Proof sketch]
There are $2\ell$ rooted oriented descriptions per cycle. Vertex-simplicity makes only consecutive edges share endpoints, so proper colorings are exactly the matching-consistent words. The sum is restricted to $d_j\le m$, hence every falling-factorial denominator is nonzero; if $d_j>m$, the exposure is instead zero. Matching exposure gives the formula. Its falling-factorial factors have two-sided relative error $O(\ell^2/(\alpha n))$ with an explicit constant, giving~(b); see \Cref{app:deferred-proofs,app:cycle-packings}.
\end{proof}

The mean separates the laws only if the fluctuations are of smaller order. Under $\Pno$ the variance is the expected cycle count itself, but under $\Pyes$ the covariance between two cycles depends on their intersection, and intersecting pairs are the obstruction to a clean factorization.

\begin{restatable}[Moments of the fixed-length signed-cycle statistic]{lemma}{SignedCycleMoments}
\label{lem:signed-cycle-moments}
Under the conditions of \Cref{def:matching-support,prop:cycle-count}, additionally fix $\rhoPar\in[0,1]$ and define $T_\ell:=\sum_{C\in\Cyc_\ell(H)}\prod_{e\in C}Y_e$. Then: \textup{(a)}~for every $n\ge1$, $\E_{\NO}T_\ell=0$, $\Var_{\NO}T_\ell=\E_H\abs{\Cyc_\ell(H)}$, and $\E_{\YES}T_\ell=\rhoPar^{2\ell}\E_H\abs{\Cyc_\ell(H)}$; and \textup{(b)}~there are constants $A=A(\alpha,K)\ge1$ and $C=C(\alpha,K)\ge1$ such that, for $n\ge A$ and $1\le\ell\le\min(m/4,\lfloor\sqrt n\rfloor)$,
\[
  \Var_{\YES}T_\ell\le\mu_\ell+\frac{(C\ell)^{C\ell}}{n}(\mu_\ell+\mu_\ell^2).
\]
\end{restatable}

\begin{proof}[Proof sketch]
Null orthonormality and $\E_{\YES}[\prod_{e\in F}Y_e\mid H]=\rhoPar^{\abs F}$ for Eulerian $F$ give the means. The covariance is $\rhoPar^{4\ell-2\abs{C\cap D}}-\rhoPar^{4\ell}$. Intersecting pairs have cycle rank at least $2$. For $\ell\le\sqrt n$ their shapes contribute at most $(C\ell)^{C\ell}n^{-1}$, while disjoint pairs factorize up to $1+O(\ell^2/(\alpha n))$ by \Cref{app:cycle-packings}. Tracking this dependence yields the explicit variance bound; see \Cref{app:deferred-proofs}.
\end{proof}

When $\kap\rhoPar^2>1$ the planted mean $\rhoPar^{2\ell}\mu_\ell$ exceeds the null standard deviation $\sqrt{\mu_\ell}$ by an unbounded factor as $\ell\to\infty$, so Chebyshev's inequality at the midpoint threshold yields a test with arbitrary fixed error.

\begin{restatable}[Centralized supercritical signed-cycle detection]{theorem}{CentralizedPositive}
\label{thm:centralized-positive}
Fix $K\ge2$, $\alpha\in(0,1]$, and $\rhoPar\in(0,1]$ with $\kap\rhoPar^2>1$ (which requires $K\ge3$). For every $\eta\in(0,1)$, there are $\ell,n_0$ such that, for all $n\ge n_0$, the centralized test on $(H,Y)$ (\Cref{def:matching-support}) declaring $\YES$ when $T_\ell\ge\theta_\ell:=\tfrac12\rhoPar^{2\ell}\mu_\ell$ (\Cref{prop:cycle-count,lem:signed-cycle-moments}) satisfies
\[
  \Pno(T_\ell\ge\theta_\ell)+\Pyes(T_\ell<\theta_\ell)\le\eta,
  \qquad\text{and hence}\qquad \TV(\Pyes,\Pno)\ge1-\eta.
\]
\end{restatable}

\begin{proof}[Proof sketch]
Since $\rhoPar^{4\ell}\mu_\ell\to\infty$, choose $\ell$ with $16/(\rhoPar^{4\ell}\mu_\ell)\le\eta$. For large $n$, Chebyshev's inequality bounds the two errors by $4.5/(\rhoPar^{4\ell}\mu_\ell)$ and $8/(\rhoPar^{4\ell}\mu_\ell)$. Explicit choices are in \Cref{app:deferred-proofs}.
\end{proof}

The constant $\eta$ hides the choice of $\ell$. Letting $\ell$ grow slowly with $n$ makes the error explicit and the runtime near-linear.

\begin{corollary}[Explicit near-linear-time detection with an error rate]
\label{cor:strong-detection-limit}
Under the hypotheses of \Cref{thm:centralized-positive}, put $\zeta:=\kap\rhoPar^2>1$ and $\delta:=\log\zeta/\log K>0$. For $n\ge16$, define
\[
  \ell(n):=\left\lceil\frac{\log\log n}{2\log K}\right\rceil,
  \qquad \theta(n):=\tfrac12\rhoPar^{2\ell(n)}\mu_{\ell(n)}.
\]
Then the tests $\ind[T_{\ell(n)}\ge\theta(n)]$ have total Type~I plus Type~II error at most
\[
  O_{\alpha,K,\rhoPar}\!\left(\frac{\log\log n}{(\log n)^\delta}\right),
\]
and rooted bounded-degree enumeration takes $O_K(n\log n\log\log n)$ elementary edge/label operations.
\end{corollary}

\begin{proof}
Write $\ell=\ell(n)$. The definition of $\mu_\ell$ gives
\[
  \rhoPar^{4\ell}\mu_\ell
  =\frac{\zeta^{2\ell}}{2\ell}\bigl(1+(K-1)^{1-2\ell}\bigr)
  =\Omega_{\alpha,K,\rhoPar}\!\left(\frac{(\log n)^\delta}{\log\log n}\right).
\]
Moreover, $\ell^2/n\to0$ and $(C\ell)^{C\ell}(\mu_\ell+1)/n\to0$, because $\ell=O(\log\log n)$ and $\mu_\ell=(\log n)^{O_{\alpha,K,\rhoPar}(1)}$. Thus $\E_{\YES}T_\ell=(1+o(1))\rhoPar^{2\ell}\mu_\ell$, $\Var_{\NO}T_\ell=\mu_\ell+o(\mu_\ell)$, and $\Var_{\YES}T_\ell=\mu_\ell+o(\mu_\ell)$. Chebyshev's inequality at the midpoint threshold gives total error $O((\rhoPar^{4\ell}\mu_\ell)^{-1})$, proving the displayed rate. Finally, $K^{2\ell}=O_K(\log n)$ and $\ell=O(\log\log n)$, so \Cref{rmk:computation} gives the runtime.
\end{proof}

The above bound controls only the statistical error; the following remark accounts for the work needed to enumerate the cycles.

\begin{remark}[Statistical versus computational access]
\label{rmk:computation}
Because $\deg_H(w)\le K$ deterministically, rooted bounded-depth DFS enumerates every vertex-simple $2\ell$-cycle $4\ell$ times using $O(n\ell K^{2\ell})$ edge/label operations. Thus the fixed-$\eta$ detector in \Cref{thm:centralized-positive} is linear in $n$ for fixed $\alpha,K,\rhoPar,\eta$, and the explicit choice in \Cref{cor:strong-detection-limit} gives $O_K(n\log n\log\log n)$ time. Nonbacktracking spectral methods provide the natural algorithmic comparison \citep{SLKZ15,BLM15,SM22}; \Cref{prop:nonbacktracking} proves only algebraic identities and makes no spectral-threshold claim.
\end{remark}

The spectral heuristics cited above compare the cycle test with powers of a signed nonbacktracking operator; the following remark makes that comparison precise at the level of traces.

\begin{remark}[An algebraic connection to signed nonbacktracking walks]
\label{prop:nonbacktracking}
Fix a realization $(H,Y)$ of \Cref{def:matching-support}. Direct every edge occurrence in both directions and let $\vec E(H)$ be the resulting arc set. For arcs $a=(x\to y,j)$ and $b=(y'\to z,j')$, define
\[
  \mathbf B_{a,b}:=\ind[y=y']\ind[j\ne j']Y_b.
\]
The condition $j\ne j'$ already excludes immediate reversal, since each slot is a matching. Let $D_\sigma:=\operatorname{diag}(\sigma_{\operatorname{target}(a)})_{a\in\vec E(H)}$ for hidden vertex signs $\sigma$. Then $D_\sigma\mathbf BD_\sigma^{-1}$ is the same operator with each $Y_{(u,v,j)}$ replaced by $Y_{(u,v,j)}\sigma_u\sigma_v$; these gauged edge-occurrence labels are independent with mean $\rhoPar$ under $\Pyes$, but the matrix entries are dependent because one edge label appears in several transitions. Moreover,
\[
  \tr(\mathbf B^{2\ell})=4\ell T_\ell(H,Y)+R_{2\ell}(H,Y),
\]
where $R_{2\ell}$ is the signed sum over closed non-simple nonbacktracking walks.
\end{remark}

\begin{proof}
The entry of $D_\sigma\mathbf BD_\sigma^{-1}$ at $(a,b)$ is $\sigma_{\operatorname{target}(a)}\mathbf B_{a,b}\sigma_{\operatorname{target}(b)}^{-1}$. When $y=y'$, this equals $Y_b\sigma_y\sigma_z$, which is the gauged label of $b$. The trace expansion sums over all closed nonbacktracking walks; each vertex-simple $2\ell$-cycle has $2\ell$ possible starting vertices and two orientations, hence $4\ell$ directed rooted descriptions, while all remaining closed walks form $R_{2\ell}$.
\end{proof}

These identities are not needed for the tests above; they record that the nonbacktracking spectrum carries the same cycle content as the test statistic. We now turn to the critical line, where that content is just barely enough for detection.

\subsection{The critical regime: detection, Gaussian limit, and polynomial scale}
\label{sec:critical}

On the line $\kap\rhoPar^2=1$ the subcritical second moment diverges, while the fixed-length supercritical test degenerates because $\rhoPar^{4\ell}\mu_\ell$ stays bounded. We first show that detection still succeeds (\Cref{thm:critical-detection}), then locate the truncated likelihood ratio on its log scale (\Cref{thm:critical-scale}), and finally determine the polynomial rate of the full second moment at low density (\Cref{cor:critical-bracket}).

\begin{restatable}[Detection on the critical line]{theorem}{CriticalDetection}
\label{thm:critical-detection}
Take $K\ge2$, $\alpha\in(0,1]$, and $\rhoPar\in(0,1]$ with $\kap\rhoPar^2=1$. Then $\ChiSq(\Pyes\,\|\,\Pno)\to\infty$ and $\TV(\Pyes,\Pno)\to1$. The case $K=2,\alpha=1,\rhoPar=1$ is the exact identity $\ChiSq=n$ in \Cref{thm:perfect-two-matchings}.
\end{restatable}

The divergence in \Cref{thm:critical-detection} is qualitative. The next theorem locates the truncated likelihood ratio on its natural log scale.

\begin{restatable}[Log-scale limit on the critical line]{theorem}{CriticalScale}
\label{thm:critical-scale}
Take $K\ge3$, $\alpha\in(0,1]$, and $\rhoPar\in(0,1)$ with $\kap\rhoPar^2=1$. Let $L_n=\lfloor\log n/(\log\log n)^2\rfloor$ and let $\mathcal G_{n,L_n}$ be the event that the cycles of length at most $2L_n$ are pairwise vertex-disjoint. Under $\Pno$, define $S_n:=\ind[\mathcal G_{n,L_n}]\log\widetilde L_H^{(L_n)}$, the log of the short-cycle projection on $\mathcal G_{n,L_n}$ (where it is positive) and $0$ off that event. Then
\[
  \frac{S_n+\tfrac14\log L_n}{\sqrt{\tfrac12\log L_n}}\xrightarrow{d}\mathcal N(0,1).
\]
In particular $S_n+(\tfrac14)\log L_n=O_p(\sqrt{\log L_n})$, so the typical truncated likelihood ratio is $L_n^{-1/4+o(1)}$. Since $\log L_n=\log\log n-2\log\log\log n+O(1)$, the $\sqrt{\log\log n}$ scaling stated in the abstract is equivalent.
\end{restatable}

The Gaussian limit describes the logarithm of the truncated ratio. The polynomial size of the untruncated second moment is a separate question, and at low density the exposure submultiplicativity of \Cref{lem:matching-exposure}(b) matches it to $n^{1/4}$.

\begin{restatable}[Critical second-moment bracket]{corollary}{CriticalBracket}
\label{cor:critical-bracket}
Take $K\ge3$, $\alpha\in(0,1/2]$, and $\rhoPar\in(0,1]$ with $\kap\rhoPar^2=1$. There are constants $c,C>0$, depending only on $\alpha,K$, such that for every large $n$
\[
  c\,n^{1/4}\le 1+\ChiSq(\Pyes\,\|\,\Pno)\le C n^{1/4}.
\]
For $K=3$ this is the single point $\alpha=1/2$, $\rhoPar=1$. For $K\ge4$ and $\rhoPar<1$ the same bound holds on the whole critical segment inside $\alpha\le1/2$.
\end{restatable}

The short-cycle projection diverges on the critical line because $\sum_{\ell\le L}\mu_\ell\rhoPar^{4\ell}=\tfrac12\log L+O(1)$, while the null second moment is controlled by disjoint cycle packings; the proofs of \Cref{thm:critical-detection,thm:critical-scale,cor:critical-bracket} are in \Cref{app:deferred-proofs}.

%% file: figures/regime-map.tex
% shortcut: K=4 schematic (kappa = 3 alpha); redraw with a K-slider if the paper ever needs per-K phase maps.
\begin{tikzpicture}
\tikzset{reglabel/.style={font=\fontsize{6.3pt}{7.3pt}\selectfont,color=PaperInk,inner sep=1pt}}
\begin{axis}[
  width=\textwidth-40pt,height=7.6cm,
  scale only axis,xmin=0,xmax=1,ymin=0,ymax=1,
  xlabel={$\alpha$},ylabel={$\rhoPar$},
  xtick={0,0.33333,0.5,1},xticklabels={$0$,$\tfrac13$,$\tfrac12$,$1$},ytick={0,0.5,1},
  tick label style={font=\scriptsize},label style={font=\small},
  axis line style={PaperInk!70},tick style={PaperInk!70},
  grid=none,clip=true,
  every axis plot/.append style={line join=round},
]
% Fills: white = supercritical kappa rho^2 > 1.  Gold (deeper) = sharp n-uniform Chi^2 bound
% (alpha <= 1/2 and kappa rho^2 < 1, which is all of rho for alpha <= 1/3); gold (light) = e-scaled
% bound; lavender = subcritical with asymptotic limit only.
\addplot[draw=none,fill=PaperNavigationLight,domain=0.33333:1,samples=200] {1/sqrt(3*x)} \closedcycle;
\fill[PaperGold!22] (axis cs:0,0) rectangle (axis cs:0.33333,1);
\addplot[draw=none,fill=PaperGold!22,domain=0.33333:0.5,samples=100] {1/sqrt(3*x)} \closedcycle;
\fill[PaperGold!22] (axis cs:0,0) rectangle (axis cs:0.5,0.8165);
\addplot[draw=none,fill=PaperGold!8,domain=0.5:1,samples=200] {1/sqrt(3*2.718281828*x)} \closedcycle;
% Boundaries. Both kappa curves start at (alpha,rho) = (1/3,1).
\addplot[PaperAccentDark,very thick,domain=0.33333:1,samples=200] {1/sqrt(3*x)}
  node[pos=0.10,sloped,below,reglabel,color=PaperAccentDark]{$\kap\rhoPar^2=1$};
\addplot[PaperAccentDark,dashed,thick,domain=0.33333:1,samples=200] {exp(-0.25*ln(3*x))}
  node[pos=0.22,sloped,above,reglabel,color=PaperAccentDark]{$\kap\rhoPar^4=1$};
\addplot[PaperGold!70!black,densely dotted,thick,domain=0.5:1,samples=200] {1/sqrt(3*2.718281828*x)}
  node[pos=0.24,sloped,below,reglabel,color=PaperGold!50!black]{$e\kap\rhoPar^2=1$};
\addplot[PaperNavigation,densely dotted,domain=0:1,samples=2] {0.57735}
  node[pos=0.03,anchor=south west,reglabel,color=PaperNavigation]{$(K{-}1)\rhoPar^2=1$: perfect matching (\cref{thm:perfect-all-matchings})};
% Region labels (one node per line: forced line breaks inside text-width nodes give underfull boxes)
\node[anchor=east,reglabel] at (axis cs:0.99,0.968) {centralized strong detection: $\TV\to1$};
\node[anchor=east,reglabel] at (axis cs:0.99,0.932) {when $\kap\rhoPar^2>1$};
\node[anchor=east,reglabel] at (axis cs:0.99,0.740) {adaptive upper bound $n^{1/2+2c+\varepsilon}$ queries};
\node[anchor=east,reglabel] at (axis cs:0.99,0.704) {(\cref{thm:adaptive-noisy-upper})};
\node[anchor=west,reglabel] at (axis cs:0.60,0.550) {no $n$-uniform $\ChiSq$ bound};
\node[anchor=west,reglabel] at (axis cs:0.60,0.487) {adaptive: $\Omega(\sqrt{n\log n})$ only};
\node[anchor=west,reglabel] at (axis cs:0.56,0.235) {$e$-scaled $n$-uniform bound};
\node[anchor=west,reglabel] at (axis cs:0.56,0.199) {(\cref{thm:exposure-e})};
\node[anchor=west,reglabel] at (axis cs:0.03,0.345) {sharp $n$-uniform bound};
\node[anchor=west,reglabel] at (axis cs:0.03,0.309) {$\ChiSq\le\Bchi$ (\cref{thm:sharp-subcritical})};
\node[anchor=south west,reglabel] at (axis cs:0.03,0.085) {$\kap\rhoPar^2<1$: $\ChiSq\to\Bchi$, $L_H\Rightarrow W$};
\end{axis}
\end{tikzpicture}

%% file: sections/local.tex
\section{Local detection on a hidden support: barriers and a sublinear detector}
\label{sec:local}

We now restrict what the observer sees. A blind probe receives the radius-$R$ ball of roots chosen independently of $(H,Y)$; an adaptive algorithm chooses each query vertex from its history but never sees the support $H$. Neither model is a function of $\kap\rhoPar^2$ alone (\Cref{fig:regime-map}): what matters is whether the observer can locate a cycle on a hidden support at all. Blind probes come first (\Cref{sec:blind-probes}); adaptive neighbor queries follow in four steps: the birthday-scale baseline that every such algorithm must beat (\Cref{sec:adaptive-birthday}), the logarithmic barrier at fixed noise (\Cref{sec:adaptive-noisy}), a sublinear upper bound when $\kap\rhoPar^4>1$ (\Cref{sec:adaptive-noisy-upper}), and the tight endpoint complexities together with the vanishing-noise window (\Cref{sec:adaptive-endpoints}).

\subsection{Blind fixed-radius probes: a linear barrier}
\label{sec:blind-probes}

A blind probe cannot choose its roots near a cycle, so it must cover a constant fraction of the graph before a cycle is likely to appear.

\begin{restatable}[Linear-root barrier for every fixed probe radius]{theorem}{VertexProbe}
\label{thm:vertex-probe}
Fix $K\ge2$, integers $R\ge0$ and $s\ge1$, $\alpha\in(0,1/2]$, and $\rhoPar\in[0,1]$. Choose $\mathbf w=(w_1,\dots,w_s)$ independently of $(H,Y)$, put $\Ball(w,R):=\{x\in U\cup V:\distH(w,x)\le R\}$ and $S:=\bigcup_i\Ball(w_i,R)$, and let $O_{S,R}:=(H,\mathbf w,Y_{E(H[S])})$. Define $\lam:=K\alpha$, $A_R:=\sum_{d=0}^R\lam^d$, $B_R:=\sum_{L=1}^{2R+1}\lam^L$, and $C_{\alpha,K,R}:=A_RB_R$. Then, whenever $C_{\alpha,K,R}s<n$,
\begin{align*}
  \TV(\Pyes(O_{S,R}),\Pno(O_{S,R}))
  &\le\frac{sK^{R+1}}n\sum_{\ell=1}^R\ell\mu_\ell\\
  &\quad+\frac12\left[-\ln\!\left(1-\frac{C_{\alpha,K,R}s}{n}\right)-\frac{C_{\alpha,K,R}s}{n}\right].
\end{align*}
The first term is zero at $R=0$. Thus the advantage is $O_{\alpha,K,R}(s/n+s^2/n^2)$, and constant advantage requires $s=\Omega_{\alpha,K,R}(n)$.
\end{restatable}

The observation $O_{S,R}$ hands the observer the full support $H$ together with the labels on $H[S]$, deliberately strengthening the oracle: a genuine radius-$R$ probe exposes only the edges of $H[S]$ found by BFS from $\mathbf w$ (none at $R=0$), and $H$ has the same law under both hypotheses, so the extra support carries no signal. The upper bound in \Cref{thm:vertex-probe} therefore holds a fortiori for the genuine probe, while the radius-zero lower bound in \Cref{cor:vertex-probe-exact}, stated for the strengthened oracle, shows that the linear-root barrier is tight for it.

\begin{proof}[Proof sketch]
On a forest, the label laws coincide. A multi-source BFS forest partitions $S$ into vertex-disjoint rooted trees. A cycle either closes inside one tree, bounded by counting radius-$R$ balls that meet a cycle of length at most $2R$, or contracts to a cycle on $k\ge2$ trees. For the latter, the $k$ root-to-LCA paths have at most $A_R^k$ choices and the $k$ connecting path segments have at most $(B_R/n)^k$ choices; there are at most $s^k/(2k)$ rooted cycles up to direction and rotation. Summing over $k\ge2$ gives the second term. The full witness construction is in \Cref{app:deferred-proofs}.
\end{proof}

At radius zero the witness count becomes exact, and the next corollary extracts from it a constant advantage from a linear number of roots.

\begin{restatable}[Exact radius-zero bound and linear-scale signal]{corollary}{VertexProbeExact}
\label{cor:vertex-probe-exact}
Under \Cref{thm:vertex-probe} with $R=0$, fix any realization of $\mathbf w$ and let $s_U,s_V$ be the distinct selected vertices in the two parts and $x:=s^2/(4n^2)$. Then
\[
  \Pr(H[S]\text{ has a cycle})
  \le\sum_{\ell=1}^{\min(s_U,s_V)}\frac{\ffact{s_U}{\ell}\ffact{s_V}{\ell}}{2\ell}\abs{\Col_{2\ell}(K)}\left(\frac{\alpha}{n}\right)^{2\ell}
  \le\sum_{\ell=1}^{\infty}\mu_\ell x^\ell.
\]
When $\kap^2x<1$, the last sum equals $-\tfrac12\ln(1-\kap^2x)-\tfrac{K-1}{2}\ln(1-\alpha^2x)$; otherwise it is $+\infty$ and the probability bound is trivial.
If $s=\lfloor cn\rfloor$ with $c\in(0,2]$ split as evenly as possible between $U,V$, let $M_1:=\abs{\Cyc_1(H[S])}$ and $N:=\E_HM_1=s_Us_V\binom K2(m/n^2)^2=\Theta_{\alpha,K}(c^2)$. Then
\[
  \TV(\Pyes(O_S),\Pno(O_S))\ge\frac{\rhoPar^2}{2}\Pr_H(M_1\ge1)
  \ge\frac{\rhoPar^2}{2}\frac{N}{1+N}-O_{\alpha,K}(n^{-1})
  =\Omega_{\alpha,K}(c^2\rhoPar^2).
\]
\end{restatable}

\begin{proof}[Proof sketch]
The expectation bound counts cycles through selected vertices and uses $s_Us_V\le s^2/4$. For the linear-scale statement, choose the lexicographically least parallel $2$-cycle when $M_1\ge1$. Its character is $+1$ with probability $1/2$ under the null and $(1+\rhoPar^2)/2$ under the planted law. Paley--Zygmund then gives the explicit advantage lower bound. Details are in \Cref{app:deferred-proofs}.
\end{proof}

Blind probes therefore need a constant fraction of the vertex set, so a sublinear observer must instead adapt its queries to what it has seen.

\subsection{Adaptive neighbor queries: the birthday barrier}
\label{sec:adaptive-birthday}

An adaptive neighbor query reveals an entire slot neighborhood, so a better dependence on $n$ is a priori possible; the next theorem gives the birthday-scale baseline that every such algorithm must beat.

\begin{restatable}[Adaptive neighbor-query barrier with hidden support]{theorem}{AdaptiveProbe}
\label{thm:adaptive-probe}
Fix $K\ge2$, $\alpha\in(0,1]$, $\rhoPar\in[0,1]$, and an integer $q\ge1$ with $q\le n/(2(K+1))$, and let $(H,Y)$ follow \Cref{def:matching-support}. Suppose the support $H$ is hidden. At each round $t$, a deterministic adaptive algorithm chooses a vertex $w_t$ using only its observation history $\Pi_{t-1}$ and learns the matching status, neighbor, and label of every edge incident to $w_t$ in all $K$ slots. Then
\[
  \TV(\Pyes(\Pi_q),\Pno(\Pi_q))\le\frac{2K(K+1)q^2}{n}.
\]
Consequently, any adaptive algorithm with constant distinguishing advantage requires $q=\Omega_K(\sqrt n)$ queries. Convexity of $\TV$ extends the same bound to randomized adaptive algorithms.
\end{restatable}

\begin{proof}[Proof sketch]
On the event that the revealed graph is a forest, the next query has the same support and label distribution under both hypotheses. It therefore suffices to bound the probability that the revealed graph becomes cyclic. At step $t$ in slot $j$, a newly matched partner is uniform among at least $n-(t-1)$ available opposite vertices by exchangeability. At most $(K+1)t$ vertices have been seen, so the cycle-closing probability is at most $2(K+1)t/n$. Summing over $j\in[K]$ and $t\in[q]$ gives $K(K+1)q(q+1)/n\le2K(K+1)q^2/n$. The full coupling is in \Cref{app:deferred-proofs}.
\end{proof}

The birthday bound ignores the labels: it only counts the chance that the exploration closes a cycle, whatever the cycle's sign. Noise enters through the signed weight of that cycle, which is what the next subsection quantifies.

\subsection{Fixed noise: the logarithmic barrier}
\label{sec:adaptive-noisy}

The proof isolates the mechanism behind the logarithmic gain. Label information enters only through rounds that raise the revealed cycle rank: on a forest history the two label laws coincide. Conditional on such a round, the posterior ratio is a boundary-partition-function ratio on the revealed graph, and pruning unmarked trees and suppressing degree-two paths compresses the history into a weighted kernel of size $O(\beta+K)$, where $\beta$ is the cycle rank.

\begin{restatable}[Adaptive second moments on a girth- and cycle-rank-controlled event]{lemma}{AdaptiveKernelBound}
\label{lem:adaptive-kernel-bound}
Fix $K\ge2$ and $\rhoPar\in[0,1)$. There is a constant $A_{K,\rhoPar}>1$ such that the following holds for every deterministic adaptive neighbor-query algorithm and all integers $L,B\ge1$. Let $G_t$ be the revealed graph after round $t$, let $\beta_t:=|E(G_t)|-|V(G_t)|+c(G_t)$ be its cycle rank, and define
\[
  \mathcal G_{q,L,B}:=\{G_q\text{ has no cycle of length at most }2L,\ \beta_q\le B\}.
\]
Let $L_q:=d\Pyes(\Pi_q)/d\Pno(\Pi_q)$. Then
\[
  \E_{\NO}[L_q^2\ind[\mathcal G_{q,L,B}]]
  \le \exp\!\left(B A_{K,\rhoPar}^{B+1}\rhoPar^{4L}\right).
\]
\end{restatable}

\begin{proof}[Proof of \Cref{lem:adaptive-kernel-bound}]
The proof has six steps: the filtration and support transitions, the posterior boundary correlations, the vanishing of rank-nonincreasing rounds, the kernel reduction, the partition-function bound, and the supermartingale.

\emph{Step 1: filtration and support transitions.}
Let $\mathcal F_{t-1}:=\sigma(\Pi_{t-1})$ be the complete history before round $t$, including previous queries, revealed support (with exposed empty slots), and labels; the next query $w_t$ is $\mathcal F_{t-1}$-measurable. Let $S_t$ be the set of newly revealed edge occurrences and $Y_t$ their labels. Write $H_{\mathrm{rev}}$ for the revealed support, $G:=G_{t-1}$, and $Y_{E(G)}$ for the past labels. Under $\Pyes$, the labels $Y_{E(G)}$ are a function of the signs and of the edge noise on $E(G)$ only, and the unrevealed support is independent of $(\sigma,Y_{E(G)})$ given $H_{\mathrm{rev}}$; under $\Pno$ the labels are uniform and independent of $H$. Hence for every support outcome $s$,
\[
  \Pyes\bigl(S_t=s\mid\sigma,H_{\mathrm{rev}},Y_{E(G)}\bigr)
  =\PH\bigl(S_t=s\mid H_{\mathrm{rev}}\bigr)
  =\Pno\bigl(S_t=s\mid H_{\mathrm{rev}},Y_{E(G)}\bigr),
\]
and integrating over the posterior of $\sigma$ given $\mathcal F_{t-1}$ gives $\Pyes(S_t=s\mid\mathcal F_{t-1})=\Pno(S_t=s\mid\mathcal F_{t-1})$. Thus $S_t$ has the same conditional law under $\Pyes$ and $\Pno$, although its marginal law after label-adaptive queries need not be the same.

\emph{Step 2: posterior boundary correlations.}
Let $\nu_h$ be the planted posterior on $\sigma$ after history $h$. The new support does not change this posterior. Given $S_t=s$, the planted predictive law $Q_{h,s}$ of the new labels and the uniform law $U_s$ therefore satisfy
\[
  \frac{Q_{h,s}(y)}{U_s(y)}
  =\sum_{F\subseteq s}\rhoPar^{|F|}a_{h,F}\chi_F(y),
  \qquad
  a_{h,F}:=\E_{\nu_h}\!\left[\prod_{v\in\partial F}\sigma_v\right],
\]
where $\partial F$ is the odd-degree boundary and $\chi_F(y)=\prod_{e\in F}y_e$. Orthonormality under $U_s$ gives
\[
  \Xi_t:=\ChiSq(Q_{h,s}\,\|\,U_s)
  =\sum_{\varnothing\ne F\subseteq s}\rhoPar^{2|F|}a_{h,F}^2.
\]

\emph{Step 3: rank-nonincreasing rounds contribute nothing.}
We claim that if $\beta(G_t)=\beta(G_{t-1})$ then $a_{h,F}=0$ for every nonempty $F\subseteq S_t$, so that $Q_{h,s}=U_s$ and $\Xi_t=0$. Fix such an $F$ and put $B_0:=\partial F$. Since every edge of $S_t$ is incident to the queried vertex $w_t$, we have $B_0\subseteq\{w_t\}\cup\{v_e:e\in F\}$, where $v_e$ is the partner of $w_t$ on $e$, and $w_t\in B_0$ exactly when $|F|$ is odd. If $B_0\not\subseteq V(G_{t-1})$, then some vertex of $B_0$ has a fresh uniform prior under $\nu_h$, independent of $V(G_{t-1})$, and $a_{h,F}=0$. So assume $B_0\subseteq V(G_{t-1})$. If two partners $v_e\ne v_{e'}$ lie in the same component of $G_{t-1}$, or if $w_t\in V(G_{t-1})$ and some $v_e$ lies in the component of $w_t$, then $F$ together with the connecting path in $G_{t-1}$ contains a cycle, so $\beta(G_t)>\beta(G_{t-1})$, a contradiction. Hence every component of $G_{t-1}$ meets $B_0$ in at most one vertex, and since $B_0\ne\emptyset$ some component meets it in exactly one vertex. Flipping all spins in that component leaves the prior invariant and reverses the sign of $\prod_{v\in B_0}\sigma_v$, so $a_{h,F}=0$.

\emph{Step 4: kernel reduction.}
Henceforth the round is cycle-rank increasing and $\mathcal G_{t,L,B}$ holds. If $F\ne\varnothing$ and $B_0=\varnothing$, then $F\subseteq S_t$ is Eulerian; since every edge of $S_t$ is incident to $w_t$ and each slot is a matching, every other endpoint of $F$ must receive edges of $F$ in at least two slots, so $F$ contains a parallel $2$-cycle, contradicting $\mathcal G_{t,L,B}$ for $L\ge1$. Hence every contributing $F$ has $B_0\ne\varnothing$. If some component of $G$ meets $B_0$ in an odd number of vertices, flipping all spins in that component leaves the prior invariant, so $a_{h,F}=0$; we may thus assume that every component meeting $B_0$ contains at least two marked vertices. On the old revealed graph $G$, mark $B_0$ and delete every connected component disjoint from $B_0$. Summing out unmarked leaves removes every tree attachment, and we then repeatedly suppress unmarked internal vertices of paths until none remains: a path of length $\ell$ and character $\chi$ becomes an edge of weight $A=\rhoPar^\ell\chi$. This produces a marked weighted kernel $\Gamma_{B_0}$ in which every unmarked vertex has degree at least three and every marked vertex degree at least one. Writing $N,m_\Gamma,c$ for its numbers of vertices, edges, and components, we have $2m_\Gamma\ge3(N-|B_0|)+|B_0|$ and $c\le|B_0|/2$ (every component contains at least two marked vertices). The first inequality gives $N\le\tfrac23m_\Gamma+\tfrac23|B_0|$, whence $\beta(\Gamma)=m_\Gamma-N+c\ge\tfrac13m_\Gamma-\tfrac23|B_0|+c$; discarding the nonnegative term $c$,
\[
  m_\Gamma\le3\beta(\Gamma)+2|B_0|-3c\le3\beta(\Gamma)+2|B_0|,
  \qquad
  N=m_\Gamma-\beta(\Gamma)+c\le3\beta(\Gamma)+\tfrac52|B_0|.
\]
Deleting tree attachments, deleting components disjoint from $B_0$, and suppressing unmarked degree-two vertices do not increase the cycle rank, so $\beta(\Gamma)\le\beta(G_{t-1})$; hence the kernel has $O(\beta(G_{t-1})+|B_0|)$ vertices and edges. Suppressing unmarked vertices may create self-loops and parallel edges. A self-loop $e$ has $\partial e=\emptyset$, so $Z_{\Gamma,B}=(1+A_e)Z_{\Gamma\setminus e,B}$ for every $B$; it cancels in every ratio, and we delete all self-loops before defining $Z_{\Gamma,B}$. Deleting a loop lowers $m_\Gamma$ and $\beta(\Gamma)$ by one and leaves $\beta(G_{t-1})$ unchanged, so the bounds $m_\Gamma\le3\beta(G_{t-1})+2|B_0|$ and $\beta(\Gamma)\le\beta(G_{t-1})$ obtained before deletion remain valid, and the factor $(1-\rhoPar)^{-2\beta(\Gamma)}$ in \eqref{eq:kernel-ratio} is at most $(1-\rhoPar)^{-2\beta(G_{t-1})}$ as before. We keep parallel edges in $\Gamma$: a parallel class of size $r$ contributes $2^r$ subsets to $Z_{\Gamma,B}$, which is covered by the factor $2^{m_\Gamma}$ in \eqref{eq:kernel-ratio} and only enlarges its right side. Equations~\eqref{eq:kernel-denominator}--\eqref{eq:kernel-ratio} are read with these conventions. For any even vertex set $B$, define
\[
  Z_{\Gamma,B}(A):=\sum_{\substack{J\subseteq E(\Gamma)\\\partial J=B}}A^J,
  \qquad A^J:=\prod_{e\in J}A_e.
\]
Each reduction step sums over spins that factor out of the ratio, so $a_{h,F}=Z_{\Gamma,B_0}/Z_{\Gamma,\emptyset}$.

\emph{Step 5: partition-function bound.}
Let $R$ be a feedback edge set of $\Gamma$, so that deleting $R$ leaves a forest. Since $|A_e|\le\rhoPar<1$, every factor $1+A_e\tau_x\tau_y$ ($e=\{x,y\}$) is at least $1-|A_e|>0$ for every $\tau$, so the factors indexed by $R$ may be bounded pointwise in $\tau$ while the remaining product stays nonnegative; after averaging over $\tau$, the normalized partition function of the forest $E(\Gamma)\setminus R$ is exactly $1$ (only the empty Eulerian subset survives). Consequently,
\begin{equation}
  Z_{\Gamma,\emptyset}
  =2^{-N}\sum_{\tau\in\{\pm1\}^{V(\Gamma)}}
  \prod_{e=\{x,y\}\in E(\Gamma)}(1+A_e\tau_x\tau_y)
  \ge \prod_{e\in R}(1-|A_e|)
  \ge (1-\rhoPar)^{\beta(\Gamma)}.
  \label{eq:kernel-denominator}
\end{equation}
The last inequality uses that a minimum feedback edge set has size $\beta(\Gamma)$. On the other hand, every $J$ with $\partial J=B$ contains a forest $T\subseteq J$ with $\partial T=B$, obtained by deleting cycles of $J$; then $C:=J\setminus T$ is Eulerian; since the cycle space of $\Gamma$ has dimension $\beta(\Gamma)$, for a fixed $T$ there are at most $2^{\beta(\Gamma)}$ such $J$. Since $|A_e|\le\rhoPar<1$ gives $|A^J|\le|A^T|$, and a forest with $\partial T=B$ is a subset of $E(\Gamma)$, we obtain $|Z_{\Gamma,B}|\le2^{\beta(\Gamma)}\sum_T|A^T|\le2^{m_\Gamma}\sum_T|A^T|$; Cauchy--Schwarz over the at most $2^{m_\Gamma}$ forests then yields
\begin{equation}
  \left(\frac{Z_{\Gamma,B}}{Z_{\Gamma,\emptyset}}\right)^2
  \le 2^{3m_\Gamma}(1-\rhoPar)^{-2\beta(\Gamma)}
  \sum_{\substack{T\subseteq E(\Gamma)\\T\text{ forest},\,\partial T=B}}
  |A^T|^2.
  \label{eq:kernel-ratio}
\end{equation}
If $\ell(T)$ is the number of edges of $G$ represented by the kernel forest $T$, that is, the total length of the paths suppressed into its edges, then $|A^T|^2=\rhoPar^{2\ell(T)}$. Expanding those kernel edges back into their paths gives a subforest $\widetilde T\subseteq E(G)$ of the \emph{old} graph with $\partial\widetilde T=\partial T=\partial F$; the expansion is a forest because distinct kernel edges represent internally vertex-disjoint simple paths in $G$. Since $F\subseteq S_t$ consists of new edges and $\widetilde T$ of old ones, the two are edge-disjoint, and outside $B_0$ both $F$ and $\widetilde T$ have even degrees while on $B_0$ both have odd degrees; hence $F\sqcup\widetilde T$ is a nonempty Eulerian subgraph of $G_t$ (the case $B_0=\emptyset$ was excluded above on $\mathcal G_{t,L,B}$). On $\mathcal G_{t,L,B}$ every nonempty Eulerian subgraph has length greater than $2L$, so $|F|+\ell(T)>2L$, and the total weight factor $\rhoPar^{2|F|}|A^T|^2=\rhoPar^{2(|F|+\ell(T))}$ is at most $\rhoPar^{4L}$. Conditionally on $(\mathcal F_{t-1},S_t)$, the revealed graph $G$ and its kernel $\Gamma_{B_0}$ are fixed, so no sum over kernel templates is needed. Since $\beta_t\ge1$ on a cycle-rank-increasing round and $|B_0|\le|F|+1\le K+1$ (every edge of $S_t$ is incident to the queried vertex $w_t$, so $B_0$ consists of at most $|F|$ old partners plus $w_t$ itself when its $F$-degree is odd), the kernel has $\beta_{t-1}+|B_0|\le(K+1)\beta_t=O_K(\beta_t)$ edges and vertices; the subsets $F\subseteq S_t$ number at most $2^K$, and a forest $T$ with $\partial T=B$ has at most $2^{m_\Gamma}\le\exp(O_K(\beta_t))$ choices. Tracking the constants, \eqref{eq:kernel-ratio} contributes $(1-\rhoPar)^{-2\beta_t}$ and these counts contribute $\exp(O_K(\beta_t))$, so one may take $A_{K,\rhoPar}=C_K(1-\rhoPar)^{-2}$. Combining \eqref{eq:kernel-ratio} with these counts gives a constant $A_{K,\rhoPar}$ such that, on a cycle-rank-increasing round,
\[
  \Xi_t\le A_{K,\rhoPar}^{\beta_t+1}\rhoPar^{4L}.
\]
All other rounds contribute zero, and there are at most $\beta_q\le B$ contributing rounds on the good event. Thus $\sum_{t\le q}\Xi_t\le B A_{K,\rhoPar}^{B+1}\rhoPar^{4L}$ there.

\emph{Step 6: supermartingale.}
Let $\Lambda_t:=Q_{\mathcal F_{t-1},S_t}/U_{S_t}$ be the conditional label likelihood ratio. Support transitions cancel in $L_q=\prod_{t=1}^q\Lambda_t$, and $\E_{\NO}[\Lambda_t^2\mid\mathcal F_{t-1},S_t]=1+\Xi_t$. For $0\le t\le q$ let $\mathcal G_{t,L,B}:=\{G_t\text{ has no cycle of length at most }2L,\ \beta_t\le B\}$, so that $\mathcal G_{q,L,B}$ is the event in the statement. The events are prefix-decreasing, $\mathcal G_{t,L,B}\subseteq\mathcal G_{t-1,L,B}$, because cycle rank is nondecreasing and a short cycle persists once revealed; and $G_t$, $\beta_t$ are $\mathcal F_t$-measurable. Put $M:=A_{K,\rhoPar}^{B+1}\rhoPar^{4L}$ and define, for $0\le t\le q$,
\[
  U_t:=L_t^2 e^{(B-\beta_t)M}\ind[\mathcal G_{t,L,B}].
\]
Conditional on $(\mathcal F_{t-1},S_t)$, both $\beta_t$ and $\ind[\mathcal G_{t,L,B}]$ are determined, and $\beta_t\le B$ on $\mathcal G_{t,L,B}$. If $\beta_t=\beta_{t-1}$ then $\Xi_t=0$; otherwise, on $\mathcal G_{t,L,B}$,
\[
  1+\Xi_t\le\exp\!\bigl(A_{K,\rhoPar}^{\beta_t+1}\rhoPar^{4L}\bigr)\le e^M
  \le e^{(\beta_t-\beta_{t-1})M}.
\]
In both cases $(1+\Xi_t)e^{(B-\beta_t)M}\le e^{(B-\beta_{t-1})M}$, while prefix-decreasingness gives $\ind[\mathcal G_{t,L,B}]\le\ind[\mathcal G_{t-1,L,B}]$. Hence $\E_{\NO}[U_t\mid\mathcal F_{t-1},S_t]\le U_{t-1}$, and taking the conditional expectation over $S_t$ shows that $(U_t)$ is a supermartingale. Therefore
\[
  \E_{\NO}[L_q^2\ind[\mathcal G_{q,L,B}]]
  \le \E_{\NO}[U_q]\le U_0=e^{BM}
  =\exp\!\left(B A_{K,\rhoPar}^{B+1}\rhoPar^{4L}\right),
\]
which is the claimed bound.
\end{proof}

The exponent $BA_{K,\rhoPar}^{B+1}\rhoPar^{4L}$ is small only once $L$ exceeds a constant times $\log B$ at fixed $\rhoPar<1$. An exploration with $q\ll\sqrt{n\log n}$ queries reaches generation $L$ and cycle rank $B$ with the required smallness, which is what turns the birthday scale into a logarithmic one.

\begin{restatable}[Fixed-noise logarithmic adaptive-query barrier]{theorem}{AdaptiveNoisyLogBarrier}
\label{thm:adaptive-noisy-log-barrier}
Fix $K\ge2$, $\alpha\in(0,1]$, and $\rhoPar\in[0,1)$ in the hidden-support adaptive neighbor-query model of \Cref{thm:adaptive-probe}. There is a constant $c_{K,\rhoPar}>0$, depending only on $K$ and $\rhoPar$, such that if $q=q(n)$ satisfies $q\le n/(2(K+1))$ and
\[
  q\le c_{K,\rhoPar}\sqrt{n\log n},
\]
then $\TV(\Pyes(\Pi_q),\Pno(\Pi_q))\to0$ for every deterministic adaptive algorithm. In particular $q=o(\sqrt{n\log n})$ suffices, and constant distinguishing advantage requires $q=\Omega_{K,\rhoPar}(\sqrt{n\log n})$. The case $\rhoPar=0$ is trivial since the two laws coincide; for $\rhoPar\in(0,1)$ one may take
\[
  c_{K,\rhoPar}:=\Bigl(\frac{\log(1/\rhoPar)}{64\,K(K+1)\log K\cdot\log A_{K,\rhoPar}}\Bigr)^{1/2},
\]
with $A_{K,\rhoPar}$ as in \Cref{lem:adaptive-kernel-bound}. Since the proof of that lemma allows $A_{K,\rhoPar}=C_K(1-\rhoPar)^{-2}$ with $C_K\ge1$, one has $\log A_{K,\rhoPar}=\log C_K+2\log(1/(1-\rhoPar))=\Theta_K(\log(e/(1-\rhoPar)))$ uniformly for $\rhoPar\in(0,1)$, so $c_{K,\rhoPar}=\Theta_K\bigl(\sqrt{\log(1/\rhoPar)/\log(e/(1-\rhoPar))}\bigr)$; in particular $c_{K,\rhoPar}^2\asymp_K(1-\rhoPar)/\log(1/(1-\rhoPar))\to0$ as $\rhoPar\uparrow1$, while $c_{K,\rhoPar}=\Theta_K(\sqrt{\log(1/\rhoPar)})$ as $\rhoPar\downarrow0$. The same conclusion holds for randomized adaptive algorithms.
\end{restatable}

\begin{proof}[Proof sketch]
Only rounds that increase the revealed cycle rank contribute label information; \Cref{lem:adaptive-kernel-bound} bounds their conditional second moments on the girth- and rank-controlled event $\mathcal G_{q,L,B}$ by $\exp(BA_{K,\rhoPar}^{B+1}\rhoPar^{4L})$. Sequential matching exposure gives a short-cycle probability $O_K(qK^{2L}/n)$ and the cycle-rank exponential moment $\E e^{\beta_q}\le\exp(O_K(q^2/n))$. Truncating at $L=\Theta(\log n)$ and $B=\Theta(\eta+\log\log n)$, where $\eta=O_K(q^2/n)$ is the expected cycle-rank increment, makes the truncated second moment tend to one as soon as $q\le c_{K,\rhoPar}\sqrt{n\log n}$, and both truncation probabilities tend to zero; Cauchy--Schwarz on $\mathcal G_{q,L,B}$ and the complement probabilities give $\TV\to0$. Tracking the constants is what produces the stated $c_{K,\rhoPar}$. The complete argument is in \Cref{app:deferred-proofs}.
\end{proof}

\subsection{A sublinear adaptive detector when $\kap\rhoPar^4>1$}
\label{sec:adaptive-noisy-upper}

The lower bound is specific to fixed noise, and it is not tight everywhere: once $\kap\rhoPar^4>1$, a label-blind exploration finds many mutually independent signed cycles of weight $n^{-o(1)}$ with a polynomial saving over the linear centralized cost. The condition $\kap\rhoPar^4>1$ is a \emph{sufficient} condition for this detector, not a proven sharp threshold for adaptive detection. The algorithm never looks at a label until the final test, so its support exploration has the same law under both hypotheses; only the test itself depends on $\rhoPar$.

\begin{restatable}[Sublinear adaptive detection above $\kap\rhoPar^4=1$]{theorem}{AdaptiveNoisyUpper}
\label{thm:adaptive-noisy-upper}
Fix $K\ge3$, $\alpha\in(0,1]$, and $\rhoPar\in(0,1)$ with $\kap\rhoPar^4>1$ in the hidden-support adaptive neighbor-query model of \Cref{thm:adaptive-probe}, and put
\[
  c:=\frac{\log(1/\rhoPar)}{\log\kap}\in(0,\tfrac14).
\]
For every $\varepsilon\in(0,\tfrac12-2c)$ there is a deterministic adaptive algorithm that queries all $K$ matching slots of each chosen vertex, does not read any label before its final test, makes at most $n^{1/2+2c+\varepsilon}$ queries, and satisfies
\[
  \TV\bigl(\Pyes(\mathrm{Out}_n),\Pno(\mathrm{Out}_n)\bigr)\longrightarrow1.
\]
The implied constants depend only on $\alpha,K$. In particular, whenever $\kap\rhoPar^4>1$ the linear barrier $O(n)$ is beaten by a polynomial factor (the exponent $1/2+2c$ is still above the birthday scale $1/2$, as it must be by \Cref{thm:adaptive-probe}), and the certified exponent $1/2+2c$ is strictly below $1$; the complexity is $\Theta(\sqrt n)$ at $\rhoPar=1$ (\Cref{thm:adaptive-noiseless-upper}) and decreases continuously from $1$ towards $1/2$ as $\rhoPar\uparrow1$ along $\kap\rhoPar^4>1$.
\end{restatable}

\begin{proof}[Proof sketch]
Recall $\kappa=\kap=\alpha(K-1)$. A skeleton BFS of depth $d$ from one root has frontier $\kappa^d$ with constant probability, where $\kappa^d\asymp n^{2c+\varepsilon/2}$. From each of these $\kappa^d$ vertices a subtree of depth $s$ is grown, with $s$ chosen so that $\kappa^s\asymp\sqrt{C_Kn}$. Inside one subtree of $Z\asymp\kappa^s$ depth-$s$ vertices, a sequential exposure of the depth-$s$ slots produces, with constant probability, a cycle $C$ of length at most $2s+2$: the roughly $(K-1)\kappa^s$ unrevealed slot incidences of earlier children face $\Theta(\kappa^{2s}/n)$ potential partners, which is a constant because $\kappa^{2s}\asymp C_Kn$; $K\ge3$ is what keeps the exposure count ahead of the matched-slot count. Distinct subtrees have disjoint vertex sets, so the resulting cycles are edge-disjoint and their characters $\chi_C=\prod_{e\in C}Y_e$ are independent given $H$ under both laws, with $\E_{\YES}\chi_C=\rhoPar^{|C|}\ge\rhoPar^{2s+2}$ and $\E_{\NO}\chi_C=0$. Since $\rhoPar^{-4s}\asymp(\kappa^s)^{4c}\asymp n^{2c}$, a run succeeds once it collects $N_0:=\lceil40\rhoPar^{-4s-4}\log n\rceil\asymp n^{2c}\log n$ cycles; the fraction $\kappa^d/N_0\asymp n^{\varepsilon/2}/\log n\to\infty$ guarantees this with probability $1-o(1)$ on the skeleton event, by a binomial count over subtrees. Chebyshev under $\Pyes$ and Hoeffding under $\Pno$ give error at most $1/(10\log n)$ and $n^{-5}$; a constant-success-probability run is repeated $O(\log n)$ times from fresh roots, and the total cost is $O(\kappa^d\cdot\kappa^s\cdot\log n)\le n^{1/2+2c+\varepsilon}$. The complete argument, including the depletion analysis for sequential matching exposure, the Galton--Watson couplings, and the independence of the harvested characters, is in \Cref{app:deferred-proofs}.
\end{proof}

Sublinearity of the certified exponent is equivalent to $c<1/4$, i.e.\ to $\kap\rhoPar^4>1$; at $c\uparrow1/4$ the exponent tends to $1$, and for $\kap\rhoPar^4\le1$ no sublinear adaptive upper bound is known. The exponent $1/2+2c$ is strictly larger than the two-root heuristic $1/(2-4c)$ of \Cref{sec:two-root-heuristic}; the loss comes from demanding one cycle per $\Theta(\sqrt n)$-sized subtree, which makes the harvested characters independent, instead of counting all $\Theta(q^2/n)$ cross cycles of the heuristic, whose characters are correlated through shared tree paths (\Cref{sec:two-root-heuristic}).

\subsection{Endpoints: noiseless tightness, two matchings, and the vanishing-noise window}
\label{sec:adaptive-endpoints}

The logarithm is a noise phenomenon: the kernel bound degenerates at $\rhoPar=1$ because $A_{K,1}$ is infinite, and there the birthday scale is attained. Accordingly, the constant $c_{K,\rhoPar}$ in \Cref{thm:adaptive-noisy-log-barrier} shrinks to zero as $\rhoPar\uparrow1$, so the logarithmic gain fades continuously into the noiseless $\sqrt n$ scale; \Cref{cor:noise-window} below makes this transition precise.

\begin{restatable}[Tight noiseless adaptive-query complexity]{theorem}{AdaptiveNoiselessUpper}
\label{thm:adaptive-noiseless-upper}
Fix $\alpha\in(0,1]$ and $K\ge3$ with $\kap>1$, and set $\rhoPar=1$ in \Cref{def:matching-support}. There are $C,c>0$, depending only on $\alpha,K$, such that for all sufficiently large $n$, a two-root adaptive BFS with deterministic restarts uses at most $C\sqrt n$ queries and outputs a negative-cycle certificate with probability at least $c$ under $\Pno$. It never outputs such a certificate under $\Pyes$. Hence this access model has constant distinguishing advantage with $O_{\alpha,K}(\sqrt n)$ queries; together with \Cref{thm:adaptive-probe}, its constant-advantage query complexity at $\rhoPar=1$ is $\Theta_{\alpha,K}(\sqrt n)$.
\end{restatable}

\begin{proof}[Proof sketch]
Grow one exploration tree from each part. A two-sided matching-exposure coupling with offspring means $(K-1)(\alpha\pm\varepsilon_n)$, $\varepsilon_n=1/\log q$, shows that with constant probability both trees have $O(q)$ explored vertices and $\Theta(q)$ frontiers. The Galton--Watson estimate follows from Paley--Zygmund on a suitable generation and Markov on all earlier generations. Continue with $\Theta(q)$ alternating frontier queries. The first cross-tree edge connects the trees and the second closes a cycle; the conditional cross-edge rate is $\Theta(q/n)$, so $q=\Theta(\sqrt n)$ gives at least two cross edges with constant probability. Under $\Pno$, the first cycle has a uniform character because of its final exposed label, whereas every cycle is positive under $\Pyes$ at $\rhoPar=1$. The full exploration and label coupling is in \Cref{app:deferred-proofs}.
\end{proof}

The two-root construction relies on a supercritical frontier, so it needs $\kap>1$ and does not apply at $K=2$. There the revealed graph is a union of paths until a cycle closes, and the linear centralized bound turns out to be tight.

\begin{restatable}[Linear adaptive-query complexity for two matchings]{theorem}{TwoPerfectQuery}
\label{thm:two-perfect-query}
Take $K=2$, any $\alpha\in(0,1]$, and any $\rhoPar\in(0,1]$ in \Cref{def:matching-support}. In the hidden-support adaptive neighbor-query model of \Cref{thm:adaptive-probe}, constant distinguishing advantage is possible with $O(n)$ queries, while every algorithm making $o(n)$ queries has $\TV(\Pyes(\Pi_q),\Pno(\Pi_q))\to0$. Thus the constant-advantage query complexity is $\Theta(n)$ for every fixed $\rhoPar$.
\end{restatable}

\begin{proof}[Proof sketch]
The upper bound follows by querying all vertices and using the centralized test. For the lower bound, interpret the two matchings as a partial permutation on $U$. Before any cycle is completed, the revealed components are paths. At time $t$, querying a path endpoint can close that path only by revealing the unique edge joining its two endpoints; by permutation exchangeability, this has conditional probability at most $2/(n-t)$. Hence the probability of completing any cycle within $q$ queries is at most $2q/(n-q)$. On the complementary event, all revealed components are paths, and the two label laws coincide by \Cref{lem:exact-expansion}(c).
\end{proof}

\begin{restatable}[The vanishing-noise window for $K\ge3$]{corollary}{NoiseWindow}
\label{cor:noise-window}
Fix $K\ge3$ and $\alpha\in(0,1]$ with $\kap>1$, and let $\rhoPar=\rhoPar_n\uparrow1$. In the hidden-support adaptive neighbor-query model of \Cref{thm:adaptive-probe}:
\begin{enumerate}[leftmargin=1.6em,itemsep=1pt,topsep=1pt]
  \item[(a)] If $\displaystyle\frac{(1-\rhoPar_n)\log n}{\log(1/(1-\rhoPar_n))}\to\infty$, then every deterministic adaptive algorithm with $q_n\le c_n\sqrt{n\log n}$ queries, where $c_n:=c_{K,\rhoPar_n}\asymp_K\sqrt{(1-\rhoPar_n)/\log(1/(1-\rhoPar_n))}$ is the constant of \Cref{thm:adaptive-noisy-log-barrier}, has $\TV(\Pyes(\Pi_{q_n}),\Pno(\Pi_{q_n}))\to0$. In particular, constant advantage requires
  \[
    q_n=\Omega_K\!\left(\sqrt{\frac{n(1-\rhoPar_n)\log n}{\log(1/(1-\rhoPar_n))}}\right),
  \]
  a bound that is $\omega(\sqrt n)$ precisely when $(1-\rhoPar_n)\log n/\log(1/(1-\rhoPar_n))\to\infty$; for example $1-\rhoPar_n=(\log\log n)^{1+\delta}/\log n$ with $\delta>0$.
  \item[(b)] If $1-\rhoPar_n\le c_0/\log n$ for a constant $c_0>0$, the support-only two-root exploration of \Cref{thm:adaptive-noiseless-upper} with $q=\Theta_{\alpha,K}(\sqrt n)$ queries, followed by the test $\chi_C$ on its first cycle (a fair coin if none is found), has constant distinguishing advantage; together with \Cref{thm:adaptive-probe}, the complexity is $\Theta(\sqrt n)$ throughout $1-\rhoPar_n=O(1/\log n)$.
  \item[(c)] For every $\varepsilon\in(0,\tfrac12)$, $q_n=n^{1/2+\varepsilon}$ queries give $\TV\to1$ once $n$ is large enough that $\gamma_n:=\log(1/\rhoPar_n)/\log\kap\le\varepsilon/4$ (in particular for all large $n$, since $\gamma_n\to0$).
\end{enumerate}
The same conclusions hold for randomized algorithms by conditioning on private randomness.
\end{restatable}

\begin{proof}[Proof sketch]
Part (a) repeats the proof of \Cref{thm:adaptive-noisy-log-barrier} with $\rhoPar=\rhoPar_n$: the short-cycle tail is unchanged, the cycle-rank tail is unchanged after resetting the truncation level to $b_n=\sqrt{X_n/\Lambda_n}$ with $X_n=\log(1/\rhoPar_n)\log n/\log K$ and $\Lambda_n=\log(1/(1-\rhoPar_n))$, and the exponent $\varepsilon_n$ of that proof is $o(1)$ once $X_n/\Lambda_n\to\infty$, which is exactly the displayed hypothesis. For (b), the exploration of \Cref{thm:adaptive-noiseless-upper} is label-blind, so its success probability $\zeta^2(1-3e^{-2})$ is the same under both laws and the first cycle has length at most $C''_{\alpha,K}\log n$; hence $\E_{\YES}\chi_C\ge\zeta^2(1-3e^{-2})\rhoPar^{\,C''\log n}\ge\zeta^2(1-3e^{-2})e^{-2C''c_0}>0$, whereas $\E_{\NO}\chi_C=0$, and $\TV\ge\tfrac12\E_{\YES}\chi_C$. Part (c) is \Cref{thm:adaptive-noisy-upper} with slack $\varepsilon/2$, applicable once its exponent $\gamma_n=\log(1/\rhoPar_n)/\log\kap$ is at most $\varepsilon/4$; its constants are $\rhoPar$-free. The details are in \Cref{app:deferred-proofs}.
\end{proof}

The $K=2$ bound completes the local picture; \Cref{cor:noise-window} collects the consequences for vanishing noise, and the closing remark places the three access models side by side.

\begin{remark}[Why support-dependent roots matter]
\label{rmk:root-adaptive}
These bounds distinguish three access models. Support-dependent roots can select a short cycle and use only constantly many vertices. Support-independent fixed-radius roots require linearly many roots. Adaptive neighbor queries with hidden support exhibit a birthday-scale $\Omega_K(\sqrt n)$ lower bound, strengthened to $\Omega(\sqrt{n\log n})$ for every fixed $\rhoPar<1$ by \Cref{thm:adaptive-noisy-log-barrier}. The birthday scale is tight at $\rhoPar=1$ by \Cref{thm:adaptive-noiseless-upper}; the $K=2$ case is instead linear by \Cref{thm:two-perfect-query}. For $K\ge3$ and $\kap\rhoPar^4>1$, \Cref{thm:adaptive-noisy-upper} gives $n^{1/2+2c+\varepsilon}$ with $c=\log(1/\rhoPar)/\log\kap$, against the heuristic $n^{1/(2-4c)+o(1)}$ (\Cref{sec:two-root-heuristic}); for $\kap\rhoPar^4\le1$ no sublinear upper bound is known, and the sharp exponent is open throughout.
\end{remark}

\subsection{The size of the gap: a two-root heuristic}
\label{sec:two-root-heuristic}

A two-root heuristic indicates how large the gap may be. Growing two exploration trees to depth $r$ with $\kap^r=\Theta(q)$ uses $O(q)$ queries and leaves frontiers of size $\Theta(q)$, which meet in $\Theta(q^2/n)$ cross edges; each closes a cycle of length $2r+O(1)$ whose signed product carries $\ChiSq$-weight $\rhoPar^{2(2r+1)}=\Theta(q^{-4c})$ with $c:=\log(1/\rhoPar)/\log\kap$. The total weight is $\Theta(q^{2-4c}/n)$---an estimate that ignores correlations among cycles sharing tree segments---so this strategy should succeed once $q\gg n^{1/(2-4c)}$ for $c<1/4$ (equivalently $\kap\rhoPar^4>1$) and only with $q=\Theta(n)$ beyond that. The prediction collapses to $\sqrt n$ as $\rhoPar\uparrow1$ and matches $\sqrt{n\log n}$ up to logarithmic factors exactly at the vanishing-noise scale $1-\rhoPar_n=\Theta(\log\log n/\log n)$: there $c_n=\Theta(\log\log n/\log n)$ and $n^{1/(2-4c_n)}=\sqrt n\,(\log n)^{\Theta(1)}$, so at that scale the heuristic prediction and the certified lower bound agree up to logarithmic factors. For every fixed $\rhoPar<1$, however, the prediction is polynomially larger than our $\Omega_{K,\rhoPar}(\sqrt{n\log n})$ lower bound; thus the $\sqrt{\log n}$ factor certifies that noise strictly breaks the birthday scale, rather than being a conjectured tight rate.

\Cref{thm:adaptive-noisy-upper} certifies the heuristic up to the exponent inside $\kap\rhoPar^4>1$. Its mechanism is a skeleton of $\kap^d\asymp n^{2c+\varepsilon/2}$ vertices, each carrying a subtree of size $\kap^s\asymp\sqrt n$ in which a cycle of length at most $2s+2$ is harvested; the $\asymp\kap^d$ harvested cycles are vertex-disjoint, hence their characters are independent given the support, and a run needs $N_0\asymp n^{2c}\log n$ of them because each carries mean $\rhoPar^{|C|}\asymp n^{-c}$. The certified exponent is $1/2+2c$, against the heuristic $1/(2-4c)=1/2+c+O(c^2)$; both equal $1/2$ at $c=0$ and tend to $1$ as $c\uparrow1/4$. The loss is the price of independence: demanding one cycle per $\Theta(\sqrt n)$ subtree pins the subtree size at $\sqrt n$, whereas the heuristic counts all $\Theta(q^2/n)$ cross cycles of a two-root exploration, whose characters are \emph{not} independent---for cycles $C,C'$ sharing tree paths, $\E_{\NO}[\chi_C\chi_{C'}]=0$ but $\E_{\YES}[\chi_C\chi_{C'}]=\rhoPar^{|C\triangle C'|}$, so covariances of order $\rhoPar^{|C|+|C'|-2|C\cap C'|}$ can be large and are not controlled by \Cref{lem:adaptive-kernel-bound}.

The technical bottleneck is visible in \Cref{lem:adaptive-kernel-bound}: once $q\gg\sqrt{n\log n}$ the revealed cycle rank $\beta\asymp q^2/n\gg\log n$, and the worst-case kernel factor $2^{3m_\Gamma}$ in \eqref{eq:kernel-ratio} grows exponentially in $\beta$, overwhelming the per-cycle discount $\rhoPar^{4L}$. Since revealed cycles are typically far apart, joined only by long tree paths, the kernel ratio $Z_{\Gamma,B}/Z_{\Gamma,\emptyset}$ should inherit tree-like correlation decay along those paths; making this precise is the natural route to a polynomial lower bound.

%% file: sections/experiments.tex
\section{Finite-scale quantitative diagnostics}
\label{sec:experiments}

We illustrate the asymptotic predictions at finite scale, first across the regimes of \Cref{tab:regimes} at small and large support (\Cref{sec:diag-regimes}), then in the percolating subcritical regime where the cycle statistics and the spectral heuristic can be compared directly (\Cref{sec:diag-detectors}). Full parameters are in \Cref{app:toy-protocol}.

\subsection{Four regimes at finite scale}
\label{sec:diag-regimes}

% shortcut: [H] keeps two half-page plots inside this section; [t]/[!htb] defers both past it. Upgrade if plots shrink.
\begin{figure}[H]
  \centering
  \input{figures/advanced-diagnostics}
  \caption{Finite-scale diagnostics. (a) Exact finite-$n$ TV versus the Poisson-product approximation at $(n,m,K)=(20,5,4)$, using $2{,}000$ supports and support-cluster standard errors. (b) Largest real eigenvalue of $\mathbf B$ at $(n,m,K)=(500,250,5)$, with $200$ planted and $200$ independent null supports per $\rhoPar$; reference curves are $\kap\rhoPar$ and $\sqrt{\kap}$. The error of the fixed threshold $\tau=\sqrt{\kap}$ is shown in \Cref{fig:detection-diagnostics}(b). (c) Cycle probability for blind radius-$0$ and radius-$1$ probes at $K=5,\alpha=1/2$, with $20{,}000$ supports per $n$ for $R=0$ and $2{,}000$ for $R=1$ and adaptive BFS; on the log--log axes the slopes are $-1$ for $R=0$ (the $s^2/n^2$ law) and $-1/2$ for $R=1$ (the $s/n$ law), as in \Cref{thm:vertex-probe}. (d) Cycle probability of single-root, restarted, and two-root adaptive hidden-support BFS with $q=\lceil2\sqrt n\rceil$ and the same support counts (linear axis): the three $K=5$ variants and the $K=3,m=n$ two-root curve stay at constant order ($0.76$--$0.86$ and $0.65$--$0.80$, respectively), whereas $K=2$ decays. The spectral solver uses tolerance $10^{-4}$.}
  \label{fig:advanced-diagnostics}
\end{figure}
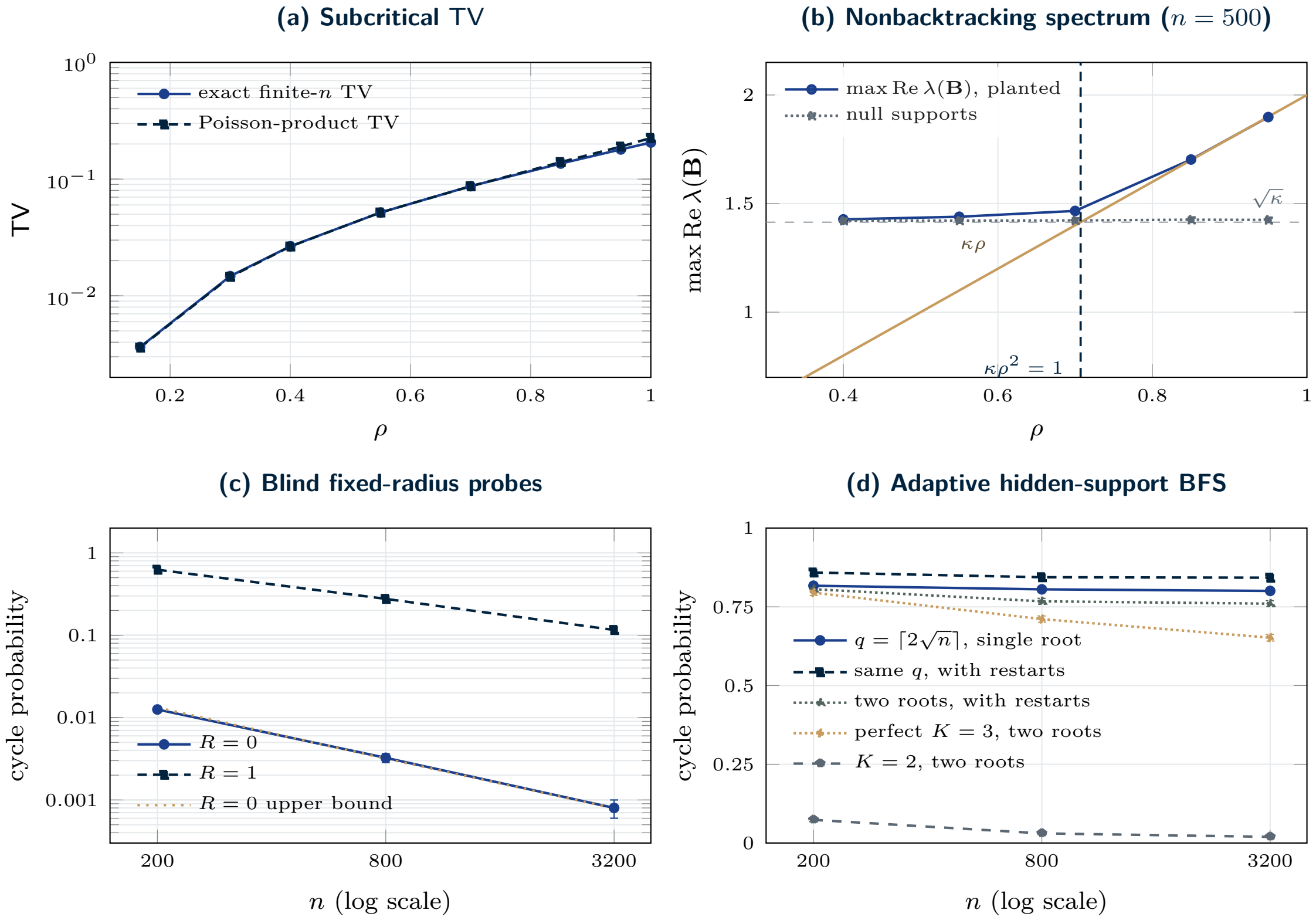

\Cref{fig:advanced-diagnostics} evaluates exact cycle-space finite-$n$ $\TV$ and compares it with the Poisson-product approximation, including the noiseless contiguity-failure point $\rhoPar=1$. Panel~(b) computes the largest real eigenvalue of the signed nonbacktracking operator $\mathbf B$, alongside the reference curves $\kap\rhoPar$ and $\sqrt{\kap}$; the error of the fixed threshold test $\tau=\sqrt{\kap}$ is plotted in \Cref{fig:detection-diagnostics}(b). Here $\kap=2$, so the theoretical threshold is $\rhoPar_c=1/\sqrt2\approx0.71$. The null curve stays flat at $1.42$--$1.43$ for every $\rhoPar$, so the planted rise above $\sqrt{\kap}$ is signal and not a finite-$n$ offset. For $\rhoPar\le0.7$ the eigenvalue stays at $1.43$--$1.47$, close to $\sqrt{\kap}\approx1.414$, and the fixed-threshold error stays at $0.39$--$0.47$; at $\rhoPar=0.85,0.95$ the eigenvalue rises to $1.70,1.90$ and the error drops to about $0.21$--$0.22$. Panel~(c) compares blind radius-$0$ and radius-$1$ probes. Panel~(d) plots the cycle probability of adaptive hidden-support BFS at $q=\lceil2\sqrt n\rceil$ on a linear axis, in the same orientation as panel~(c): the three $K=5$ variants stay at a constant level between $0.76$ and $0.86$ without decaying, consistent with the birthday scale behind \Cref{thm:adaptive-probe} and the matching upper bound \Cref{thm:adaptive-noiseless-upper}; the perfect $K=3$ two-root curve also stays at constant order ($0.65$--$0.80$), as \Cref{thm:adaptive-noiseless-upper} predicts at $q=\Theta(\sqrt n)$; and the $K=2$ curve decays ($0.07\to0.02$), consistent with the linear complexity of \Cref{thm:two-perfect-query}.

\Cref{fig:advanced-diagnostics} covers all four regimes at once; the next subsection isolates the percolating subcritical regime, where the cycle statistics and the spectral heuristic can be compared on the same supports.

\subsection{Percolating regime: cycle packings, spectra, and detector error}
\label{sec:diag-detectors}

\begin{figure}[H]
  \centering
  \input{figures/advanced-detection}
  \caption{Large-support detection diagnostics at $(n,m,K)=(500,250,5)$, $\kap=2$. (a) Empirical low-order cycle-packing second-moment terms versus the full $B_{\chi^2}$ in the percolating subcritical region $\rhoPar<1/\sqrt2$, using $200$ supports to estimate $\mu_1,\mu_2$. (b) Average error $\tfrac12(\mathrm{Type\ I}+\mathrm{Type\ II})$ for $T_1,T_2$, and the spectral heuristic, using $200$ planted and $200$ independent null supports per $\rhoPar$ and support-cluster standard errors. Cycle thresholds are $\theta_\ell=\tfrac12\rhoPar^{2\ell}\mu_\ell$; the spectral threshold is $\sqrt{\kap}$. The perfect-matching curve uses $T_2$ at $K=3,m=n=500$ with the same support counts.}
  \label{fig:detection-diagnostics}
\end{figure}
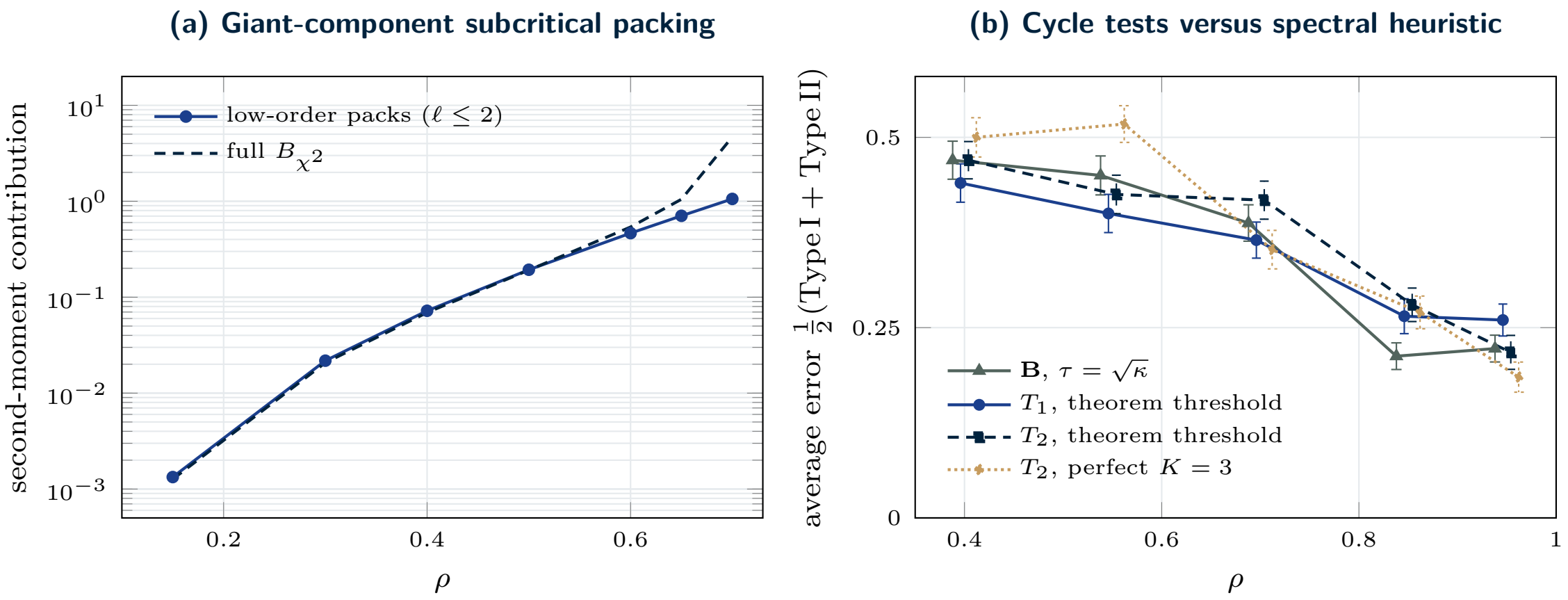

\Cref{fig:detection-diagnostics} examines the percolating subcritical regime $\kap=2$ and compares the proved cycle statistics with the spectral heuristic. Panel~(a) plots the empirical low-order packing contribution $\widehat\mu_1\rhoPar^4+(\widehat\mu_2+\widehat\mu_1^2/2)\rhoPar^8$ against the full $B_{\chi^2}$; it is a diagnostic of the cycle-packing terms, not an estimate of the entire finite-$n$ $\ChiSq$. Panel~(b) uses the same $200$ planted and $200$ independent null supports per $\rhoPar$ for $T_1,T_2$, and $\mathbf B$, with the threshold from \Cref{thm:centralized-positive} for each cycle statistic. A further curve evaluates $T_2$ at $(n,m,K)=(500,500,3)$, directly checking the perfect-matching case. The errors of all four tests lie in $[0.35,0.52]$ for $\rhoPar\le0.7$ and in $[0.19,0.28]$ for $\rhoPar\ge0.85$; $T_1$, $T_2$, and $\mathbf B$ agree to within roughly two standard errors, and the perfect-matching $T_2$ reaches $0.185$ at $\rhoPar=0.95$. The label-propagation diagnostics in \Cref{app:toy-protocol} illustrate \Cref{rmk:overlap-not-recovery}: a positive mean absolute component overlap at $\alpha<1$ is not weak recovery.

% shortcut: [H] keeps two half-page plots inside this section; [t]/[!htb] defers both past it. Upgrade if plots shrink.

%% file: figures/advanced-diagnostics.tex
\input{figures/advanced-data.tex}
\begin{tikzpicture}
\begin{groupplot}[
 group style={group size=2 by 2,horizontal sep=1.3cm,vertical sep=1.7cm},
 scale only axis,
 width=6.1cm,height=3.55cm,
 tick label style={font=\tiny},label style={font=\scriptsize},ylabel shift=-2pt,
 title style={font=\scriptsize\PaperHeadingFont\bfseries\color{PaperAccentDark}},
 legend style={font=\tiny,draw=none,fill=none,at={(.03,.97)},anchor=north west,legend columns=1,legend cell align=left},
 grid=both,grid style={PaperRule!55}
]
% (a) Exact finite-n TV versus the Poisson limit.
\nextgroupplot[title={(a) Subcritical $\TV$},xlabel={$\rhoPar$},ylabel={$\TV$},ymode=log,xmin=.10,xmax=1,ymin=.002,ymax=1.0]
\addplot[thick,mark=*,mark size=1.3pt,color=PaperNavigation,error bars/.cd,y dir=both,y explicit] coordinates {\AdvancedTVExact};
\addlegendentry{exact finite-$n$ TV}
\addplot[thick,mark=square*,mark size=1.2pt,color=PaperAccentDark,densely dashed,error bars/.cd,y dir=both,y explicit] coordinates {\AdvancedTVLimit};
\addlegendentry{Poisson-product TV}

% (b) Spectrum of the signed nonbacktracking operator.
\nextgroupplot[title={(b) Nonbacktracking spectrum ($n=500$)},xlabel={$\rhoPar$},ylabel={$\max\operatorname{Re}\lambda(\mathbf B)$},xmin=.3,xmax=1,ymin=.7,ymax=2.15,legend style={at={(axis cs:.31,2.13)},anchor=north west,row sep=-1.5pt,fill=white,fill opacity=0.9}]
\addplot[thick,mark=*,mark size=1.3pt,color=PaperNavigation,error bars/.cd,y dir=both,y explicit] coordinates {\AdvancedSpectral};
\addlegendentry{$\max\operatorname{Re}\lambda(\mathbf B)$, planted}
\addplot[thick,mark=square*,mark size=1.1pt,color=PaperMutedInk,densely dotted,error bars/.cd,y dir=both,y explicit] coordinates {\AdvancedSpectralNull};
\addlegendentry{null supports}
\addplot[thick,color=PaperGold,domain=.3:1,samples=2] {2*x};
\node[font=\tiny\color{PaperGold!45!black},anchor=south east] at (axis cs:.60,1.22) {$\kap\rhoPar$};
\addplot[thin,color=PaperRule!70!PaperInk,dashed,domain=.3:1,samples=2] {1.41421356};
\node[font=\tiny\color{PaperMutedInk},anchor=south east] at (axis cs:.985,1.425) {$\sqrt{\kap}$};
\draw[PaperAccentDark,densely dashed,line width=.7pt] (axis cs:.7071,.7)--(axis cs:.7071,2.15);
\node[font=\tiny\color{PaperAccentDark},anchor=east] at (axis cs:.70,.75) {$\kap\rhoPar^2=1$};

% (c) Blind probes.
\nextgroupplot[title={(c) Blind fixed-radius probes},legend style={at={(.03,.05)},anchor=south west},xlabel={$n$ (log scale)},ylabel={cycle probability},xmode=log,ymode=log,xmin=150,xmax=4000,ymin=.0003,ymax=2,xtick={200,800,3200},xticklabels={200,800,3200},log ticks with fixed point]
\addplot[thick,mark=*,mark size=1.3pt,color=PaperNavigation,error bars/.cd,y dir=both,y explicit] coordinates {\AdvancedProbeRzero};
\addlegendentry{$R=0$}
\addplot[thick,mark=square*,mark size=1.2pt,color=PaperAccentDark,densely dashed,error bars/.cd,y dir=both,y explicit] coordinates {\AdvancedProbeRone};
\addlegendentry{$R=1$}
\addplot[thick,color=PaperGold,dotted] coordinates {\AdvancedProbeRzeroBound};
\addlegendentry{$R=0$ upper bound}

% (d) Adaptive BFS with hidden support: cycle probability, log axis, same orientation as (c).
\nextgroupplot[title={(d) Adaptive hidden-support BFS},legend style={at={(.03,.45)},anchor=west},xlabel={$n$ (log scale)},ylabel={cycle probability},xmode=log,xmin=150,xmax=4000,ymin=0,ymax=1,ytick={0,.25,.5,.75,1},xtick={200,800,3200},xticklabels={200,800,3200},log ticks with fixed point]
\addplot[thick,mark=*,mark size=1.3pt,color=PaperNavigation,error bars/.cd,y dir=both,y explicit] coordinates {\AdvancedAdaptive};
\addlegendentry{$q=\lceil2\sqrt n\rceil$, single root}
\addplot[thick,mark=square*,mark size=1.2pt,color=PaperAccentDark,densely dashed,error bars/.cd,y dir=both,y explicit] coordinates {\AdvancedAdaptiveRestart};
\addlegendentry{same $q$, with restarts}
\addplot[thick,mark=triangle*,mark size=1.4pt,color=PaperDefinition,densely dotted,error bars/.cd,y dir=both,y explicit] coordinates {\AdvancedAdaptiveTwoRoot};
\addlegendentry{two roots, with restarts}
\addplot[thick,mark=diamond*,mark size=1.4pt,color=PaperGold,densely dotted,error bars/.cd,y dir=both,y explicit] coordinates {\AdvancedPerfectAdaptive};
\addlegendentry{perfect $K=3$, two roots}
\addplot[thick,mark=pentagon*,mark size=1.4pt,color=PaperMutedInk,dashed,error bars/.cd,y dir=both,y explicit] coordinates {\AdvancedTwoMatchingAdaptive};
\addlegendentry{$K=2$, two roots}
\end{groupplot}
\end{tikzpicture}

%% file: figures/advanced-detection.tex
\input{figures/advanced-data.tex}
\begin{tikzpicture}
\begin{groupplot}[
 group style={group size=2 by 1,horizontal sep=1.45cm},
 scale only axis,width=6.1cm,height=4.2cm,
 tick label style={font=\tiny},label style={font=\scriptsize},ylabel shift=-2pt,
 title style={font=\scriptsize\PaperHeadingFont\bfseries\color{PaperAccentDark}},
 legend style={font=\tiny,draw=none,fill=none,legend columns=1,legend cell align=left},
 grid=both,grid style={PaperRule!55}
]
\nextgroupplot[title={(a) Giant-component subcritical packing},xlabel={$\rhoPar$},ylabel={second-moment contribution},ymode=log,xmin=.1,xmax=.73,ymin=.0005,ymax=20,legend style={at={(.03,.97)},anchor=north west}]
\addplot[thick,mark=*,mark size=1.3pt,color=PaperNavigation,error bars/.cd,y dir=both,y explicit] coordinates {\AdvancedPacking};
\addlegendentry{low-order packs ($\ell\le2$)}
\addplot[thick,color=PaperAccentDark,densely dashed,domain=.1:.73,samples=100] coordinates {\AdvancedPackingLimit};
\addlegendentry{full $B_{\chi^2}$}

\nextgroupplot[title={(b) Cycle tests versus spectral heuristic},xlabel={$\rhoPar$},ylabel={average error $\tfrac12(\mathrm{Type\,I}+\mathrm{Type\,II})$},xmin=.35,xmax=1,ymin=0,ymax=.58,ytick={0,.25,.5},legend style={at={(.03,.05)},anchor=south west,row sep=-1pt}]
\addplot[thick,mark=triangle*,mark size=1.4pt,color=PaperDefinition,x filter/.code={\pgfmathparse{\pgfmathresult-0.012}},error bars/.cd,y dir=both,y explicit] coordinates {\AdvancedSpectralError};
\addlegendentry{$\mathbf B$, $\tau=\sqrt{\kap}$}
\addplot[thick,mark=*,mark size=1.2pt,color=PaperNavigation,x filter/.code={\pgfmathparse{\pgfmathresult-0.004}},error bars/.cd,y dir=both,y explicit] coordinates {\AdvancedCycleErrorOne};
\addlegendentry{$T_1$, theorem threshold}
\addplot[thick,mark=square*,mark size=1.2pt,color=PaperAccentDark,densely dashed,x filter/.code={\pgfmathparse{\pgfmathresult+0.004}},error bars/.cd,y dir=both,y explicit] coordinates {\AdvancedCycleErrorTwo};
\addlegendentry{$T_2$, theorem threshold}
\addplot[thick,mark=diamond*,mark size=1.4pt,color=PaperGold,densely dotted,x filter/.code={\pgfmathparse{\pgfmathresult+0.012}},error bars/.cd,y dir=both,y explicit] coordinates {\AdvancedPerfectCycleErrorTwo};
\addlegendentry{$T_2$, perfect $K=3$}
\end{groupplot}
\end{tikzpicture}

%% file: sections/discussion.tex
\section{Discussion and open problems}
\label{sec:discussion}

The signed Eulerian expansion gives a complete second-moment picture for the binary matching model at every density. Below $\kap\rhoPar^2=1$, the joint $\ChiSq$-divergence converges to the explicit constant $\Bchi$, and the likelihood ratio converges to an explicit Poisson product with exact asymptotic TV. For $\rhoPar<1$, the two models are mutually contiguous; at $\rhoPar=1$, mutual contiguity fails because a negative simple cycle has positive limiting probability under the null but is impossible under the planted law. Above $\kap\rhoPar^2=1$, a single sequence of centralized signed-cycle tests has error tending to zero. On the critical line $\kap\rhoPar^2=1$, \Cref{thm:critical-detection} gives $\ChiSq\to\infty$ and $\TV\to1$, and \Cref{thm:critical-scale} gives a log-scale Gaussian limit for the truncated likelihood ratio.

The local results separate support-independent fixed-radius probes from hidden-support adaptive neighbor queries. For every fixed $\rhoPar<1$, \Cref{thm:adaptive-noisy-log-barrier} gives an $\Omega(\sqrt{n\log n})$ adaptive lower bound, whereas the noiseless endpoint $\rhoPar=1$ has tight $\Theta_{\alpha,K}(\sqrt n)$ complexity for every $\alpha\in(0,1]$. For $K\ge3$ and $\kap\rhoPar^4>1$, \Cref{thm:adaptive-noisy-upper} gives a sublinear upper bound $n^{1/2+2c+\varepsilon}$ with $c=\log(1/\rhoPar)/\log\kap$, and \Cref{cor:noise-window} gives $\Theta(\sqrt n)$ when $1-\rhoPar=O(1/\log n)$; the sharp correlation-dependent exponent remains open, and no sublinear bound is known for $\kap\rhoPar^4\le1$. The proved barrier is one of access rather than computation: given the support $H$, a single constant-length signed cycle already separates the laws, but a sublinear algorithm must first locate such a cycle on a hidden support. The $K=2$ partial-permutation model is an exception with linear $\Theta(n)$ complexity for every $\rhoPar>0$ and every $\alpha\in(0,1]$, and no estimator achieves nonvanishing mean absolute component overlap for $K=2,\alpha=1,\rhoPar<1$. The component functional $\mathcal R_n$ counts isolated vertices, so a positive value for $\alpha<1$ is not weak recovery (\Cref{rmk:overlap-not-recovery}).

\subsection{Open problems}
\label{sec:open-problems}
\begin{enumerate}[leftmargin=2.1em,itemsep=2pt,topsep=2pt]
  \item Sharpen the constant factor in the critical bound $1+\ChiSq=\Theta(n^{1/4})$ of \Cref{cor:critical-bracket}, and determine whether higher-degree Eulerian subgraphs contribute to the leading constant.
  \item Extend the sharp $n$-uniform bound $\ChiSq\le\Bchi$ to $K\ge3$ and $\alpha\in(1/2,1]$: there \Cref{thm:exposure-e} gives a non-sharp constant on $e\kap\rhoPar^2<1$, and \Cref{thm:perfect-three-matchings} gives $(1-4\alpha^2\rhoPar^4)^{-3}$ for $K=3$.
  \item Determine sharp radius- and correlation-dependent polynomial exponents for local queries: close the gap between the certified $n^{1/2+2c+\varepsilon}$ of \Cref{thm:adaptive-noisy-upper} and the heuristic $n^{1/(2-4c)}$, decide the region $\kap\rhoPar^4\le1<\kap\rhoPar^2$ (where no sublinear upper bound is known), and settle whether the fixed-noise barrier $\Omega_{K,\rhoPar}(\sqrt{n\log n})$ is tight there.
  \item Establish a matching-specific spectral detection threshold for the signed nonbacktracking operator $\mathbf B$ (\Cref{prop:nonbacktracking}), and characterize weak recovery on the giant component above $\kap\rhoPar^2>1$, where global spin-flip invariance renders raw vertex overlap gauge-zero and component-wise overlap remains unproved.
\end{enumerate}
\Cref{sec:scope} records what the present statements do not cover.

\subsection{Scope and limitations}
\label{sec:scope}
The positive detector uses the full support and all labels; we do not claim a linear-time detector with vanishing error. The sharp $n$-uniform bound $\ChiSq\le\Bchi$ is proved for $\alpha\le1/2$ or $K=2$, while above half density with $K\ge3$ only a bound with a larger constant is available. The local results concern support-independent fixed-radius probes and hidden-support adaptive neighbor queries; the fixed-noise $\Omega(\sqrt{n\log n})$ adaptive bound is not known to be tight, the sublinear upper bound of \Cref{thm:adaptive-noisy-upper} is certifiably weaker than the two-root heuristic and does not extend to $\kap\rhoPar^4\le1$, and the matching upper bound for $K\ge3$, $\kap\rhoPar^2>1\ge\kap\rhoPar^4$ is open. Slot labels are visible throughout; suppressing them (equivalently, replacing the union by its underlying simple graph) removes the parallel $2$-cycles and changes both the exposure probabilities and the local-query mechanism, so that variant is not covered here. We also prove no communication or streaming-space lower bound.
\label{mainbody:end}

%% file: sections/appendix.tex
\section{Deferred proofs, cycle packings, and verification protocol}
\label{app:bookkeeping}

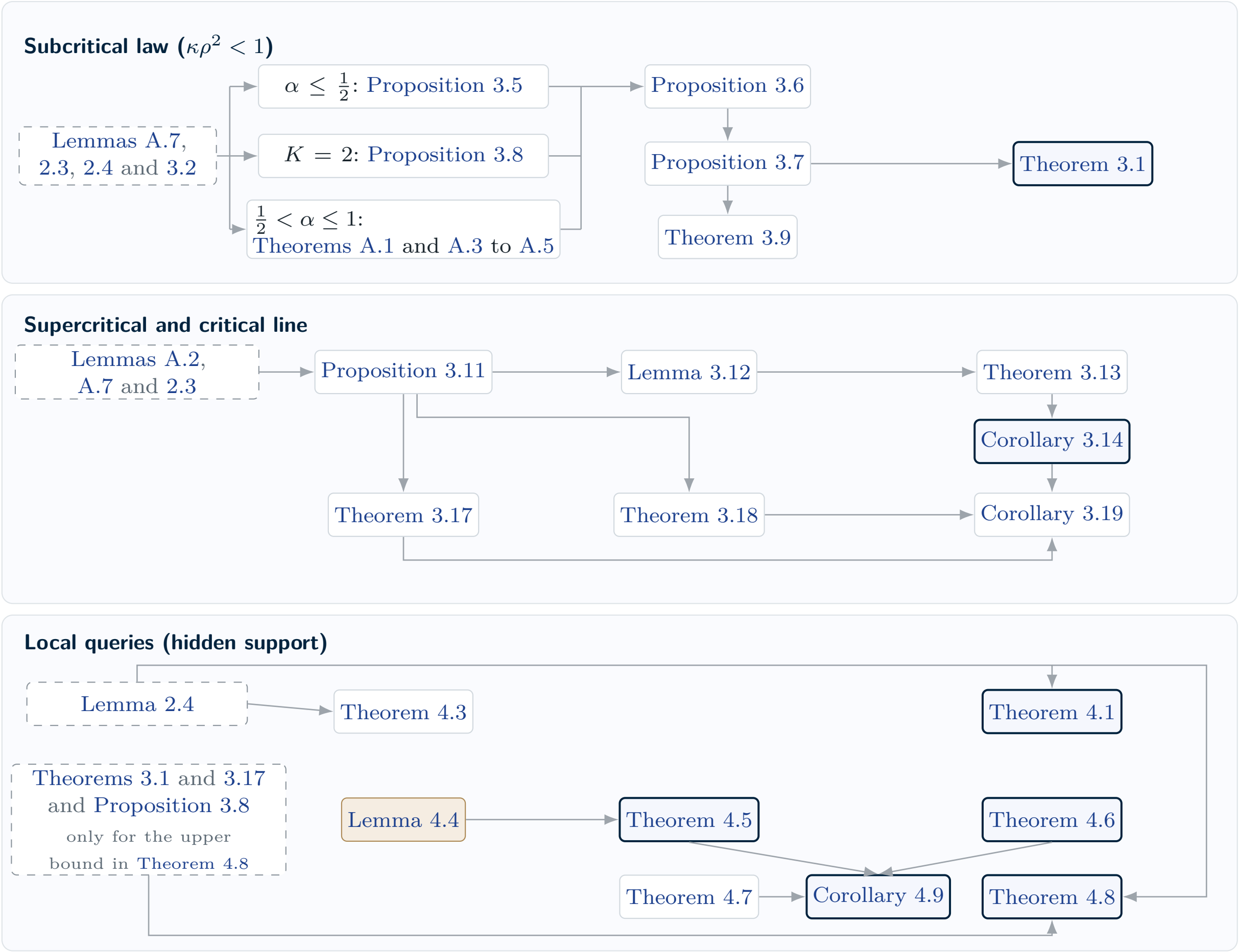
\begin{figure}[!htb]
  \centering
  \input{figures/proof-map}
  \caption{Proof dependencies, one lane per regime. Dashed strips list the inputs cited by the proofs of that lane (the exact identities of \Cref{sec:preliminaries}, the cycle-packing lemma, and headline statements of earlier lanes); solid boxes are proved in this paper; arrows point from an ingredient to a statement whose proof cites it. Flagged boxes are the headline statements, including the sublinear adaptive upper bound \cref{thm:adaptive-noisy-upper} and the vanishing-noise window \cref{cor:noise-window}, which combines the fixed-noise lower bound with the two upper bounds. \Cref{fig:regime-panel} records which density regime each ingredient covers.}
  \label{fig:proof-map}
\end{figure}

This appendix collects complete proofs in the order of the main text: exposure and expansion (\Cref{app:exposure-proofs}); the subcritical law at low density (\Cref{app:subcritical-proofs}), for two matchings (\Cref{app:two-matching-proofs}), and at dense matchings (\Cref{app:subcritical-dense}); the supercritical (\Cref{app:supercritical-proofs}) and critical (\Cref{app:critical-proofs}) regimes; the local-access results (\Cref{app:blind-probe-proofs,app:noisy-lower-proofs,app:local-upper-proofs}); the cycle-packing calculation used for the exact subcritical limit and cycle moments (\Cref{app:cycle-packings}); and the finite-scale protocol (\Cref{app:toy-protocol}).
Two maps orient the reader before the proofs begin. \Cref{fig:proof-map} records, regime by regime, which statement uses which ingredient, so that the reader who wants a single thread (for example the subcritical limit, or the adaptive lower bound) can follow it within one lane without reading the appendix linearly.

The dependency map is deliberately coarse: it records citations, not the order of the proofs. \Cref{fig:regime-panel} complements it by showing where each ingredient applies, and which regimes are still covered only asymptotically.

\begin{figure}[!htb]
  \centering
  \input{figures/regime-panel}
  \caption{Ingredients by regime. (a)~A check mark means the ingredient gives a bound with a constant independent of $n$ in that regime; a cross with a note means it fails for the stated reason; a dash means the regime is outside its scope (for example a $K$-specific count). The last row of (a) is an adaptive-query upper bound under a sufficient condition ($\kap\rhoPar^4>1$, $K\ge3$, $\rhoPar<1$), not a threshold. (b)~The strongest $n$-uniform bound on $\ChiSq$ available in the subcritical regime $\kap\rhoPar^2<1$. The sharp bound $\ChiSq\le\Bchi$ is proved for $\alpha\le\tfrac12$ and for $K=2$; the $K=3$ bound and the $e$-scaled bound are not sharp (\Cref{thm:exposure-e}); for $K\ge4$ and $\alpha\in(\tfrac12,1]$ outside the $e$-scaled region only the asymptotic limit is known (\Cref{sec:discussion}).}
  \label{fig:regime-panel}
\end{figure}

\input{sections/deferred-proofs}

\subsection{Factorial moments of vertex-disjoint cycle packings}
\label{app:cycle-packings}

\needspace{12\baselineskip}
\begin{lemma}[Poisson factorial moments for cycle packings]
\label{lem:cycle-packings}
Fix $K,L\ge1$ and $\mathbf r=(r_1,\dots,r_L)\in\Z_{\ge0}^L$. Let $N:=\sum_{\ell=1}^L\ell r_\ell$ and let $\mathcal P_{\mathbf r}(H)$ be the set of vertex-disjoint cycle packs containing exactly $r_\ell$ elements of $\Cyc_\ell(H)$ for every $\ell\in[L]$. Then, as $n\to\infty$ with $\alpha,K,L,\mathbf r$ fixed,
\[
  \E_H\abs{\mathcal P_{\mathbf r}(H)}
  =\prod_{\ell=1}^L\frac{\mu_\ell^{r_\ell}}{r_\ell!}+O_{\alpha,K,L,\mathbf r}(n^{-1}).
\]
\end{lemma}

\begin{proof}
There are $\ffact nN^2$ ordered choices of $N$ distinct vertices in each part. Group them into rooted oriented cycles of lengths $2\ell$ with multiplicities $\mathbf r$. Each unordered pack has $\prod_\ell(2\ell)^{r_\ell}r_\ell!$ such descriptions, since every cycle has $2\ell$ rootings/directions and same-length cycles can be permuted. For any fixed coloring sequence, the same-slot edges across the entire pack are vertex-disjoint, and their multiplicities sum to $2N$. A proper cyclic $2\ell$-coloring uses each slot at most $\ell$ times, so every slot multiplicity is at most $\sum_\ell\ell r_\ell=N$. Once $n\ge N/\alpha$, every multiplicity is at most $m$, so \Cref{lem:matching-exposure}(a) applies and every denominator is nonzero. Each exposure is $\alpha^{2N}n^{-2N}(1+O_{\alpha,K,L,\mathbf r}(n^{-1}))$ by the falling-factorial expansion. The vertex factor satisfies $\ffact nN^2=n^{2N}(1+O_N(n^{-1}))$. Summing the proper cyclic colorings for each cycle gives $\prod_\ell((K-1)^{2\ell}+K-1)^{r_\ell}$, and substituting $\mu_\ell=\alpha^{2\ell}((K-1)^{2\ell}+K-1)/(2\ell)$ proves the claim.
\end{proof}

For the second moment in \Cref{lem:signed-cycle-moments}, take $L=\ell$ and $r_\ell=2$: ordered vertex-disjoint pairs have expectation $\mu_\ell^2+O(n^{-1})$.

\paragraph{Joint factorial moments and intersecting tuples.}
For every fixed $\mathbf r$, the falling factorial $\prod_\ell\ffact{\abs{\Cyc_\ell(H)}}{r_\ell}$ counts ordered tuples of distinct cycles with the prescribed lengths. Vertex-disjoint ordered tuples correspond to packs in \Cref{lem:cycle-packings}, with an additional factor $\prod_\ell r_\ell!$. We claim that tuples containing a vertex intersection have total expectation $O_{\alpha,K,L,\mathbf r}(n^{-1})$. Indeed, their union has at most $2N$ edges and hence, up to bipartite relabeling, one of finitely many slot-colored tuple templates. A connected component consisting of one cycle has $v_i-e_i=0$. Every component containing an intersection of distinct cycles has cycle rank at least $2$, hence $v_i-e_i=1-\crank\le-1$. A template with $v$ vertices and $e$ edge occurrences has at most $n^v$ embeddings and exposure at most $(\alpha/n)^e$ (or zero when a slot multiplicity exceeds $m$), so its contribution is at most $\alpha^en^{v-e}\le\alpha^en^{-1}$. Summing over templates proves the claim, and therefore
\[
  \E_H\!\left[\prod_{\ell=1}^L\ffact{\abs{\Cyc_\ell(H)}}{r_\ell}\right]
  =\prod_{\ell=1}^L\mu_\ell^{r_\ell}+O_{\alpha,K,L,\mathbf r}(n^{-1}).
\]
In particular, intersecting ordered pairs of arbitrary lengths at most $2L$ have expectation $O_{\alpha,K,L}(n^{-1})$, and
\[
  \E_H[\ffact{\abs{\Cyc_\ell(H)}}{2}]=\mu_\ell^2+O_{\alpha,K,\ell}(n^{-1}),
  \qquad \Var_H(\abs{\Cyc_\ell(H)})=\mu_\ell+O_{\alpha,K,\ell}(n^{-1}).
\]

\paragraph{Fixed-size moments at all matching densities.}
The restriction $\alpha\le1/2$ is unnecessary for the leading fixed-size terms in \Cref{lem:cycle-packings} and in the joint factorial-moment display above. Indeed, for every fixed template with $e$ edge occurrences and slot multiplicities $d_j$, exact exposure is $(\alpha/n)^e(1+O_{\alpha,K,\mathbf r}(n^{-1}))$ for every $\alpha\in(0,1]$, by the same falling-factorial expansion. Intersecting templates still have $v-e\le-1$, so their contribution is $O(n^{-1})$ even without the uniform bound in \Cref{lem:matching-exposure}(b). Thus fixed-$\ell$ cycle means, variances, and joint factorial moments extend to perfect matchings. The later explicit bounds also extend for $4\ell\le m$ via the two-sided expansion below; the one-sided bound $\E_H\abs{\Cyc_\ell(H)}\le\mu_\ell$ holds for every $\alpha\in(0,1]$ by \Cref{lem:sharp-cycle-weight}, not only for $\alpha\le1/2$.

\paragraph{Explicit dependence on the cycle length.}
For the expectation in \Cref{prop:cycle-count}(b), the condition $4\ell\le m$ gives $d\le2\ell\le m/2$ for every slot multiplicity. Uniform logarithmic expansion of the falling factorials therefore gives $(m)_d/(n)_d^2=(m/n^2)^d\exp(O_\alpha(d^2/n))$, while $m/(\alpha n)=1+O(1/(\alpha n))$. The vertex factor satisfies $(n)_\ell^2/n^{2\ell}=\exp(O(\ell^2/n))$. Multiplying over $d_j$ and using $\sum_jd_j=2\ell$ gives two-sided relative error at most $A\ell^2/n$ after enlarging $A=A(\alpha,K)$, for every $\alpha\in(0,1]$. When $\alpha\le1/2$, \Cref{lem:matching-exposure}(b) also gives the one-sided bound.

For pairs of $2\ell$-cycles with $\ell\le\sqrt n$, an intersecting template consists of a vertex-identification pattern, at most $(C_0\ell)^{C_0\ell}$ of them, and a slot coloring, at most $K^{4\ell}$ of them; both are absorbed into $C=C(\alpha,K)$. Each has $v-e\le-1$ and $e\ge2\ell+1$; after summing the $n^v$ vertex labelings and using exposure at most $(\alpha/n)^e\exp(O_\alpha(e^2/n))$, its expected contribution is at most $(C\ell)^{C\ell}\alpha^{2\ell+1}/n\le(C\ell)^{C\ell}\mu_\ell/n$. The factor $\exp(O(\ell^2/n))$ is $1+O(\ell^2/n)$ only in this range. The case $K=1$ is trivial because $T_\ell\equiv0$ and $\mu_\ell=0$. For a pair of cycles of lengths $2\ell,2\ell'$, replace $\ell$ by $\ell+\ell'$ throughout. For vertex-disjoint pairs, the same falling-factorial expansion gives relative deviation at most $A\ell^2/n$ from the product of the two individual exposures. Decomposing $\Var_{\YES}T_\ell$ into diagonal, intersecting-pair, and disjoint-pair terms therefore gives
\[
  \Var_{\YES}T_\ell\le\mu_\ell+\frac{(C\ell)^{C\ell}}{n}(\mu_\ell+\mu_\ell^2),
\]
as stated in \Cref{lem:signed-cycle-moments}(b).

For the support alone, let $S:=\sum_C\PH(C\subseteq E(H))=\E_H\abs{\Cyc_\ell(H)}=\mu_\ell(1+O(A\ell^2/n))$ for $1\le\ell\le\min(m/4,\sqrt n)$. Ordered disjoint pairs contribute $\sum_{C\ne D,\,C\cap D=\emptyset}\PH(C)\PH(D)(1+O(\ell^2/n))$, while intersecting ordered pairs contribute at most $(C\ell)^{C\ell}\mu_\ell/n$ by the template estimate above. To replace the disjoint sum by $S^2$, bound the removed diagonal and intersecting-product terms. The two-sided expansion gives $\max_C\PH(C\subseteq E(H))=O_{\alpha,K}((\alpha/n)^{2\ell})\le O_{\alpha,K}(\ell\mu_\ell/n)$, so $\sum_C\PH(C)^2\le\mu_\ell\max_C\PH(C)=O(\ell\mu_\ell^2/n)$. The law of $H$ is invariant under separate relabelings of $U$ and $V$, so $\sum_{D\ni v}\PH(D)$ is independent of $v$ on each side and equals $2\ell S/(2n)=\ell S/n$; hence
\[
  \sum_{\substack{C\ne D\\V(C)\cap V(D)\ne\emptyset}}\PH(C)\PH(D)
  \le\sum_C\PH(C)\sum_{v\in V(C)}\sum_{D\ni v}\PH(D)
  \le2\ell^2S^2/n=O(\ell^2\mu_\ell^2/n).
\]
Consequently, after enlarging $A$,
\[
  \E_H\!\left[\ffact{\abs{\Cyc_\ell(H)}}{2}\right]
  =\mu_\ell^2+O\!\left(\frac{A\ell^2\mu_\ell^2}{n}+\frac{(C\ell)^{C\ell}\mu_\ell}{n}\right).
\]
Since $\E_H\abs{\Cyc_\ell(H)}\le\mu_\ell$ for every $\alpha$, $\Var_H(\abs{\Cyc_\ell(H)})\le\mu_\ell+A\ell^2\mu_\ell^2/n+(C\ell)^{C\ell}\mu_\ell/n\le2\mu_\ell$ whenever $A\ell^2\mu_\ell+(C\ell)^{C\ell}\le n$. For fixed parameters and $\ell=o(\log n/\log\log n)$ the left side is $n^{o(1)}$, so the bound holds for every $\ell\le L_n$ whenever $L_n=o(\log n/\log\log n)$, in particular for $L_n=\lfloor\log n/(\log\log n)^2\rfloor$, and all large $n$.

\subsection{Finite-scale experimental protocol}
\label{app:toy-protocol}

The supplementary diagnostics suite uses seeds \texttt{20261122}, \texttt{20261129}, and \texttt{20261130} for the independent null spectral samples. Its four panels in \Cref{fig:advanced-diagnostics} correspond to \Cref{tab:sim-params}; the two additional detection panels are described below.
\begin{enumerate}[leftmargin=2.1em,itemsep=1pt,topsep=1pt]
  \item \textbf{Cycle-space exact TV and Poisson-product approximation.} At $(n,m,K)=(20,5,4)$, each fundamental-cycle basis gives $2^{\beta(H)}$ Eulerian subsets and $2^{\beta(H)}$ independent basis-sign states under the null. The computation enumerates the subset weights using symmetric differences (so shared edges cancel) and evaluates all likelihood values with a Walsh--Hadamard transform, with $2{,}000$ supports per $\rhoPar$. The added point $\rhoPar=1$ uses the exact zero-probability formula $1-\exp(-\tfrac12\sum_\ell\mu_\ell)$ for the Poisson-product limit.
  \item \textbf{Nonbacktracking spectrum and fixed-threshold error.} At $(n,m,K)=(500,250,5)$, each $\rhoPar$ uses $200$ planted supports and $200$ independent null supports ($\rhoPar=0$) to compute $\max\operatorname{Re}\lambda(\mathbf B)$ with solver tolerance $10^{-4}$. The test declares $\YES$ at the fixed threshold $\tau=\sqrt{\kap}$; its per-replication average $\tfrac12(\mathrm{Type\ I}+\mathrm{Type\ II})$ and standard error are reported in \Cref{fig:detection-diagnostics}(b). Reference curves $\kap\rhoPar$ and $\sqrt{\kap}$ are shown for comparison.
  \item \textbf{Blind fixed-radius probes.} For $n\in\{200,800,3200\}$, $K=5$, $\alpha=1/2$, and $s=\lceil2\sqrt n\rceil$ balanced across $U,V$, $R=0$ uses $20{,}000$ supports and $R=1$ uses $2{,}000$ supports. With $x=s^2/(4n^2)$ and $\kap^2x<1$, the $R=0$ bound is $-\tfrac12\ln(1-\kap^2x)-\tfrac{K-1}{2}\ln(1-\alpha^2x)$.
  \item \textbf{Adaptive hidden-support BFS.} At the same $n,K,\alpha$, adaptive BFS uses $2{,}000$ supports per $n$ and records whether the revealed graph becomes cyclic within $q=\lceil2\sqrt n\rceil$ queries. The single-root variant starts at vertex $0$ and stops when its queue is exhausted; the restarted variant instead chooses the smallest previously unseen vertex as the next root. The two-root variant starts at $(0,n)$ and uses the same restart rule. The perfect-matching variant uses seed \texttt{20261133}, $(n,m,K)=(n,n,3)$, $2{,}000$ supports per $n$, and two roots with the same restart rule. The $K=2$ variant uses seed \texttt{20261134}, $(n,m,K)=(n,n,2)$, and the same support counts and query rule.
\end{enumerate}

\paragraph{Additional detection diagnostics.}
For \Cref{fig:detection-diagnostics}(a), $200$ supports at $(n,m,K)=(500,250,5)$ estimate $\widehat\mu_\ell$ for $\ell=1,2$. The plotted value is $\widehat\mu_1\rhoPar^4+(\widehat\mu_2+\widehat\mu_1^2/2)\rhoPar^8$, containing one $2$- or $4$-cycle and a pair of vertex-disjoint $2$-cycles, and is compared with $B_{\chi^2}$ at $\rhoPar\in\{0.15,0.30,0.40,0.50,0.60,0.65,0.70\}$. For panel~(b), the same $200$ planted and $200$ null supports per $\rhoPar$ as in the spectral panel evaluate $T_1,T_2$ at $\theta_\ell=\tfrac12\rhoPar^{2\ell}\mu_\ell$. The independent packing seed is \texttt{20261131}. The weak-recovery diagnostic uses seed \texttt{20261135} and the label-propagation estimator on $K=2$, $\rhoPar=1/2$, with $500$ supports per $n$. At $\alpha=1/2$, the mean absolute overlaps at $n=200,800,3200$ are $0.7502,0.7445,0.7452$; at $\alpha=1$, they are $0.1318,0.0679,0.0344$. The additional perfect-matching $T_2$ diagnostic uses seed \texttt{20261132}, $(n,m,K,\ell)=(500,500,3,2)$, and $200$ planted plus $200$ null supports per $\rhoPar$.

\begin{table}[b]
\centering
\caption{Parameters used to produce \Cref{fig:advanced-diagnostics}.}
\label{tab:sim-params}
\scriptsize\setlength{\tabcolsep}{3pt}
\begin{tabular}{@{}>{\raggedright\arraybackslash}p{.16\textwidth}>{\raggedright\arraybackslash}p{.25\textwidth}>{\raggedright\arraybackslash}p{.29\textwidth}>{\raggedright\arraybackslash}p{.22\textwidth}@{}}
\toprule
\textbf{Panel} & \textbf{Model parameters} & \textbf{Sweep grid} & \textbf{Monte Carlo design} \\
\midrule
(a) Subcritical $\TV$ & $(n,m,K)=(20,5,4)$, $\kap=0.75$ & \makecell[l]{$\rhoPar\in\{0.15,0.30,0.40,0.55,$\\$0.70,0.85,0.95,1.00\}$} & $2{,}000$ supports; exact cycle-space TV \\
(b) Nonbacktracking spectrum & $(n,m,K)=(500,250,5)$, $\kap=2$ & $\rhoPar\in\{0.40,0.55,0.70,0.85,0.95\}$ & $200$ planted and $200$ null supports per $\rhoPar$; $\tau=\sqrt{\kap}$; tolerance $10^{-4}$ \\
(c) Blind probes & $K=5$, $\alpha=1/2$, $s=\lceil2\sqrt n\rceil$ & $n\in\{200,800,3200\}$, $R\in\{0,1\}$ & $20{,}000$ supports for $R=0$; $2{,}000$ for $R=1$ \\
(d) Adaptive BFS & $K=5$, $\alpha=1/2$, $q=\lceil2\sqrt n\rceil$ & $n\in\{200,800,3200\}$ & $2{,}000$ supports per $n$ \\
\bottomrule
\end{tabular}
\end{table}

%% file: figures/proof-map.tex
\begin{tikzpicture}[
  >=Latex, font=\scriptsize,
  box/.style={draw=PaperRule, rounded corners=2pt, fill=white, inner sep=2.2pt, minimum height=5.6mm, align=center, text=PaperInk},
  fact/.style={box, dashed, draw=PaperMutedInk!70, text=PaperMutedInk, text width=3.0cm},
  flag/.style={box, draw=PaperAccentDark, line width=.75pt, fill=PaperNavigationLight!45},
  key/.style={box, draw=PaperGold!85!PaperInk, fill=PaperGold!18},
  edge/.style={->, PaperMutedInk!60, line width=.5pt},
  jedge/.style={PaperMutedInk!60, line width=.5pt},
  lane/.style={rounded corners=4pt, draw=PaperRule!70, fill=PaperNavigationLight!22},
  grp/.style={anchor=north west, font=\scriptsize\PaperHeadingFont\bfseries\color{PaperAccentDark}},
]
% ======================= Lane 1: subcritical =======================
\node[grp] at (.15,.05) {Subcritical law ($\kap\rhoPar^2<1$)};
\node[fact, text width=2.4cm] (S1) at (1.5,-1.65) {\cref{lem:matching-exposure,lem:exact-expansion,lem:trail-decomp,lem:cycle-packings}};
\node[box, text width=3.6cm] (G1) at (5.2,-0.75) {$\alpha\le\tfrac12$: \cref{thm:subcritical}};
\node[box, text width=3.6cm] (G2) at (5.2,-1.65) {$K=2$: \cref{thm:perfect-two-matchings}};
\node[box, text width=3.9cm] (G3) at (5.2,-2.6) {$\tfrac12<\alpha\le1$:\newline \cref{thm:perfect-three-matchings,thm:perfect-all-matchings,thm:partial-by-perfect,thm:partial-sharp}};
\node[box] (SL) at (9.4,-0.75) {\cref{thm:subcritical-limit}};
\node[box] (LL) at (9.4,-1.75) {\cref{thm:likelihood-limit}};
\node[box] (NW) at (9.4,-2.7)  {\cref{thm:no-weak-recovery-two}};
\node[flag] (SS) at (14.0,-1.75) {\cref{thm:sharp-subcritical}};
% fan-out from the input strip to the three density regimes
\draw[jedge] (S1.east) -- (2.95,-1.65);
\draw[jedge] (2.95,-0.75) -- (2.95,-2.6);
\draw[edge] (2.95,-0.75) -- (G1.west);
\draw[edge] (2.95,-1.65) -- (G2.west);
\draw[edge] (2.95,-2.6) -- (G3.west);
% fan-in to the limit chain
\draw[jedge] (G1.east) -- (7.5,-0.75);
\draw[jedge] (G2.east) -- (7.5,-1.65);
\draw[jedge] (G3.east) -- (7.5,-2.6);
\draw[jedge] (7.5,-2.6) -- (7.5,-0.75);
\draw[edge] (7.5,-0.75) -- (SL.west);
\draw[edge] (SL.south) -- (LL.north);
\draw[edge] (LL.south) -- (NW.north);
\draw[edge] (LL.east) -- (SS.west);

% ======================= Lane 2: supercritical and critical =======================
\node[grp] at (.15,-3.6) {Supercritical and critical line};
\node[fact] (S2) at (1.75,-4.45) {\cref{lem:sharp-cycle-weight,lem:cycle-packings,lem:matching-exposure}};
\node[box] (CC) at (5.2,-4.45)  {\cref{prop:cycle-count}};
\node[box] (SC) at (8.9,-4.45)  {\cref{lem:signed-cycle-moments}};
\node[box] (CP) at (13.6,-4.45) {\cref{thm:centralized-positive}};
\node[flag] (SD) at (13.6,-5.35) {\cref{cor:strong-detection-limit}};
\node[box] (CD) at (5.2,-6.3)   {\cref{thm:critical-detection}};
\node[box] (CS) at (8.9,-6.3)   {\cref{thm:critical-scale}};
\node[box] (CB) at (13.6,-6.3)  {\cref{cor:critical-bracket}};
\draw[edge] (S2.east) -- (CC.west);
\draw[edge] (CC.east) -- (SC.west);
\draw[edge] (SC.east) -- (CP.west);
\draw[edge] (CP.south) -- (SD.north);
\draw[edge] (CC.south) -- (CD.north);
\draw[edge] ([xshift=5pt]CC.south) -- ++(0,-0.3) -| (CS.north);
\draw[edge] (CS.east) -- (CB.west);
\draw[edge] (CD.south) -- ++(0,-0.3) -| (CB.south);
\draw[edge] (SD.south) -- (CB.north);

% ======================= Lane 3: local queries =======================
\node[grp] at (.15,-7.7) {Local queries (hidden support)};
% shortcut: the centralized inputs are a separate dashed box so that they point only to the $K=2$ upper bound; NU cites no lemma and gets no dashed arrow.
\node[fact, text width=2.7cm] (S3) at (1.75,-8.75) {\cref{lem:exact-expansion}};
\node[fact, text width=3.4cm] (S3b) at (1.9,-10.25) {\cref{thm:sharp-subcritical,thm:perfect-two-matchings,thm:critical-detection}\\[1pt]{\tiny only for the upper bound in \cref{thm:two-perfect-query}}};
\node[box] (AP) at (5.2,-8.85)  {\cref{thm:adaptive-probe}};
\node[flag] (VP) at (13.6,-8.85) {\cref{thm:vertex-probe}};
\node[key]  (KB) at (5.2,-10.25) {\cref{lem:adaptive-kernel-bound}};
\node[flag] (NB) at (8.9,-10.25) {\cref{thm:adaptive-noisy-log-barrier}};
\node[box] (NU) at (8.9,-11.25)  {\cref{thm:adaptive-noiseless-upper}};
\node[flag] (TQ) at (13.6,-11.25) {\cref{thm:two-perfect-query}};
\node[flag] (AU) at (13.6,-10.25) {\cref{thm:adaptive-noisy-upper}};
\node[flag] (CW) at (11.35,-11.25) {\cref{cor:noise-window}};
\draw[edge] (S3.north) -- (1.75,-8.25) -- (13.6,-8.25) -- (VP.north);
\draw[edge] (S3.east) -- (AP.west);
\draw[edge] (13.6,-8.25) -- (15.6,-8.25) -- (15.6,-11.25) -- (TQ.east);
\draw[edge] (S3b.south) -- (1.9,-11.75) -- (13.6,-11.75) -- (TQ.south);
\draw[edge] (KB.east) -- (NB.west);
\draw[edge] (NB.south) -- (CW.north);
\draw[edge] (AU.south) -- (CW.north);
\draw[edge] (NU.east) -- (CW.west);

\begin{scope}[on background layer]
  \draw[lane] (0,.35) rectangle (16.0,-3.3);
  \draw[lane] (0,-3.45) rectangle (16.0,-7.45);
  \draw[lane] (0,-7.6) rectangle (16.0,-11.95);
\end{scope}
\end{tikzpicture}

%% file: figures/regime-panel.tex
\begin{tikzpicture}[
  x=1cm,y=1cm,font=\scriptsize,
  hdr/.style={font=\scriptsize\PaperHeadingFont\bfseries\color{PaperAccentDark}},
  colhead/.style={font=\tiny\bfseries\color{PaperAccentDark},align=center,text width=2.1cm},
  rowlab/.style={anchor=west,align=left,text width=4.75cm,font=\tiny\color{PaperInk}},
  ok/.style={draw=PaperRule,fill=PaperNavigationLight,line width=.45pt},
  bad/.style={draw=PaperRule,fill=PaperGold!20,line width=.45pt},
  na/.style={draw=PaperRule,fill=white,line width=.45pt},
  okmark/.style={font=\tiny\bfseries\color{PaperAccentDark}},
  cond/.style={font=\tiny\color{PaperInk},align=center,text width=2.0cm},
]
% ================= (a) ingredient x regime =================
\node[hdr,anchor=west] at (0,.55) {(a) Which ingredient proves what};
\node[colhead] at (6.1,0)   {$\alpha\le\tfrac12$};
\node[colhead] at (8.35,0)  {$\tfrac12<\alpha<1$};
\node[colhead] at (10.6,0)  {$\alpha=1$};
\node[colhead] at (12.85,0) {$\rhoPar=1$};
\node[colhead] at (15.1,0)  {$K=2$};
% row 1
\node[rowlab] at (0,-.75) {Trail decomposition $+$ exposure bound\\(\cref{lem:trail-decomp,lem:matching-exposure})};
\draw[ok]  (5.0,-1.15) rectangle (7.2,-.35);  \node[okmark] at (6.1,-.75) {\checkmark};
\draw[bad] (7.25,-1.15) rectangle (9.45,-.35); \node[cond] at (8.35,-.77) {$\times$\\[-1pt]{\tiny exposure not submultiplicative}};
\draw[bad] (9.5,-1.15) rectangle (11.7,-.35); \node[cond] at (10.6,-.77) {$\times$\\[-1pt]{\tiny same}};
\draw[ok]  (11.75,-1.15) rectangle (13.95,-.35); \node[okmark] at (12.85,-.75) {\checkmark};
\draw[ok]  (14.0,-1.15) rectangle (16.2,-.35); \node[okmark] at (15.1,-.75) {\checkmark};
% row 2
\node[rowlab] at (0,-1.65) {Two-replica saddle point\\(hypergeometric one-matching factor)};
\draw[na]  (5.0,-2.05) rectangle (7.2,-1.25);  \node[cond] at (6.1,-1.65) {--};
\draw[bad] (7.25,-2.05) rectangle (9.45,-1.25); \node[cond] at (8.35,-1.67) {$\times$\\[-1pt]{\tiny needs $\alpha=1$}};
\draw[ok]  (9.5,-2.05) rectangle (11.7,-1.25);  \node[cond] at (10.6,-1.67) {\checkmark\\[-1pt]{\tiny $(K{-}1)\rhoPar^2\le1$}};
\draw[bad] (11.75,-2.05) rectangle (13.95,-1.25); \node[cond] at (12.85,-1.67) {$\times$\\[-1pt]{\tiny $\rhoPar=1$ excluded}};
\draw[na]  (14.0,-2.05) rectangle (16.2,-1.25); \node[cond] at (15.1,-1.65) {--};
% row 3
\node[rowlab] at (0,-2.55) {Hypergeometric sampling inequality\\$J_p(u)\ge\beta D(u)-\gamma D(p)$};
\draw[na]  (5.0,-2.95) rectangle (7.2,-2.15);  \node[cond] at (6.1,-2.55) {--};
\draw[ok]  (7.25,-2.95) rectangle (9.45,-2.15); \node[cond] at (8.35,-2.57) {\checkmark\\[-1pt]{\tiny $\kap\rhoPar^2\le1$}};
\draw[na]  (9.5,-2.95) rectangle (11.7,-2.15);  \node[cond] at (10.6,-2.55) {--};
\draw[na]  (11.75,-2.95) rectangle (13.95,-2.15); \node[cond] at (12.85,-2.55) {--};
\draw[na]  (14.0,-2.95) rectangle (16.2,-2.15); \node[cond] at (15.1,-2.55) {--};
% row 4
\node[rowlab] at (0,-3.45) {$K=3$ two-factor exact count\\(\cref{thm:perfect-three-matchings})};
\draw[na]  (5.0,-3.85) rectangle (7.2,-3.05);  \node[cond] at (6.1,-3.45) {--};
\draw[ok]  (7.25,-3.85) rectangle (9.45,-3.05); \node[okmark] at (8.35,-3.45) {\checkmark};
\draw[ok]  (9.5,-3.85) rectangle (11.7,-3.05);  \node[okmark] at (10.6,-3.45) {\checkmark};
\draw[ok]  (11.75,-3.85) rectangle (13.95,-3.05); \node[okmark] at (12.85,-3.45) {\checkmark};
\draw[na]  (14.0,-3.85) rectangle (16.2,-3.05); \node[cond] at (15.1,-3.45) {--};
% row 5
\node[rowlab] at (0,-4.35) {$K=2$ bijection identity\\(\cref{thm:perfect-two-matchings})};
\draw[na]  (5.0,-4.75) rectangle (7.2,-3.95);  \node[cond] at (6.1,-4.35) {--};
\draw[na]  (7.25,-4.75) rectangle (9.45,-3.95); \node[cond] at (8.35,-4.35) {--};
\draw[na]  (9.5,-4.75) rectangle (11.7,-3.95);  \node[cond] at (10.6,-4.35) {--};
\draw[ok]  (11.75,-4.75) rectangle (13.95,-3.95); \node[cond] at (12.85,-4.37) {\checkmark\\[-1pt]{\tiny all $\alpha$}};
\draw[ok]  (14.0,-4.75) rectangle (16.2,-3.95); \node[cond] at (15.1,-4.37) {\checkmark\\[-1pt]{\tiny all $\alpha,\rhoPar$}};
% row 6
\node[rowlab] at (0,-5.25) {Posterior kernel $+$ supermartingale\\(\cref{lem:adaptive-kernel-bound})};
\draw[ok]  (5.0,-5.65) rectangle (7.2,-4.85);  \node[okmark] at (6.1,-5.25) {\checkmark};
\draw[ok]  (7.25,-5.65) rectangle (9.45,-4.85); \node[okmark] at (8.35,-5.25) {\checkmark};
\draw[ok]  (9.5,-5.65) rectangle (11.7,-4.85);  \node[okmark] at (10.6,-5.25) {\checkmark};
\draw[bad] (11.75,-5.65) rectangle (13.95,-4.85); \node[cond] at (12.85,-5.27) {$\times$\\[-1pt]{\tiny $A_{K,1}=\infty$}};
\draw[ok]  (14.0,-5.65) rectangle (16.2,-4.85); \node[cond] at (15.1,-5.27) {\checkmark\\[-1pt]{\tiny not tight}};
% row 7
\node[rowlab] at (0,-6.15) {Two-root Galton--Watson coupling\\(\cref{thm:adaptive-noiseless-upper})};
\draw[ok]  (5.0,-6.55) rectangle (7.2,-5.75);  \node[okmark] at (6.1,-6.15) {\checkmark};
\draw[ok]  (7.25,-6.55) rectangle (9.45,-5.75); \node[okmark] at (8.35,-6.15) {\checkmark};
\draw[ok]  (9.5,-6.55) rectangle (11.7,-5.75);  \node[okmark] at (10.6,-6.15) {\checkmark};
\draw[ok]  (11.75,-6.55) rectangle (13.95,-5.75); \node[okmark] at (12.85,-6.15) {\checkmark};
\draw[bad] (14.0,-6.55) rectangle (16.2,-5.75); \node[cond] at (15.1,-6.17) {$\times$\\[-1pt]{\tiny no tree-like growth}};

% row 8
\node[rowlab] at (0,-7.05) {Skeleton $+$ subtree cycle harvesting\\(\cref{thm:adaptive-noisy-upper}; sufficient, not a threshold)};
\draw[ok]  (5.0,-7.45) rectangle (7.2,-6.65);  \node[cond] at (6.1,-7.07) {\checkmark\\[-1pt]{\tiny $\kap\rhoPar^4>1$}};
\draw[ok]  (7.25,-7.45) rectangle (9.45,-6.65); \node[cond] at (8.35,-7.07) {\checkmark\\[-1pt]{\tiny $\kap\rhoPar^4>1$}};
\draw[ok]  (9.5,-7.45) rectangle (11.7,-6.65); \node[cond] at (10.6,-7.07) {\checkmark\\[-1pt]{\tiny $\kap\rhoPar^4>1$}};
\draw[bad] (11.75,-7.45) rectangle (13.95,-6.65); \node[cond] at (12.85,-7.07) {$\times$\\[-1pt]{\tiny two-root better}};
\draw[bad] (14.0,-7.45) rectangle (16.2,-6.65); \node[cond] at (15.1,-7.07) {$\times$\\[-1pt]{\tiny $\kap\le1$ here}};

% ================= (b) bound heatmap =================
\begin{scope}[yshift=-0.9cm]
\node[hdr,anchor=west] at (0,-7.2) {(b) Strongest $n$-uniform bound when $\kap\rhoPar^2<1$};
\node[colhead,text width=2.6cm] at (6.3,-7.75)  {$K=2$};
\node[colhead,text width=2.6cm] at (9.1,-7.75)  {$K=3$};
\node[colhead,text width=2.6cm] at (11.9,-7.75) {$K\ge4$};
\node[rowlab] at (0,-8.35) {$\alpha\le\tfrac12$};
\node[rowlab] at (0,-9.1)  {$\tfrac12<\alpha<1$};
\node[rowlab] at (0,-9.85) {$\alpha=1$};
\foreach \y in {-8.35,-9.1,-9.85}{
  \draw[draw=PaperRule,fill=PaperAccent,line width=.45pt] (5.0,\y-.33) rectangle (7.6,\y+.33);
  \node[font=\tiny\bfseries,color=white] at (6.3,\y) {sharp $\Bchi$};
}
\draw[draw=PaperRule,fill=PaperAccent,line width=.45pt] (7.7,-8.68) rectangle (10.3,-8.02);
\node[font=\tiny\bfseries,color=white] at (9.0,-8.35) {sharp $\Bchi$};
\foreach \y in {-9.1,-9.85}{
  \draw[draw=PaperRule,fill=PaperNavigation!65,line width=.45pt] (7.7,\y-.33) rectangle (10.3,\y+.33);
  \node[font=\tiny,color=white] at (9.0,\y) {$(1{-}4\alpha^2\rhoPar^4)^{-3}$};
}
\draw[draw=PaperRule,fill=PaperAccent,line width=.45pt] (10.4,-8.68) rectangle (13.0,-8.02);
\node[font=\tiny\bfseries,color=white] at (11.7,-8.35) {sharp $\Bchi$};
\foreach \y in {-9.1,-9.85}{
  \draw[draw=PaperRule,fill=PaperGold!40,line width=.45pt] (10.4,\y-.33) rectangle (13.0,\y+.33);
  \node[font=\tiny,color=PaperInk,align=center,text width=2.4cm] at (11.7,\y) {$e$-scaled if $e\kap\rhoPar^2{<}1$,\\else asymptotic only};
}
% legend
\draw[draw=PaperRule,fill=PaperAccent,line width=.45pt] (13.4,-8.55) rectangle (13.75,-8.25);
\node[anchor=west,font=\tiny,color=PaperInk,text width=2.7cm] at (13.85,-8.35) {sharp: $\ChiSq\le\Bchi$ for all $n$};
\draw[draw=PaperRule,fill=PaperNavigation!65,line width=.45pt] (13.4,-9.15) rectangle (13.75,-8.85);
\node[anchor=west,font=\tiny,color=PaperInk,text width=2.7cm] at (13.85,-9.05) {exact $K=3$ constant (not sharp)};
\draw[draw=PaperRule,fill=PaperGold!40,line width=.45pt] (13.4,-9.75) rectangle (13.75,-9.45);
\node[anchor=west,font=\tiny,color=PaperInk,text width=2.7cm] at (13.85,-9.75) {$e$-scaled (\cref{thm:exposure-e}); outside it only the asymptotic limit};
\end{scope}
\end{tikzpicture}

%% file: sections/deferred-proofs.tex
The proofs follow the order of the main text, one subsection per statement group. \Cref{app:exposure-proofs} establishes the exposure and expansion identities of \Cref{sec:preliminaries}; \Cref{app:subcritical-proofs} proves the modules of \Cref{sec:subcritical-modules} and assembles \Cref{thm:sharp-subcritical} at low density, \Cref{app:two-matching-proofs} proves \Cref{sec:two-matchings}, and \Cref{app:subcritical-dense} completes the subcritical law at dense matchings; \Cref{app:supercritical-proofs} and \Cref{app:critical-proofs} cover \Cref{sec:positive} and \Cref{sec:critical}; \Cref{app:blind-probe-proofs,app:noisy-lower-proofs,app:local-upper-proofs} prove the local-access results of \Cref{sec:blind-probes,sec:adaptive-birthday}, \Cref{sec:adaptive-noisy}, and \Cref{sec:adaptive-noisy-upper,sec:adaptive-endpoints}, respectively. Every statement is restated before its proof.

\phantomsection\label{app:deferred-proofs}

\subsection{Exposure, expansion, and trail decomposition}
\label{app:exposure-proofs}

We first record the exact exposure probability, the Eulerian expansion of the likelihood ratio, and the closed-trail decomposition used at low density.

\MatchingExposure*

\begin{proof}[Proof of \Cref{lem:matching-exposure}]
Slot independence gives $\PH(F\subseteq E(H))=\prod_j\Prob(F_j\subseteq M_j)$. If two pairs in $F_j$ share a vertex or $d_j>m$, the probability is zero. Otherwise, there are $\binom{n}{m}^2m!=\ffact nm^2/m!$ size-$m$ matchings, of which $\ffact{n-d_j}{m-d_j}^2/(m-d_j)!$ contain $F_j$; their ratio is $\ffact m{d_j}/\ffact n{d_j}^2$, proving~(a).

For~(b), it suffices to consider $0\le d_j\le m$. Write the slot factor as $\prod_{i=0}^{d_j-1}(m-i)/(n-i)^2$. Since $m\le n/2$, every $0\le i<m$ satisfies
\[
  n^2(m-i)-m(n-i)^2=i\bigl(n(2m-n)-mi\bigr)\le0,
\]
so $(m-i)/(n-i)^2\le m/n^2\le\alpha/n$. Multiplying over $i$ and $j$ proves the bound.
\end{proof}

The exposure formula is where the matching structure enters; the next proof sums it over all edge subsets and averages the hidden signs.

\ExactExpansion*

\begin{proof}[Proof of \Cref{lem:exact-expansion}]
Averaging over $\sigma$ and expanding the edgewise likelihood product gives
\[
  L_H(Y)=\E_\sigma\!\left[\prod_{e=(u,v,j)\in E(H)}(1+\rhoPar Y_e\sigma_u\sigma_v)\right]
  =\sum_{F\subseteq E(H)}\rhoPar^{\abs F}\left(\prod_{e\in F}Y_e\right)\E_\sigma\!\left[\prod_w\sigma_w^{\degF(w)}\right].
\]
Independent Rademacher signs make the last expectation $\ind[F\text{ is Eulerian}]$, proving~(a). For~(b), the characters $\prod_{e\in F}Y_e$ are orthonormal under $\Pno(\cdot\mid H)$; Parseval, removal of the empty-set term, and odd-size vanishing give the formula.

For~(c), integrating out the independent uniform labels on $E(H)\setminus E'$ gives the conditional expectation. Taking it termwise in~(a) uses $\E_{\NO}[\prod_{e\in F\setminus E'}Y_e\mid H,Y_{E'}]=\ind[F\subseteq E']$. A forest has only the empty Eulerian subset, so its likelihood ratio is identically $1$. The same product formula defines $L_{H'}$ for an arbitrary finite slot-labeled bipartite multigraph $H'$.
\end{proof}

Part~(b) leaves the counting of Eulerian sets, which the trail decomposition reduces to a single-trail generating function.

\TrailDecomp*

\begin{proof}[Proof of \Cref{lem:trail-decomp}]
For~(a), let $A:=\mathbf1_K\mathbf1_K\T-I_K$. Its eigenvalues are $K-1$ with multiplicity $1$ and $-1$ with multiplicity $K-1$, so $\abs{\Col_{2\ell}(K)}=\tr(A^{2\ell})=(K-1)^{2\ell}+K-1$ for all $K,\ell\ge1$, including $K=1$. Each $\mathbf e\in\Trail_{2\ell}$ uniquely determines its $\ell$ vertices in each part and its coloring, hence $\abs{\Trail_{2\ell}}\le n^{2\ell}\abs{\Col_{2\ell}(K)}$.

Define the even shift $R(e_0,\dots,e_{2\ell-1}):=(e_2,\dots,e_{2\ell-1},e_0,e_1)$ and reversal $S(e_0,\dots,e_{2\ell-1}):=(e_{2\ell-1},\dots,e_1,e_0)$. Both preserve $\Trail_{2\ell}$: for $S$, setting $u'_a:=u_{\ell-a\bmod\ell}$ and $v'_a:=v_{\ell-1-a}$ gives the required representation. Since $R^\ell=S^2=\mathrm{id}$ and $SR=R^{-1}S$, these generate a dihedral group $D_{2\ell}$ of size $2\ell$ (with $R=\mathrm{id}$ when $\ell=1$). The $2\ell$ elements $\{R^k,R^kS:0\le k<\ell\}$ map the initial entry to all $2\ell$ distinct entries of $\mathbf e$. Thus every orbit has size $2\ell$ and a unique representative in $\Trail_{2\ell}^{\min}$.

For~(b), initialize $F_{\mathrm{rem}}\gets F$. While nonempty, choose $e_0=(u_0,v_0,c_0):=\min_\prec F_{\mathrm{rem}}$, start at $u_0$, traverse $e_0$, and delete it. While the current vertex $x\neq u_0$, traverse the $\prec$-least remaining edge incident to $x$ and delete it; stop upon first returning to $u_0$. Between trails all remaining degrees are even; during a trail only $u_0$ and $x\neq u_0$ have odd remaining degree. The walk therefore cannot stall before returning to $u_0$ in an even number $2\ell_i\ge2$ of steps. Immediate deletion makes the entries distinct, and matching consistency makes consecutive slots distinct, including at wrap-around. Repeating gives edge-disjoint $\mathbf e^{(i)}\in\Trail^{\min}$ whose minimum edges strictly increase. Since $F$ is the union of their edge sets, the map is injective.
\end{proof}

With the exposure identities and the trail decomposition in hand, we turn to the subcritical regime, starting with the low-density modules.

\subsection{The subcritical law at low density}
\label{app:subcritical-proofs}

The subcritical proof has four modules, recorded here in the order of \Cref{thm:sharp-subcritical}: the low-density second-moment bound, its matching lower bound, the short-cycle likelihood limit, the two-matching identity, and the weak-recovery statement for a single permutation.

The orbit count is the only combinatorial input to the subcritical bound, whose proof sums the resulting generating function.

\SubcriticalBound*

\begin{proof}[Proof of \Cref{thm:subcritical}]
The common support marginal makes the joint likelihood ratio $L_H(Y)$, so the tower property gives $\ChiSq(\Pyes\,\|\,\Pno)=\E_H[\E_{\NO}[L_H(Y)^2\mid H]-1]=\E_H[\ChiSq(\Pyes(\cdot\mid H)\,\|\,\Pno(\cdot\mid H))]$. By \Cref{lem:exact-expansion}(b), in which odd sizes vanish, and \Cref{lem:matching-exposure}(b),
\[
  \ChiSq(\Pyes\,\|\,\Pno)
  =\sum_{\varnothing\neq F\text{ Eulerian}}\rhoPar^{2\abs F}\PH(F\subseteq E(H))
  \le\sum_{\substack{\varnothing\neq F\text{ Eulerian}\\\PH(F\subseteq E(H))>0}}\left(\frac{\alpha\rhoPar^2}{n}\right)^{\abs F}.
\]
Let $\mathcal F_h\subseteq(\Trail^{\min})^h$ be the $h$-tuples with pairwise disjoint edge sets. The symmetric group $S_h$ acts freely on $\mathcal F_h$, and each orbit has one representative with strictly increasing minimum edges. Applying \Cref{lem:trail-decomp}(b) and invariance of the nonnegative weights gives
\begin{align*}
  \ChiSq(\Pyes\,\|\,\Pno)
  &\le\sum_{h=1}^{\infty}\frac1{h!}\sum_{(\mathbf e^{(1)},\dots,\mathbf e^{(h)})\in\mathcal F_h}\prod_{i=1}^h\left(\frac{\alpha\rhoPar^2}{n}\right)^{\abs{E(\mathbf e^{(i)})}}\\
  &\le\sum_{h=1}^{\infty}\frac1{h!}\left(\sum_{\mathbf e\in\Trail^{\min}}\left(\frac{\alpha\rhoPar^2}{n}\right)^{\abs{E(\mathbf e)}}\right)^h
  =\exp\!\left(\sum_{\ell=1}^{\infty}\abs{\Trail_{2\ell}^{\min}}\left(\frac{\alpha\rhoPar^2}{n}\right)^{2\ell}\right)-1.
\end{align*}
By \Cref{lem:trail-decomp}(a), the exponent is at most
\[
  \Psi:=\sum_{\ell=1}^{\infty}\frac{(\alpha\rhoPar^2)^{2\ell}}{2\ell}\bigl((K-1)^{2\ell}+K-1\bigr)
  =\frac12\sum_{\ell=1}^{\infty}\frac{(\kap\rhoPar^2)^{2\ell}}{\ell}
  +\frac{K-1}{2}\sum_{\ell=1}^{\infty}\frac{(\alpha\rhoPar^2)^{2\ell}}{\ell}.
\]
Both rates are less than $1$, so $\sum_{\ell\ge1}z^\ell/\ell=-\ln(1-z)$ gives $\exp(\Psi)-1=\Bchi$, proving~(a). At $K=1$, $\Psi=\Bchi=0$.

For~(b), put $M:=1+\ChiSq(\Pyes\,\|\,\Pno)$. For any event $A$, Cauchy--Schwarz gives $\Pyes(A)\le\sqrt{M\Pno(A)}$, hence $\Pno(A)\ge\Pyes(A)^2/M$. With $x:=\Pyes(A)$,
\[
  \Pno(A)+\Pyes(A^c)\ge1-x+x^2/M.
\]
If $1\le M\le2$, the minimum is $1-M/4\ge1/(M+1)$; if $M>2$, the quadratic decreases on $[0,1]$ to $1/M>1/(M+1)$. Taking the infimum over $A$ proves $1-\TV\ge1/(M+1)\ge1/(2+\Bchi)$.
\end{proof}

The upper bound is non-asymptotic; the matching lower bound is obtained by retaining only packs of vertex-disjoint cycles.

\SubcriticalLimit*

\begin{proof}[Proof of \Cref{thm:subcritical-limit}]
Fix $L,R\ge1$ and a vector $\mathbf r=(r_1,\dots,r_L)$ with $1\le\sum_{\ell=1}^Lr_\ell\le R$. Retain only Eulerian sets formed by $r_\ell$ vertex-disjoint simple cycles of length $2\ell$ for each $\ell\in[L]$; the cycles are uniquely recovered as the nontrivial connected components of $F$, so distinct packs give distinct Eulerian sets. Such a set has $\abs F=\sum_\ell2\ell r_\ell$, hence weight $\rhoPar^{2\abs F}=\prod_\ell\rhoPar^{4\ell r_\ell}$. By \Cref{lem:cycle-packings}, the expected number of these packs is $\prod_\ell\mu_\ell^{r_\ell}/r_\ell!+O_{\alpha,K,L,\mathbf r}(n^{-1})$. Because all terms are nonnegative, discarding every other Eulerian set gives
\[
  \ChiSq(\Pyes\,\|\,\Pno)
  \ge\sum_{\substack{\mathbf r\in\Z_{\ge0}^L\\1\le\sum_\ell r_\ell\le R}}
  \prod_{\ell=1}^L\frac{(\mu_\ell\rhoPar^{4\ell})^{r_\ell}}{r_\ell!}
  +O_{\alpha,K,L,R}(n^{-1}).
\]
Taking $n\to\infty$, then $R\to\infty$ and $L\to\infty$, yields $\liminf_n\ChiSq\ge\exp(\sum_{\ell\ge1}\mu_\ell\rhoPar^{4\ell})-1$. The sum converges exactly when $\kap\rhoPar^2<1$, with value $\Bchi$ by the same logarithmic evaluation as \Cref{thm:subcritical}. The upper bound $\ChiSq\le\Bchi$ for every $n$ proves equality.
\end{proof}

The second-moment convergence determines $\Var(W)$ but not the law of $W$; the next proof upgrades the second-moment convergence to the Poisson-product law and the total-variation limit.

\LikelihoodLimit*

\begin{proof}[Proof of \Cref{thm:likelihood-limit}]
The case $K=1$ is immediate: $H$ is a single matching, $L_H(Y)=W=1$, and $\Pr(W=0)=0$. Assume now $K\ge2$. By orthogonality of the characters $\chi_F$ under the null,
\[
  \E_{\NO}[(L_H-\widetilde L_H^{(L)})^2]
  =\E_{\NO}[L_H^2]-\E_{\NO}[(\widetilde L_H^{(L)})^2].
\]
\Cref{thm:subcritical-limit} gives convergence of the first term to $\exp(\sum_{\ell\ge1}\mu_\ell\rhoPar^{4\ell})$. The same cycle-packing argument, restricted to $\mathcal D_L(H)$ and $0\le\sum_{\ell\le L}r_\ell\le R$ before taking $R\to\infty$, gives $\liminf_n\E_{\NO}[(\widetilde L_H^{(L)})^2]\ge\exp(\sum_{\ell\le L}\mu_\ell\rhoPar^{4\ell})$. Subtraction proves~(d).

For fixed $L$, let $\mathcal G_{n,L}$ be the event that all simple cycles of lengths at most $2L$ are pairwise vertex-disjoint. The expected number of intersecting ordered pairs of such cycles is $O_{\alpha,K,L}(n^{-1})$ by the union-template argument in \Cref{app:cycle-packings}. Hence $\Pr(\mathcal G_{n,L})\to1$. On $\mathcal G_{n,L}$,
\[
  \widetilde L_H^{(L)}(Y)
  =\prod_{\ell=1}^L\prod_{C\in\Cyc_\ell(H)}(1+\rhoPar^{2\ell}\chi_C)
  =\prod_{\ell=1}^L(1+\rhoPar^{2\ell})^{X_\ell^+}(1-\rhoPar^{2\ell})^{X_\ell^-}.
\]
The joint factorial-moment display in \Cref{app:cycle-packings} and the method of moments give $(\abs{\Cyc_\ell(H)})_{\ell\le L}\xrightarrow{d}(Z_\ell^++Z_\ell^-)_{\ell\le L}$. On $\mathcal G_{n,L}$ the cycles are edge-disjoint, so under the null their characters are independent uniform signs; conditional on the cycle counts, the signed counts are independent binomial thinnings with probability $1/2$. Since $\Pr(\mathcal G_{n,L})\to1$, Poisson thinning yields $(X_\ell^+,X_\ell^-)_{\ell\le L}\xrightarrow{d}(Z_\ell^+,Z_\ell^-)_{\ell\le L}$, and hence $\widetilde L_H^{(L)}\xrightarrow{d}W_L:=\prod_{\ell=1}^L(1+\rhoPar^{2\ell})^{Z_\ell^+}(1-\rhoPar^{2\ell})^{Z_\ell^-}$.

For each $\ell$, $U_\ell:=(1+\rhoPar^{2\ell})^{Z_\ell^+}(1-\rhoPar^{2\ell})^{Z_\ell^-}$ is independent with $\E U_\ell=1$ and $\E U_\ell^2=\exp(\mu_\ell\rhoPar^{4\ell})$. Thus $(W_L)_{L\ge1}$ is a nonnegative $L^2$-bounded martingale with $\sup_L\E W_L^2=\exp(\sum_{\ell\ge1}\mu_\ell\rhoPar^{4\ell})=1+\Bchi<\infty$. By the $L^2$ martingale convergence theorem, $W_L\to W$ almost surely and in $L^2$, and $\E W=1$, $\Var(W)=\Bchi$. For any bounded $1$-Lipschitz $f$, the triangle inequality gives
\[
  |\E_{\NO}[f(L_H)]-\E[f(W)]|
  \le\|L_H-\widetilde L_H^{(L)}\|_2+|\E_{\NO}[f(\widetilde L_H^{(L)})]-\E[f(W_L)]|+\|W_L-W\|_2,
\]
which tends to zero after first taking $\limsup_n$ and then $L\to\infty$. This proves~(a). Uniform second-moment boundedness of $L_H$ gives uniform integrability and hence $\E\abs{L_H-1}\to\E\abs{W-1}$, proving~(b).

For~(c), if $\rhoPar<1$, write $\xi_\ell:=Z_\ell^+\ln(1+\rhoPar^{2\ell})+Z_\ell^-\ln(1-\rhoPar^{2\ell})$. Then $\E\xi_\ell=\frac{\mu_\ell}{2}\ln(1-\rhoPar^{4\ell})$ and
\[
  \Var(\xi_\ell)=\frac{\mu_\ell}{2}\left[\ln^2(1+\rhoPar^{2\ell})+\ln^2(1-\rhoPar^{2\ell})\right],
\]
both absolutely summable over $\ell\ge1$ because $\mu_\ell\rhoPar^{4\ell}$ is summable. Kolmogorov's two-series theorem implies that $\sum_\ell\xi_\ell$ converges almost surely to a finite real random variable, so $W=\exp(\sum_\ell\xi_\ell)>0$ almost surely. The standard likelihood-ratio criterion then gives mutual contiguity.

If $\rhoPar=1$, the hypothesis $\kap\rhoPar^2<1$ forces $\kap<1$, so $\sum_\ell\mu_\ell<\infty$. Thus $\sum_\ell Z_\ell^-\sim\mathrm{Pois}(\frac12\sum_\ell\mu_\ell)$, and $W=0$ exactly when at least one $Z_\ell^-$ is nonzero. Summing $\mu_\ell$ gives the displayed closed form. Moreover, $W\in\{0\}\cup[1,\infty)$, so $\E W=1$ implies $\tfrac12\E\abs{W-1}=\Pr(W=0)$.

It remains to identify the negative-cycle probability. Let $A_n$ be the event that a simple cycle has negative character and let $A_{n,L}$ restrict this event to lengths at most $2L$. The signed-cycle convergence above gives $\Pr_{\NO}(A_{n,L})\to1-\exp(-\tfrac12\sum_{\ell\le L}\mu_\ell)$. On the other hand,
\[
  \Pr_{\NO}(A_n)\le\Pr_{\NO}(A_{n,L})+\E_H\!\left[\sum_{\ell>L}\abs{\Cyc_\ell(H)}\right]
  \le\Pr_{\NO}(A_{n,L})+\sum_{\ell>L}\mu_\ell,
\]
using $\E_H\abs{\Cyc_\ell(H)}\le\mu_\ell$. Taking $n\to\infty$ and then $L\to\infty$ yields $\Pr_{\NO}(A_n)\to\Pr(W=0)$. Under $\Pyes$, every simple cycle has positive character, so the planted error is zero and the null error is $1-\Pr_{\NO}(A_n)\to\Pr(W>0)$.
\end{proof}

\subsection{Two matchings: exact counts and vanishing overlap}
\label{app:two-matching-proofs}

The case $K=2$ is the one regime in which the Eulerian sets can be counted exactly, and the next proof does so at every density.

\PerfectTwoMatchings*

\begin{proof}[Proof of \Cref{thm:perfect-two-matchings}]
Every vertex has degree at most $2$, so a nonempty Eulerian set $F$ with $\abs{F}=2\ell$ covers exactly $\ell$ vertices of each part, all of degree $2$, and $F$ is a pair of bijections between these two vertex sets, one from each matching. Conversely every such pair is Eulerian. There are $\binom n\ell^{2}(\ell!)^{2}$ such pairs, and \Cref{lem:matching-exposure}(a) gives each one exposure probability $\bigl(\ffact{m}{\ell}/\ffact{n}{\ell}^{2}\bigr)^{2}$, since $\ell\le m$. By \Cref{lem:exact-expansion}(b),
\begin{align*}
  1+\ChiSq(\Pyes\,\|\,\Pno)
  &=\E_H\Bigl[1+\ChiSq\bigl(\Pyes(\cdot\mid H)\,\|\,\Pno(\cdot\mid H)\bigr)\Bigr]\\
  &=\sum_{\ell=0}^{m}\rhoPar^{4\ell}\binom n\ell^{2}(\ell!)^{2}\Bigl(\frac{\ffact{m}{\ell}}{\ffact{n}{\ell}^{2}}\Bigr)^{2}
  =\sum_{\ell=0}^{m}\rhoPar^{4\ell}\Bigl(\frac{\ffact{m}{\ell}}{\ffact{n}{\ell}}\Bigr)^{2},
\end{align*}
using $\binom n\ell\,\ell!=\ffact n\ell$. Since $(m-i)/(n-i)\le m/n\le\alpha$ for $0\le i<m$, each term is at most $(\alpha^2\rhoPar^4)^\ell$, which gives the uniform bound. For fixed $\ell$ the term converges to $(\alpha^2\rhoPar^4)^\ell$, and dominated convergence gives the limit $\sum_{\ell\ge0}(\alpha^2\rhoPar^4)^\ell-1=\Bchi(\alpha,2,\rhoPar)$, whose $\ell$-th summand matches $\mu_\ell\rhoPar^{4\ell}$ because $\mu_\ell=\alpha^{2\ell}/\ell$ when $K=2$. The remaining conclusions follow from the proof of \Cref{thm:likelihood-limit}, whose only input beyond fixed-size cycle moments, valid at every $\alpha$ (\Cref{app:cycle-packings}), is the convergence $\E_{\NO}[L_H^2]\to1+\Bchi$ just proved.

For the endpoint $\rhoPar=1$, the identity at $\alpha=1$ gives $1+\ChiSq=n+1$, so $\ChiSq=n$ (equivalently $\E_H2^{\abs{C(\pi)}}=n+1$ by the permutation cycle index \citep{ABT03}). Write the two matchings as bijections $f,g:U\to V$, so $\pi:=g^{-1}\circ f$ is a uniform permutation of $U$ whose $\ell$-cycles are exactly the vertex-simple $2\ell$-cycles of $H$. Conditional on $\pi$, the cycle characters are independent uniform signs under $\Pno$, so the probability of no negative cycle is $2^{-\abs{C(\pi)}}\to0$ because $\abs{C(\pi)}\to\infty$ in probability. No negative cycle is possible under $\Pyes$, so the negative-cycle test has vanishing total error.
\end{proof}

The permutation representation of the two matchings also controls recovery: the next proof shows that no estimator achieves weak recovery in the component-overlap sense when $\rhoPar<1$.

\NoWeakRecoveryTwo*

\begin{proof}[Proof of \Cref{thm:no-weak-recovery-two}]
On a cycle no global ferromagnetic gauge exists when the cycle is frustrated, so we compute the conditional means directly from the Eulerian expansion. Fix $i,j\in C$ and let $P_1,P_2$ be the two paths joining $i,j$, with characters $\chi_1,\chi_2$ and lengths $d_1,d_2$. The only even-boundary subsets of the cycle are $\varnothing,P_1,P_2,P_1\cup P_2$, so the exact conditional mean is
\[
  \E(\sigma_i\sigma_j\mid Y)=\frac{\rhoPar^{d_1}\chi_1+\rhoPar^{d_2}\chi_2}{1+\rhoPar^{d_1+d_2}\chi_1\chi_2}.
\]
If $\chi_1\chi_2=1$ this is at most $\rhoPar^{d_1}+\rhoPar^{d_2}$ in absolute value. If $\chi_1\chi_2=-1$, assume without loss of generality $d_1\le d_2$, so that the numerator has absolute value $\rhoPar^{d_1}-\rhoPar^{d_2}$; then the same bound reduces to $2\ge\rhoPar^{2d_1}+\rhoPar^{d_1+d_2}$, which always holds. In either case,
\[
  \sum_{i,j\in C}\abs{\E(\sigma_i\sigma_j\mid Y)}
  \le |C|+2|C|\sum_{d=1}^{|C|-1}\rhoPar^d
  \le\frac{1+\rhoPar}{1-\rhoPar}\,|C|=:C_{\rhoPar}|C|.
\]
Consequently, for every deterministic estimator $\tau$, conditional on $Y$,
\[
  \E\!\left[\left|\sum_{i\in C}\sigma_i\tau_i\right|\;\middle|\;Y\right]
  \le\left(\sum_{i,j\in C}\tau_i\tau_j\E(\sigma_i\sigma_j\mid Y)\right)^{1/2}
  \le\left(\sum_{i,j\in C}\abs{\E(\sigma_i\sigma_j\mid Y)}\right)^{1/2}
  \le\sqrt{C_{\rhoPar}|C|}.
\]
The first inequality is conditional Cauchy--Schwarz, and the second drops possible negative correlations.
Taking expectations over the permutation and applying Cauchy--Schwarz to the components gives
\[
  \E\mathcal R_n(\tau)
  \le\frac1n\E\!\left[\sum_C\sqrt{C_{\rhoPar}|C|}\right]
  \le\frac1n\sqrt{2n\,C_{\rhoPar}\,\E\abs{C(\pi)}}
  =\sqrt{\frac{2C_{\rhoPar}\,\E\abs{C(\pi)}}{n}},
\]
where $\abs{C(\pi)}$ is the number of permutation cycles. Since $\E\abs{C(\pi)}=\sum_{\ell=1}^n1/\ell=O(\log n)$, the right-hand side tends to zero. Randomized estimators are handled by conditioning on their independent randomness. Finally, at $\rhoPar=1$, choose an arbitrary root in each component and propagate vertex signs from its edge labels; this recovers every $\sigma_v$ up to the component's global sign, so each absolute component overlap equals its size.
\end{proof}

The low-density arguments are complete. The remaining subcritical range, where matching exposure loses sub-multiplicativity, is handled by the dense-matching estimates of this subsection.

\subsection{The subcritical law at dense matchings}
\label{app:subcritical-dense}

The remaining proofs establish the full-density subcritical theory. The case $K=3$ already displays the mechanism: every Eulerian set is a union of cycles, so the pack count is explicit.

\begin{theorem}[Three matchings above half density]
\label{thm:perfect-three-matchings}
Take $K=3$, $\alpha\in(1/2,1]$, and $\rhoPar\in[0,1]$ with $2\alpha\rhoPar^2<1$ in \Cref{def:matching-support}. Let $\mu_\ell=\alpha^{2\ell}(4^\ell+2)/(2\ell)$ and let $Z_\ell^+,Z_\ell^-\sim\mathrm{Pois}(\mu_\ell/2)$ be independent over $\ell\ge1$. Define $W$ and $\widetilde L_H^{(L)}$ as in \Cref{thm:likelihood-limit}. Then, for every $n\ge1$,
\[
  1+\ChiSq(\Pyes\,\|\,\Pno)\le(1-4\alpha^2\rhoPar^4)^{-3},
\]
and
\[
  \lim_{n\to\infty}\ChiSq(\Pyes\,\|\,\Pno)
  =\exp\!\Bigl(\sum_{\ell\ge1}\mu_\ell\rhoPar^{4\ell}\Bigr)-1
  =\Bchi(\alpha,3,\rhoPar).
\]
Under $\Pno$, one has $L_H(Y)\xrightarrow{d}W$ together with $\E W=1$ and $\Var(W)=\Bchi(\alpha,3,\rhoPar)$, hence $\lim_n\TV(\Pyes,\Pno)=\tfrac12\E\abs{W-1}<1$, and the laws are mutually contiguous. The short-cycle projection obeys the $L^2$ approximation in \Cref{thm:likelihood-limit}(d).
\end{theorem}

\begin{proof}
Every degree is at most $3$, so every Eulerian set is a vertex-disjoint union of cycles for every $\alpha$. Let $M_n$ be the sum of the weights $\rhoPar^{2\abs F}\PH(F\subseteq E(H))$, including the empty set. A pack covering $\ell$ vertices on each side has slot counts $D_1+D_2+D_3=2\ell$ with $0\le D_j\le\ell$. As in the perfect-matching case, $\prod_j(n)_{D_j}\ge(n)_\ell^2$. For $d\le m=\lfloor\alpha n\rfloor$,
\[
  \frac{(m)_d}{(n)_d}=\prod_{i=0}^{d-1}\frac{m-i}{n-i}\le\Bigl(\frac{m}{n}\Bigr)^d\le\alpha^d,
\]
while $(m)_d=0$ for $d>m$. Therefore the exposure is at most $\alpha^{2\ell}/(n)_\ell^2$, and each pack has weight at most $\rhoPar^{4\ell}\alpha^{2\ell}/(n)_\ell^2$.

It remains to count the packs on a fixed set of $\ell$ left and $\ell$ right vertices. Each pack is a properly $3$-edge-colored $2$-factor; write $M_\ell$ for their number and $D_j$ for the number of edges of color $j$, so $D_1+D_2+D_3=2\ell$ and $0\le D_j\le\ell$. Given the color counts, choose the missing color at each of the $\ell$ left vertices and at each of the $\ell$ right vertices, then choose a perfect matching of the $D_j$ edges of each color. Thus, with $a_j:=\ell-D_j\ge0$ and $a_1+a_2+a_3=\ell$,
\[
  \frac{M_\ell}{(\ell!)^2}
  =\sum_{\substack{a_1+a_2+a_3=\ell\\a_j\ge0}}
    \frac{\prod_{j=1}^3(\ell-a_j)!}{\prod_{j=1}^3a_j!^2}
  =\sum_{\mathbf a}\binom{a_2+a_3}{a_2}\binom{a_1+a_3}{a_1}\binom{a_1+a_2}{a_1}
  \le\binom{\ell+2}{2}4^\ell .
\]
Choosing the covered vertices contributes $\binom{n}{\ell}^2/(n)_\ell^2=1/(\ell!)^2$. Hence
\[
  M_n\le\sum_{\ell\ge0}\binom{\ell+2}{2}(4\alpha^2\rhoPar^4)^\ell=(1-4\alpha^2\rhoPar^4)^{-3}.
\]
The hypothesis $2\alpha\rhoPar^2<1$ is exactly $4\alpha^2\rhoPar^4<1$.

For the limit, fix $L$. Packs covering at most $L$ vertices on each side have fixed cycle type. \Cref{lem:cycle-packings} supplies their expectations for every $\alpha\in(0,1]$: the slot counts are fixed, so the falling-factorial ratio is $(\alpha/n)^{2N}(1+O_L(n^{-1}))$. Summing the finitely many types produces $E_{n,L}\to E_L$, and $E_L$ increases to $\exp(\sum_{\ell\ge1}\mu_\ell\rhoPar^{4\ell})$. The complementary packs cover more than $L$ vertices on each side and contribute at most $\sum_{\ell>L}\binom{\ell+2}{2}(4\alpha^2\rhoPar^4)^\ell$, which is independent of $n$ and tends to zero with $L$. Thus $M_n$ converges to $1+\Bchi(\alpha,3,\rhoPar)$.

Orthogonality gives the same $L^2$ identity as in \Cref{thm:likelihood-limit}. The full second moment converges by the previous paragraph, and the truncated moment has liminf $\exp(\sum_{\ell\le L}\mu_\ell\rhoPar^{4\ell})$ by the fixed-type count, so the short-cycle projection is an $L^2$ approximation.

An intersecting pair of cycles of length at most $2L$ has finitely many slot-colored templates. A template with $v$ vertices and $e$ edges has at most $n^v$ embeddings and exposure $(\alpha/n)^e(1+O_L(n^{-1}))$. Any component containing an intersection has cycle rank at least $2$, hence $v-e\le-1$, and the expected number of such pairs is $O_L(n^{-1})$. Therefore $\Pr(\mathcal G_{n,L})\to1$, the short cycles are jointly Poisson after sign thinning, and $\widetilde L_H^{(L)}\xrightarrow{d}W_L$. Summability of $\mu_\ell\rhoPar^{4\ell}$ makes $(W_L)$ an $L^2$-bounded martingale, and the approximation upgrades this to $L_H\xrightarrow{d}W$. The uniform bound on $M_n$ gives uniform integrability and the total-variation limit. Here $\alpha>1/2$ forces $\rhoPar<1$. The means and variances of $\ln(1\pm\rhoPar^{2\ell})$ are then absolutely summable against $\mu_\ell$, so Kolmogorov's two-series theorem yields $W>0$ almost surely and the likelihood-ratio criterion gives mutual contiguity.
\end{proof}

The pack estimate at $K=3$ used that the exposure of a cycle is at most $\alpha^{2\ell}/(n)_\ell^2$; the next lemma records this bound for every $K$ and $\alpha$.

\begin{lemma}[Sharp cycle weights at every density]
\label{lem:sharp-cycle-weight}
Fix $K\ge2$, $\alpha\in(0,1]$, and $\rhoPar\in[0,1]$. For every $n\ge1$ and every $\ell\ge1$,
\[
  \sum_{C\in\Cyc_\ell}\rhoPar^{2\abs C}\PH(C\subseteq E(H))
  \le\frac{(K-1)^{2\ell}+K-1}{2\ell}\,(\alpha\rhoPar^2)^{2\ell}.
\]
If $\kap\rhoPar^2<1$, the sum of these bounds over $\ell>L$ tends to zero as $L\to\infty$.
\end{lemma}

\begin{proof}
A vertex-simple cycle with $\ell$ vertices on each side has $2\ell$ edges and slot counts summing to $2\ell$, with each count at most $\ell$. Unbalancing the counts does not increase $\prod_j(n)_{d_j}$, so the product is minimized by a permutation of $(\ell,\ell,0,\dots,0)$ and is at least $(n)_\ell^2$. Since $(m)_d/(n)_d\le\alpha^d$, the exposure of any proper coloring is at most $\alpha^{2\ell}/(n)_\ell^2$. There are exactly $(n)_\ell^2/(2\ell)$ geometric cycles and $(K-1)^{2\ell}+K-1$ proper colorings, which gives the bound. The tail comparison is the expansion of $-\log(1-z)$.
\end{proof}

With the cycle weights under control, the perfect-matching case at every $K$ is a two-replica saddle-point estimate.

\begin{theorem}[Every perfect matching below the Kesten--Stigum line]
\label{thm:perfect-all-matchings}
Take \(K\ge2\), \(\alpha=1\), and \(\rhoPar\in[0,1)\) with \((K-1)\rhoPar^2<1\). Let \(\mu_\ell=((K-1)^{2\ell}+K-1)/(2\ell)\) and define \(W\) as in \Cref{thm:likelihood-limit}. Then
\[
  \lim_{n\to\infty}\ChiSq(\Pyes\,\|\,\Pno)
  =\exp\!\Bigl(\sum_{\ell\ge1}\mu_\ell\rhoPar^{4\ell}\Bigr)-1
  =\Bchi(1,K,\rhoPar).
\]
Under \(\Pno\), \(L_H(Y)\xrightarrow{d}W\) with \(\E W=1\) and \(\Var(W)=\Bchi(1,K,\rhoPar)\). Hence \(\lim_n\TV(\Pyes,\Pno)=\tfrac12\E\abs{W-1}<1\), the laws are mutually contiguous, and the short-cycle projection obeys the \(L^2\) approximation in \Cref{thm:likelihood-limit}(d).
\end{theorem}

\begin{proof}
The case \(\rhoPar=0\) is immediate, so take \(\rhoPar\in(0,1)\). Write \(a=1+\rhoPar^2\), \(b=1-\rhoPar^2\), \(\gamma=b/a\), \(r=a^2/b^2\), and \(c=\rhoPar^2/a\). The hypothesis \((K-1)\rhoPar^2<1\) is exactly \(Kc<1\). The polynomial estimate below remains valid on the closed line \(Kc=1\). Starting from \(1+\ChiSq=\E_H\E_{\sigma,\sigma'}\bigl[\prod_{e\in E(H)}(1+\rhoPar^2\sigma_u\sigma'_u\sigma_v\sigma'_v)\bigr]\), only the overlap vector \(\tau:=\sigma\odot\sigma'\) enters, and \(n_+\) and \(m_+\) below are its numbers of \(+1\) coordinates on \(U\) and \(V\). For a fixed \(\tau\) with \(n_+\) and \(m_+\) plus coordinates, a uniform perfect matching has \(X\sim\mathrm{Hypergeometric}(n,m_+,n_+)\) plus-to-plus endpoints and \(s=n_++m_+-2X\) disagreements. The one-matching factor is \(f=(1+\rhoPar^2)^n\E[\gamma^s]\), and
\[
  M_n:=1+\ChiSq(\Pyes\,\|\,\Pno)=2^{-2n}\sum_{n_+,m_+}\binom n{n_+}\binom n{m_+}f^K.
\]
The two margins are symmetric. For either margin and every \(y>0\), extracting \([x^{n_+}](1+x)^{n-m_+}(1+rx)^{m_+}\) gives
\[
  \E[r^X]\le\frac{(1+y)^{n-m_+}(1+ry)^{m_+}}{y^{n_+}\binom n{n_+}}.
\]
Let \(h(p)=-p\ln p-(1-p)\ln(1-p)\) and \(D(p)=\ln2-h(p)\), with \(h(0)=h(1)=0\). The binomial identity \(\binom nk\ge e^{nh(k/n)}/(n+1)\) holds because \(\mathrm{Bin}(n,k/n)\) is maximized at \(k\) and has \(n+1\) atoms. Thus, writing \(p=n_+/n\) and \(q=m_+/n\),
\[
  \tfrac1n\ln f\le \Lambda(p,q)+\tfrac{\ln(n+1)}n,
\]
where \(\Lambda(p,q)=\min_{y>0}\psi(y)-h(p)\) for the saddle objective
\[
  \psi(y):=\ln a+(p+q)\ln\gamma+(1-q)\ln(1+y)+q\ln(1+ry)-p\ln y .
\]
The same bound with \(\Lambda(q,p)\) follows by indexing the hypergeometric law on the other margin.

On the diagonal, sign flip reduces to \(p\ge1/2\). Set \(t=2p-1=\tanh\theta\) (so \(dp/dt=1/2\) and \(dD/dt=\tfrac12\ln\frac{1+t}{1-t}=\theta\)) and \(S=\sqrt{r+(1-r)t^2}\). The diagonal saddle equation \(r(1-p)y^2+(1-2p)y-p=0\) has positive root \(y=(t+S)/(r(1-t))\). Differentiating \(\Lambda\) and discarding the vanishing \(y\)-derivative gives
\[
  \frac{d}{dt}\Lambda(p,p)
  =\frac12\Bigl(2\ln\gamma+\ln\frac{1+t}{1-t}-\ln\bigl(y(1+y)\bigr)+\ln(1+ry)\Bigr).
\]
The relations \(S^2-t^2=r(1-t^2)\) and \(1+ry=(1+S)/(1-t)\) imply \(1+y=(S+t)(1+S)/(r(1-t)(1+t))\), hence
\[
  \frac{1+ry}{y(1+y)}=\frac{r^2(1-t^2)}{(S+t)^2}.
\]
Since \(r=\gamma^{-2}\), the bracket equals \(2\ln((1+t)/(\gamma(S+t)))\). Substituting \(t=\tanh\theta\) gives
\[
  S=\frac{\sqrt{a^2+b^2\sinh^2\theta}}{b\cosh\theta},\qquad
  \frac{1+t}{\gamma(S+t)}=\frac{a e^{\theta}}{g(\theta)},
\]
where \(g(\theta)=b\sinh\theta+\sqrt{a^2+b^2\sinh^2\theta}\) and \(1+t=e^{\theta}/\cosh\theta\).
Thus \(d\Lambda/dt=\ln a+\theta-\ln g(\theta)\). Further \((\ln g)'(\theta)=b\cosh\theta/(a^2+b^2\sinh^2\theta)^{1/2}\), so \((\ln g)'(0)=b/a\) and
\[
  (\ln g)''(\theta)=b\sinh\theta\cdot(a^2-b^2)(a^2+b^2\sinh^2\theta)^{-3/2}\ge0,
\]
so \(g(\theta)\ge a\exp(b\theta/a)\). Hence \(d\Lambda/dt\le\theta(1-b/a)\). Here \(b/a=1-2c\) and \(dD/dt=\theta\), so \(d\Lambda/dt\le 2c\,dD/dt\). Both sides vanish at \(t=0\), hence \(\Lambda(p,p)\le2c\,D(p)\).

For the mixed derivative, the saddle equation \(\psi'(y)=0\) has
\[
  \partial_q\psi'=(r-1)/((1+y)(1+ry))>0
\]
and, at the critical point, \(\psi'(y)=0\) gives \(p/y^2=\frac{1-q}{y(1+y)}+\frac{qr}{y(1+ry)}\), hence
\[
  \psi''(y)=-\frac{1-q}{(1+y)^2}-\frac{qr^2}{(1+ry)^2}+\frac{p}{y^2}
  =\frac{1-q}{y(1+y)^2}+\frac{qr}{y(1+ry)^2}>0.
\]
Thus \(\partial y/\partial q<0\). The envelope formula \(\partial_p\Lambda=\ln\gamma-\ln((1-p)/p)-\ln y\) therefore has positive mixed partial, so \(\Lambda(p,q)+\Lambda(q,p)\le \Lambda(p,p)+\Lambda(q,q)\). Combining this with the diagonal bound and the two Cauchy orientations yields
\[
  \tfrac1n\ln f\le c\bigl(D(p)+D(q)\bigr)+\tfrac{\ln(n+1)}n.
\]
For interior margins, \(\binom n{n_+}\le e^{nh(p)}\) then gives each summand of \(M_n\) at most \((n+1)^K\). If the first margin is constant, then \(s\) is deterministic: \(s=b_-\in\{m_+,n-m_+\}\), so \(f=(1+\rhoPar^2)^{n-b_-}(1-\rhoPar^2)^{b_-}\) exactly and that row sums to \(\bigl(((1+\rhoPar^2)^K+(1-\rhoPar^2)^K)/4\bigr)^n\). The map \(x\mapsto(1+x)^K+(1-x)^K\) is increasing on \([0,1]\), so the hypothesis \(x\le1/(K-1)\) reduces the base to the case \(x=1/M\), \(M=K-1\). It equals \(1\) at \(M=1\). For \(M\ge2\) the even binomial expansion is \(3+1/M\) plus a tail whose successive ratios are at most \(1/12\); its first term is
\[
  2\binom{M+1}{4}M^{-4}\le\frac1{12}\Bigl(1+\frac1M\Bigr)\le\frac18\qquad(M\ge2),
\]
so the tail is at most \((1/8)/(1-1/12)=3/22<1/2\). Hence the numerator $(1+x)^K+(1-x)^K=3+1/M+\text{tail}<4$, the base $((1+x)^K+(1-x)^K)/4$ is strictly less than $1$, and its $n$-th power is at most $1$. The four boundary rows therefore contribute at most $4$. The interior contributes at most \((n-1)^2(n+1)^K\), and \((n+1)^2-(n-1)^2=4n\), so
\[
  M_n\le(n+1)^{K+2}.
\]
The same bound holds at correlation \(\sqrt\tau\) whenever \((K-1)\tau\le1\) and \(\tau<1\).

Now fix \(\tau\in(\rhoPar^2,\min(1,1/(K-1))]\) with \(\tau<1\), and set \(\theta=\tau/\rhoPar^2>1\) and \(L=\lceil(K+3)\ln(n+1)/\ln\theta\rceil\). For large \(n\), \(L\le n/2\). Markov's inequality on the tilted moment gives
\[
  \sum_{\abs F>L}\rhoPar^{2\abs F}\PH(F\subseteq E(H))\le\theta^{-L}(n+1)^{K+2}\le(n+1)^{-1}.
\]
Every surviving Eulerian set has at most \(L\) edges. For such a set, slot counts \(d_j\) satisfy \(\prod_j n^{d_j}/(n)_{d_j}\le\exp(L^2/(n-L))\).

A vertex-disjoint cycle pack is at most this exponential factor larger than the product of its single-cycle weights, because \(\prod_i(n)_{d_{j,i}}/(n)_{\sum_i d_{j,i}}\le\exp(O(L^2/n))\). Dropping disjointness only increases the exponential formula, so the packs with at most \(L\) edges weigh at most
\[
  \exp(O(L^2/n))\exp\Bigl(\sum_{\ell\le L/2}\lambda_{n,\ell}\Bigr),
\]
where \(\lambda_{n,\ell}\) is the total weight of \(2\ell\)-cycles. \Cref{lem:sharp-cycle-weight} gives \(\lambda_{n,\ell}\leq\mu_\ell\rhoPar^{4\ell}\), and the series of those bounds is \(\ln(1+\Bchi(1,K,\rhoPar))\). Thus the short-pack contribution has limsup at most \(1+\Bchi(1,K,\rhoPar)\).

The complementary short sets are not disjoint cycle packs. By \Cref{lem:trail-decomp}, each decomposes into minimal trails, and either some trail repeats a vertex or two simple trails share a vertex. At most \(2(K-1)^{2\ell}\) colorings are proper, and at most \(2\ell^2 n^{2\ell-1}\) vertex sequences repeat a part (even without dividing by the \(2\ell\) dihedral symmetry), so a non-simple trail of length \(2\ell\) contributes at most
\[
  4\ell^2 n^{-1}((K-1)\rhoPar^2)^{2\ell}\exp(L^2/(n-L)).
\]
Let \(z=(\kap\rhoPar^2)^2<1\) and \(\eta=\exp(L^2/(n-L))\). Summing \(\ell\ge1\) and using \(\sum_{\ell\ge1}\ell^2 z^\ell=z(1+z)/(1-z)^3\) bounds the non-simple trails by \(4\eta n^{-1}z(1+z)/(1-z)^3\). For an ordered pair of simple trails, at most \(2\ell\ell'\) position pairs lie in the same part, and each coloring factor is at most \(2(K-1)^{2\ell}\), so the pair contributes at most \(8\ell\ell' n^{-1}z^{\ell+\ell'}\eta\). Summing the lengths gives at most \(8\eta n^{-1}(z/(1-z)^2)^2\). Every other trail contributes at most \(\sum_{\ell\ge1}2z^\ell=2z/(1-z)\) in total. In both counts \(\eta\) is a single exposure-ratio factor for the whole Eulerian set \(F\) (it depends only on the total degree), pulled out before the trail decomposition and attached to the marked bad trail or pair; marking that trail or pair and summing the rest by the exponential formula multiplies by at most \(\exp(2z/(1-z))\). The two contributions are therefore at most \(4\eta n^{-1}z(1+z)(1-z)^{-3}\exp(2z/(1-z))\) and \(8\eta n^{-1}(z/(1-z)^2)^2\exp(2z/(1-z))\), both of which tend to \(0\).

Therefore \(\limsup_n M_n\le1+\Bchi(1,K,\rhoPar)\). For the matching lower bound, fix the cycle lengths and apply the fixed-type count in \Cref{lem:cycle-packings}, which is valid at \(\alpha=1\). Letting the truncation and the number of cycles tend to infinity gives \(\liminf_n M_n\ge1+\Bchi(1,K,\rhoPar)\).

Convergence implies that \(M_n\) is bounded. Orthogonality, the fixed-type lower bound on the short-cycle projection, and the \(O_L(n^{-1})\) bound on intersecting templates are the same as in \Cref{thm:perfect-three-matchings}; none of them uses \(\alpha\le1/2\). The resulting \(L^2\) approximation and Poisson thinning give \(L_H\xrightarrow{d}W\). Boundedness of \(M_n\) is uniform integrability, which gives the total-variation limit. Finally \(\rhoPar<1\) because \((K-1)\rhoPar^2<1\), so Kolmogorov's two-series theorem yields \(W>0\) almost surely and mutual contiguity.
\end{proof}

For partial matchings the exposure is at most the perfect-matching exposure, so the next theorem transfers the same limit to $\alpha\in(1/2,1)$ below the perfect threshold.

\begin{theorem}[Partial matchings below the perfect threshold]
\label{thm:partial-by-perfect}
Take \(K\ge2\), \(\alpha\in(1/2,1)\), and \(\rhoPar\in[0,1)\) with \((K-1)\rhoPar^2<1\). Let \(\mu_\ell=\alpha^{2\ell}((K-1)^{2\ell}+K-1)/(2\ell)\) and define \(W\) as in \Cref{thm:likelihood-limit}. Then
\[
  \lim_{n\to\infty}\ChiSq(\Pyes\,\|\,\Pno)=\Bchi(\alpha,K,\rhoPar),
\]
and under \(\Pno\) one has \(L_H(Y)\xrightarrow{d}W\) with \(\E W=1\) and \(\Var(W)=\Bchi(\alpha,K,\rhoPar)\). Hence \(\lim_n\TV(\Pyes,\Pno)=\tfrac12\E\abs{W-1}<1\), and the laws are mutually contiguous. Equivalently, the hypothesis is \(\kap\rhoPar^2<\alpha\). This is larger than the region \(e\kap\rhoPar^2<1\) of \Cref{thm:exposure-e}, and it does not improve the \(K=3\) threshold in \Cref{thm:perfect-three-matchings}.
\end{theorem}

\begin{proof}
Let \(m=\lfloor\alpha n\rfloor\) and write \(S(\beta)\) for the second-moment sum at correlation \(\beta\), including the empty set. If a slot contains \(d\) vertex-disjoint edges, then \((m)_d\le(n)_d\), so
\[
  \PH(F\subseteq E(H))\le\prod_j\frac1{(n)_{d_j}}
\]
whenever the probability is positive. The right-hand side is the exposure of the same edge set in \(K\) perfect matchings. Therefore \(S(\rhoPar)\) is at most the perfect-matching sum at the same \(\rhoPar\). The bound \(S\le(n+1)^{K+2}\) in the proof of \Cref{thm:perfect-all-matchings} applies on the closed line \((K-1)\rhoPar^2\le1\), which contains the hypothesis. The same comparison at correlation \(\sqrt\tau\) gives \(S(\sqrt\tau)\le(n+1)^{K+2}\) whenever \(\rhoPar^2<\tau\le1/(K-1)\) and \(\tau<1\).

Fix such a \(\tau\), set \(\theta=\tau/\rhoPar^2>1\), and take \(L=\lceil(K+3)\ln(n+1)/\ln\theta\rceil\). For large \(n\), \(L\le n/2\). The tilted comparison and Markov's inequality bound the sets with more than \(L\) edges by \(\theta^{-L}(n+1)^{K+2}\le(n+1)^{-1}\).

For the remaining sets, \(d\le L\) gives \((m)_d/(n)_d^2\le(\alpha/n)^d\exp(2dL/(n-L))\). A union of slot counts summing to \(2\ell\le L\) therefore has exposure at most \((\alpha/n)^{2\ell}\eta\) with \(\eta=\exp(4L^2/(n-L))\). Let \(z=(\kap\rhoPar^2)^2\). The hypothesis \(\kap\rhoPar^2<\alpha<1\) forces \(z<1\). The trail decomposition and the counts in the proof of \Cref{thm:perfect-all-matchings} then give the same two excess bounds, with this \(z\) and this \(\eta\): at most
\[
  4\eta n^{-1}\frac{z(1+z)}{(1-z)^3}\exp\frac{2z}{1-z}
  \qquad\text{and}\qquad
  8\eta n^{-1}\Bigl(\frac{z}{(1-z)^2}\Bigr)^2\exp\frac{2z}{1-z}.
\]
Both tend to zero. Vertex-disjoint short packs are at most \(\eta\) times the exponential formula for their single-cycle weights. \Cref{lem:sharp-cycle-weight} bounds those weights by \(\sum_{\ell\le L/2}\mu_\ell\rhoPar^{4\ell}\le\ln(1+\Bchi(\alpha,K,\rhoPar))\), so the short-pack limsup is at most \(1+\Bchi(\alpha,K,\rhoPar)\). Combined with the vanishing tail and excess, \(\limsup_n S(\rhoPar)\le1+\Bchi(\alpha,K,\rhoPar)\).

The matching lower bound is the fixed-type count in \Cref{lem:cycle-packings}, which is valid for every \(\alpha\in(0,1]\). Thus \(S(\rhoPar)\) converges to \(1+\Bchi(\alpha,K,\rhoPar)\). Convergence supplies the uniform second-moment bound. The likelihood-ratio, total-variation, and contiguity arguments are then the same as in \Cref{thm:perfect-three-matchings}: short templates do not use \(\alpha\le1/2\), and \((K-1)\rhoPar^2<1\) forces \(\rhoPar<1\).
\end{proof}

The transfer above loses the density factor; the next theorem recovers the sharp threshold $\kap\rhoPar^2<1$ through a hypergeometric sampling inequality.

\begin{theorem}[Sharp subcritical limit for every partial density]
\label{thm:partial-sharp}
Take \(K\ge2\), \(\alpha\in(1/2,1)\), and \(\rhoPar\in[0,1)\) with \(\kap\rhoPar^2<1\). Let \(\mu_\ell=\alpha^{2\ell}((K-1)^{2\ell}+K-1)/(2\ell)\) and define \(W\) as in \Cref{thm:likelihood-limit}. Then
\[
  \lim_{n\to\infty}\ChiSq(\Pyes\,\|\,\Pno)=\Bchi(\alpha,K,\rhoPar),
\]
and under \(\Pno\), \(L_H(Y)\xrightarrow{d}W\) with the same mean, variance, total-variation limit, and mutual contiguity as in \Cref{thm:partial-by-perfect}. The case \((K-1)\rhoPar^2<1\) is that theorem; the boundary \((K-1)\rhoPar^2=1\) has \(\kap\rhoPar^2=\alpha<1\) and is included in the present statement. The new range is \(\alpha\le\kap\rhoPar^2<1\).
\end{theorem}

\begin{proof}
Write \(m=\lfloor\alpha n\rfloor\), \(s=\rhoPar^2\), \(c=s/(1+s)\), \(\beta=\alpha c\), and \(\gamma=\alpha s/(1+\alpha s)\). Let \(h\) be binary entropy in nats and \(D=\ln2-h\). For plus fractions \(p,q\) and a feasible sample fraction \(u\), with \(r=(p-\alpha u)/(1-\alpha)\),
\[
  J_p(u)=h(\alpha)-p\,h(\alpha u/p)-(1-p)\,h\bigl(\alpha(1-u)/(1-p)\bigr)
  =\alpha\,\mathrm{KL}(u\|p)+(1-\alpha)\,\mathrm{KL}(r\|p).
\]
The sampling inequality \(J_p(u)\ge\beta D(u)-\gamma D(p)\) of \Cref{lem:sampling-inequality} is proved as follows. If \(s=0\), then \(\beta=\gamma=0\) and \(J_p(u)\ge0\) is the nonnegativity of the KL divergences in the previous display, so we assume \(s>0\) (this also makes \(m_0=\nu/s\) below finite). At \(p=1/2\), the identity
\[
  J_{1/2}(u)=\alpha D(u)-(1-\alpha)\ln(1-\alpha)
  +\tfrac12\sum_{\varepsilon=\pm1}(1-\alpha-\varepsilon\alpha t)\ln(1-\alpha-\varepsilon\alpha t),
\]
with \(t=2u-1\), and convexity of \(x\ln x\) applied to the two arguments, whose average is \(1-\alpha\), give \(J_{1/2}(u)\ge\alpha D(u)\ge\beta D(u)\). For the general value function \(V(p)=\sup_u(\beta D(u)-J_p(u))\), one has \(J_p''(u)=\alpha\bigl[\tfrac1{u(1-u)}+\tfrac{\alpha}{(1-\alpha)r(1-r)}\bigr]>\tfrac{\beta}{u(1-u)}=\beta D''(u)\) because \(\beta=\alpha s/(1+s)\le\alpha\); hence \(\beta D(u)-J_p(u)\) is strictly concave in \(u\), and the maximizer is unique and smooth. Its envelope derivative is \(\ln((1-s_1)/(1-r_1))\) at \(r_1=\alpha u/p\) and \(s_1=\alpha(1-u)/(1-p)\). The critical-point equation rewrites this derivative as
\[
  V'(p)=\frac{s}{1+s}L-\frac1{1+s}\ln\frac{r_1}{s_1},\qquad L=\ln\frac p{1-p}.
\]
Thus \(V'\le\gamma D'\) for \(p\ge1/2\) once \(\ln(r_1/s_1)\ge\kappa_0 L\) with \(\kappa_0=s(1-\alpha)/(1+\alpha s)\). We first check that the threshold point is feasible. Since \(r_1/s_1=\frac{u}{1-u}x^{-1}\) increases continuously from \(0\) to \(\infty\) on \(u\in(0,1)\), there is a unique \(u^*\) with \(u^*/(1-u^*)=x^{1+\kappa_0}\). It lies inside the hypergeometric feasible domain: \(r_1(u^*)=\alpha u^*/p\) with \(p=x/(1+x)\), and \(s_1(u^*)=\alpha(1-u^*)/(1-p)\le\alpha<1\) because \(u^*/(1-u^*)=x^{1+\kappa_0}\ge x\) gives \(u^*\ge p\), i.e.\ \(1-u^*\le1-p\); moreover a short computation gives \(1-r_1(u^*)>0\iff x^{\kappa_0}\bigl(\alpha-(1-\alpha)x\bigr)<1\), where \(x\ge1\). If \(\alpha\le1/2\), then \(\alpha-(1-\alpha)x\le2\alpha-1\le0\) for every \(x\ge1\), so the left side is at most \(0<1\). If \(\alpha>1/2\), the left side \(\phi(x)=x^{\kappa_0}\bigl(\alpha-(1-\alpha)x\bigr)\) is negative beyond \(x=\alpha/(1-\alpha)\) and decreasing on \([1,\alpha/(1-\alpha)]\), since there \(\phi'/\phi=\kappa_0/x-(1-\alpha)/(\alpha-(1-\alpha)x)<0\) because \(\kappa_0=s(1-\alpha)/(1+\alpha s)\le(1-\alpha)/(2\alpha-1)\) (the latter is \(s(2\alpha-1)\le1+\alpha s\), i.e.\ \(-(1-\alpha)s\le1\)); and \(\phi(1)=2\alpha-1<1\). This also justifies multiplying by \(1-r_1>0\) below. Write \(G(u):=\beta D(u)-J_p(u)\), which was shown to be strictly concave with maximizer \(u_{\max}\). Substituting the threshold ratio \(r_1/s_1=e^{\kappa_0 L}\) into the critical equation reduces the comparison \(G'(u^*)\ge0\) to \(F(x^\gamma)\ge0\), where \(x=e^L\), \(\nu=1/\alpha\), \(m_0=\nu/s\), and, with a dummy variable \(w\) distinct from the sample fraction \(u\),
\[
  F(w)=(\nu-1)(w^{m_0+\nu+1}-1)+w^{m_0+1}-w^\nu+\nu w-\nu w^{m_0+\nu}.
\]
For \(w=e^y\ge1\), \(F(e^y)=\sum_{j\ge3}c_j y^j/j!\) with
\[
  c_j=d_j-\nu^j+\nu,\qquad
  d_j=(\nu-1)(m_0+\nu+1)^j-\nu(m_0+\nu)^j+(m_0+1)^j.
\]
The identities \(d_1=0\), \(d_2=\nu(\nu-1)\), and \(d_j'=j d_{j-1}\) give \(d_j(m_0)\ge d_j(0)\). For \(k\ge3\), the binomial expansion
\[
  (\nu-1)(\nu+1)^{k-1}+1-\nu^k
  =(\nu-1)\sum_{j=1}^{k-2}\Bigl(\binom{k-1}{j}-1\Bigr)\nu^j\ge0
\]
is nonnegative. Multiplying it by \(\nu+1\) gives exactly \(d_k(0)-\nu^k+\nu\ge0\), so \(d_k(0)\ge\nu^k-\nu\). Hence \(c_k=d_k(m_0)-\nu^k+\nu\ge d_k(0)-\nu^k+\nu\ge0\) for every \(k\ge3\), and therefore \(F\ge0\). Since \(G\) is strictly concave, \(G'(u^*)\ge0\) forces \(u_{\max}\ge u^*\); as \(u\mapsto r_1/s_1\) is strictly increasing, \(\ln(r_1(u_{\max})/s_1(u_{\max}))\ge\kappa_0L\), so \(V'(p)\le\gamma D'(p)\) at this \(p\). The resulting derivative bound integrates from \(V(1/2)=0\) to \(V(p)\le\gamma D(p)\). The case \(p<1/2\) is symmetric. This proves \Cref{lem:sampling-inequality}.

On a fixed subset with plus fractions \(u,v\in[0,1]\) (the boundary rows are degenerate hypergeometric laws: at $u=1$ all of $U$ is plus, so $X=m_+$ deterministically, the one-matching factor is $a^{m_+}b^{n-m_+}$, and the Cauchy bound is tight there in the limit $y\to\infty$; the sampling inequality extends to $u=1$ by continuity of both sides, where it reads $J_p(1)=\alpha\ln(1/p)+(1-\alpha)\,\mathrm{KL}\bigl(\tfrac{p-\alpha}{1-\alpha}\,\big\|\,p\bigr)\ge0\ge(\beta-\gamma)\ln2$ since $\beta-\gamma=-\alpha s^2(1-\alpha)/((1+s)(1+\alpha s))<0$; the row $u=0$ is symmetric), the Cauchy bound in the proof of \Cref{thm:perfect-all-matchings} gives one-matching weight at most \((m+1)\exp(mc(D(u)+D(v)))\), with no restriction on \((K-1)s\); the bound is applied with \(\alpha_n:=m/n\le\alpha\) (which is positive for \(n\ge1/\alpha\)) in place of \(\alpha\), since the hypergeometric law is governed exactly by \(\alpha_n\), so no rounding of \(h\) is needed. Averaging over the plus counts \(k_U\sim\mathrm{Hypergeometric}(n,n_+,m)\) and \(k_V\sim\mathrm{Hypergeometric}(n,m_+,m)\), which are independent because \(U_j\) and \(V_j\) are drawn independently (so the two one-sided averages factorize), and applying \(\binom nk\le e^{nh(k/n)}\) together with \(\binom n m\ge e^{nh(m/n)}/(n+1)\) produces at most \(m+1\) hypergeometric terms, each at most \((n+1)\exp(n(\beta_nD-J))\), where \(\beta_n:=\alpha_nc\le\beta\). The sampling inequality, applied at \(\alpha_n\), replaces the exponent by \(n\gamma_nD\le n\gamma D\), where \(\gamma_n:=\alpha_ns/(1+\alpha_ns)\le\gamma\). The two sides are independent, and \(K\gamma\le1\) is exactly \(\kap\rhoPar^2\le1\), so every sign class weighs at most \((n+1)^{O(K)}\). Therefore \(M_n\le(n+1)^{C_K}\).

For the strict inequality \(\kap\rhoPar^2<1\), tilt \(s\) up to a still subcritical value and repeat the length truncation in the proof of \Cref{thm:partial-by-perfect}. The short-pack limit is again \(\exp(\sum\mu_\ell\rhoPar^{4\ell})\), and the excess trails carry the base \((\kap\rhoPar^2)^2<1\). The likelihood-ratio argument is unchanged and uses \(\rhoPar<1\).
\end{proof}

The asymptotic limit is sharp, but the $n$-uniform bounds above half density are not: \Cref{thm:perfect-three-matchings,thm:perfect-all-matchings} give bounds with larger constants, and the elementary exposure bound at scale $e/n$ below covers $e\kap\rhoPar^2<1$.

\begin{theorem}[Exposure at scale $e/n$]
\label{thm:exposure-e}
Take $K\ge2$, $\alpha\in(1/2,1]$, and $\rhoPar\in[0,1]$ with $e\kap\rhoPar^2<1$ in \Cref{def:matching-support}. Define $W$ as in \Cref{thm:likelihood-limit}, using $\mu_\ell=\alpha^{2\ell}((K-1)^{2\ell}+K-1)/(2\ell)$. Then $\ChiSq(\Pyes\,\|\,\Pno)$ is bounded uniformly in $n$,
\[
  \lim_{n\to\infty}\ChiSq(\Pyes\,\|\,\Pno)=\Bchi(\alpha,K,\rhoPar),
\]
and under $\Pno$ one has $L_H(Y)\xrightarrow{d}W$ with $\E W=1$ and $\Var(W)=\Bchi(\alpha,K,\rhoPar)$. Hence $\lim_n\TV(\Pyes,\Pno)=\tfrac12\E\abs{W-1}<1$, and the laws are mutually contiguous. For $K=2$ and $K=3$ the factor $e$ is unnecessary on $\kap\rhoPar^2<1$ at every $\alpha\in(1/2,1]$. For perfect matchings the same removal holds for every $K\ge2$, by \Cref{thm:perfect-all-matchings}. For $\alpha\in(1/2,1)$ it also holds on the larger region $\kap\rhoPar^2<\alpha$, by \Cref{thm:partial-by-perfect}.
\end{theorem}

\begin{proof}
For $1\le d\le n$ and $g(x)=-\log(1-x)$, the sum comparison for an increasing integrand gives
\[
  \sum_{i=1}^{d-1}g(i/n)\le\int_1^d g(x/n)\,dx\le n\int_0^{d/n}g(x)\,dx.
\]
The second integral equals $(n-d)\log(1-d/n)+d\le d$, so $n^d/(n)_d\le e^d$ and $1/(n)_d\le(e/n)^d$. Combined with $(m)_d/(n)_d\le\alpha^d$,
\[
  \PH(F\subseteq E(H))\le\Bigl(\frac{\alpha e}{n}\Bigr)^{\abs F}
\]
whenever the same-slot edges of $F$ are vertex-disjoint, and the probability is zero otherwise. \Cref{lem:trail-decomp} therefore yields the same expansion as in \Cref{thm:subcritical}, with $\alpha\rhoPar^2$ replaced by $\alpha e\rhoPar^2$. The resulting exponent is finite precisely because $e\kap\rhoPar^2<1$, and $\ChiSq$ is at most the corresponding finite constant for every $n$.

That constant is larger than $\Bchi$. To identify the limit, fix $L$ and split Eulerian sets into those with at most $L$ edges and those with more. A slot-colored template with at most $L$ edges and $v-e\le-1$ has expectation $O_L(n^{-1})$. Every component of cycle rank one is a cycle, so the surviving templates are disjoint cycle packs. \Cref{lem:cycle-packings} gives their expectations for every $\alpha\in(0,1]$, and the sum of types with at most $L$ edges tends to a partial exponential $E_L\uparrow 1+\Bchi(\alpha,K,\rhoPar)$. For the complementary tail, fix $\theta>1$ with $e\kap\rhoPar^2\theta<1$ and apply the same trail expansion to the weights $(\theta\alpha e\rhoPar^2/n)^{\abs F}$. Markov's inequality in the edge count bounds the tail by $\theta^{-L}$ times a finite constant, uniformly in $n$. Letting $n\to\infty$ and then $L\to\infty$ gives the sharp second-moment limit.

The likelihood-ratio statement follows as in \Cref{thm:perfect-three-matchings}. Fixed-length cycle moments and the intersecting-template bound $O_L(n^{-1})$ do not use $\alpha\le1/2$. The uniform second-moment bound gives uniform integrability. The hypothesis forces $\rhoPar<1$: otherwise $\alpha>1/2$ would imply $\kap\,e\ge e/2>1$. Kolmogorov's two-series theorem therefore yields $W>0$ almost surely and mutual contiguity.
\end{proof}

\paragraph{Proof of \Cref{thm:sharp-subcritical} (assembly).}
(a)~The parameter space is covered by five modules. For $\alpha\le1/2$, \Cref{thm:subcritical} gives the $n$-uniform bound and \Cref{thm:subcritical-limit,thm:likelihood-limit} give the $\ChiSq$ and likelihood-ratio limits. For $\alpha=1$, \Cref{thm:perfect-all-matchings} gives all three. For $1/2<\alpha<1$ and $K\ge3$, \Cref{thm:partial-sharp} covers the whole range $\kap\rhoPar^2<1$, building on \Cref{thm:partial-by-perfect} for the subrange $(K-1)\rhoPar^2<1$; for $K=2$ at every density, \Cref{thm:perfect-two-matchings} gives the exact identity. Above half density with $K=3$, \Cref{thm:perfect-three-matchings} supplies the uniform bound used in (c). In every module the matching lower bound $\ChiSq\ge\Bchi-o(1)$ and the limit $L_H\xrightarrow{d}W$ come from the fixed-type cycle count of \Cref{lem:cycle-packings} and the $L^2$ short-cycle approximation of \Cref{thm:likelihood-limit}(d). \Cref{thm:perfect-all-matchings,thm:partial-by-perfect,thm:partial-sharp,thm:perfect-three-matchings} assume $\rhoPar<1$; this is no restriction, because $\alpha>1/2$ and $K\ge3$ give $\kap>1$, so $\kap\rhoPar^2<1$ already forces $\rhoPar<1$, whereas $\rhoPar=1$ can only occur when $\alpha\le1/2$, or when $K=2$ and $\alpha<1$, where \Cref{thm:subcritical,thm:subcritical-limit,thm:likelihood-limit,thm:perfect-two-matchings} are stated for $\rhoPar\in[0,1]$.
(b)~For $\rhoPar<1$, the identity $\TV=\tfrac12\E_{\NO}\abs{L_H-1}$, uniform integrability from the uniform second-moment bounds, and $W>0$ almost surely give the TV limit and mutual contiguity. At $\rhoPar=1$, \Cref{thm:likelihood-limit}(c) and \Cref{thm:perfect-two-matchings} give the one-sided contiguity, the formula for $\Pr(W=0)$, and the negative-cycle test.
(c)~The $n$-uniform bounds are those of \Cref{thm:subcritical} for $\alpha\le1/2$ and of \Cref{thm:perfect-two-matchings} for $K=2$; above half density, \Cref{thm:perfect-three-matchings} ($K=3$) and \Cref{thm:exposure-e} ($e\kap\rhoPar^2<1$) give finite $n$-uniform bounds with constants larger than $\Bchi$.

This completes the subcritical theory. We now turn to the supercritical regime, where signed cycles become detectable.

\subsection{Supercritical regime}
\label{app:supercritical-proofs}

The same cycle packs control the supercritical regime, and the next proof computes their expected counts with explicit constants.

\CycleCount*

\begin{proof}[Proof of \Cref{prop:cycle-count}]
An oriented rooted description consists of $\ell$ distinct vertices in each part and a slot word $\mathbf c$, forming $e_{2a}=(u_a,v_a,c_{2a})$ and $e_{2a+1}=(u_{a+1\bmod\ell},v_a,c_{2a+1})$. Vertex-simplicity implies that two edges share an endpoint exactly when they are cyclically consecutive, including $\ell=1$, where the parallel edges share both endpoints. Thus same-slot edges are pairwise vertex-disjoint exactly when $\mathbf c\in\Col_{2\ell}(K)$. \Cref{lem:matching-exposure}(a) gives the displayed exposure whenever every $d_j\le m$; otherwise it is zero. The restricted sum ensures that every denominator is nonzero. There are $\ffact n\ell^2$ ordered vertex choices and exactly $2\ell$ descriptions per cycle ($\ell$ roots in $U$ and two directions, also at $\ell=1$), proving~(a).

For~(b), every proper coloring has $d_j\le\ell\le m$ once $n\ge\ell/\alpha$. For $\alpha\le1/2$, \Cref{lem:matching-exposure}(b) gives the one-sided bound directly; at every $\alpha$ it follows from \Cref{lem:sharp-cycle-weight}. For the two-sided bound, uniform in $\ell$ at every $\alpha$, expand $\ffact md/\ffact nd^2=(m/n^2)^d\exp(O_\alpha(d^2/n))$ and $\ffact n\ell^2/n^{2\ell}=\exp(O(\ell^2/n))$ with $d\le2\ell$, and multiply over the slot multiplicities $d_j$ with $\sum_jd_j=2\ell$; tracking $\ell$ exactly as in the paragraph ``Explicit dependence on the cycle length'' of \Cref{app:cycle-packings} gives relative error at most $A\ell^2/n$ for all proper colorings at once. Summing over all proper colorings proves the expansion.
\end{proof}

With the first moment in hand, the next proof controls the variance of the signed cycle statistic under both laws.

\SignedCycleMoments*

\begin{proof}[Proof of \Cref{lem:signed-cycle-moments}]
Condition on $H$ and write $\chi_C:=\prod_{e\in C}Y_e$. Null orthonormality gives the first two identities. For any Eulerian $F$,
\[
  \E_{\YES}\!\left[\prod_{e\in F}Y_e\,\middle|\,H\right]
  =\rhoPar^{\abs F}\E_\sigma\!\left[\prod_w\sigma_w^{\degF(w)}\right]=\rhoPar^{\abs F},
\]
which proves the planted mean.

For~(b), $\chi_C\chi_D=\prod_{e\in C\triangle D}Y_e$. Since $\deg_{C\triangle D}(w)=\deg_C(w)+\deg_D(w)-2\deg_{C\cap D}(w)$ is even, $C\triangle D$ is Eulerian and
\[
  \Cov_{\YES}(\chi_C,\chi_D\mid H)=\rhoPar^{4\ell-2\abs{C\cap D}}-\rhoPar^{4\ell}\in[0,1],
\]
which vanishes for edge-disjoint cycles and equals $1-\rhoPar^{4\ell}$ for $C=D$.

If distinct $C,D$ share a vertex, $G:=C\cup D$ is connected and contains two distinct simple cycles. A connected multigraph of cycle rank at most $1$ is a spanning tree plus at most one edge occurrence and contains at most one simple cycle, so $\crank(G)\ge2$ and $\abs{V(G)}-\abs{E(G)}\le-1$. \Cref{app:cycle-packings} shows that expected vertex-intersecting pairs contribute $O(n^{-1})$, while vertex-disjoint pairs have expectation $\mu_\ell^2+O(n^{-1})$. Consequently,
\[
  \E_H[\Var_{\YES}(T_\ell\mid H)]=(1-\rhoPar^{4\ell})\mu_\ell+O(n^{-1}),
  \qquad \Var_H(\abs{\Cyc_\ell(H)})=\mu_\ell+O(n^{-1}).
\]
These are the fixed-$\ell$ statements. For~(b) uniformly in $1\le\ell\le\min(m/4,\lfloor\sqrt n\rfloor)$, the paragraph ``Explicit dependence on the cycle length'' of \Cref{app:cycle-packings} replaces each $O(n^{-1})$ above by $(C\ell)^{C\ell}\mu_\ell/n$ or $A\ell^2\mu_\ell^2/n$ after enlarging the constants. The law of total variance applied to $\E_{\YES}[T_\ell\mid H]=\rhoPar^{2\ell}\abs{\Cyc_\ell(H)}$ gives~(b).
\end{proof}

The two-moment comparison is now a direct application of Chebyshev's inequality at the midpoint threshold.

\CentralizedPositive*

\begin{proof}[Proof of \Cref{thm:centralized-positive}]
By \Cref{prop:cycle-count}(b),
\[
  \rhoPar^{4\ell}\mu_\ell=\frac{(\kap\rhoPar^2)^{2\ell}}{2\ell}\bigl(1+(K-1)^{1-2\ell}\bigr)\to\infty
\]
as $\ell\to\infty$. Choose $\ell$ with $16/(\rhoPar^{4\ell}\mu_\ell)\le\eta$. By the moment asymptotics, choose $n_0$ so that for $n\ge n_0$, $\E_{\YES}[T_\ell]-\theta_\ell\ge3\theta_\ell/4$ and both variances are at most $9\mu_\ell/8$. Chebyshev's inequality gives
\[
  \Pno(T_\ell\ge\theta_\ell)+\Pyes(T_\ell<\theta_\ell)
  \le\frac{9/8}{1/4}\frac1{\rhoPar^{4\ell}\mu_\ell}
  +\frac{9/8}{9/64}\frac1{\rhoPar^{4\ell}\mu_\ell}
  =\frac{12.5}{\rhoPar^{4\ell}\mu_\ell}<\eta.
\]
The event $\{T_\ell\ge\theta_\ell\}$ certifies the stated total-variation bound.
\end{proof}

The supercritical tests are in place. On the critical line the second moment requires a separate and finer analysis.

\subsection{The critical line}
\label{app:critical-proofs}

The subcritical theory is complete. On the critical line the same cycle statistics diverge, which the next proof turns into strong detection.

\CriticalDetection*

\begin{proof}[Proof of \Cref{thm:critical-detection}]
The identity $\mu_\ell\rhoPar^{4\ell}=\bigl(1+(K-1)(\alpha\rhoPar^2)^{2\ell}\bigr)/(2\ell)$ and $\alpha\rhoPar^2=1/(K-1)$ give
\[
  \mu_\ell\rhoPar^{4\ell}\ge\frac1{2\ell}.
\]
Thus $\sum_{\ell=1}^L\mu_\ell\rhoPar^{4\ell}\ge\tfrac12\log L$. For each fixed $L$, the fixed-type calculation in \Cref{lem:cycle-packings} does not use $\kap\rhoPar^2<1$, so the short-cycle projection $\widetilde L_H^{(L)}$ satisfies
\[
  \lim_{n\to\infty}\E_{\NO}\bigl[(\widetilde L_H^{(L)})^2\bigr]
  =\exp\Bigl(\sum_{\ell\le L}\mu_\ell\rhoPar^{4\ell}\Bigr).
\]
Orthogonality under $\Pno(\cdot\mid H)$ gives an exact comparison: by \Cref{lem:exact-expansion}(a), conditionally on $H$, $L_H=\sum_{F\subseteq E(H)}\rhoPar^{|F|}\chi_F$ and $\widetilde L_H^{(L)}=\sum_{F\in\mathcal D_L(H)}\rhoPar^{|F|}\chi_F$, where $\mathcal D_L(H)$ is the set of Eulerian $F\subseteq E(H)$ whose connected components are simple cycles of length at most $2L$. Averaging the conditional orthogonality over $H$,
\[
  \E_{\NO}[L_H^2]
  =\E_H\Bigl[\sum_{\substack{F\subseteq E(H)\\F\text{ Eulerian}}}\rhoPar^{2|F|}\Bigr]
  \ge\E_H\Bigl[\sum_{F\in\mathcal D_L(H)}\rhoPar^{2|F|}\Bigr]
  =\E_{\NO}\bigl[(\widetilde L_H^{(L)})^2\bigr].
\]
Letting $n\to\infty$ and then $L\to\infty$ yields $\ChiSq\to\infty$.

Let $E_L(H):=\bigcup_{\ell\le L}\bigcup_{C\in\Cyc_\ell(H)}C$ and let $\widehat L_H^{(L)}$ be the true likelihood ratio of $\Pyes$ and $\Pno$ restricted to $\mathcal F_{n,L}:=\sigma\bigl(H,\ind[\mathcal G_{n,L}],\{Y_e\ind[\mathcal G_{n,L}]:e\in E_L(H)\}\bigr)$; since $\mathcal D_L(H)$ is determined by $H$ and every $\chi_F\ind[\mathcal G_{n,L}]$ is $\mathcal F_{n,L}$-measurable, this contains the sigma-field generated by $\ind[\mathcal G_{n,L}]$ and those variables. On $\mathcal G_{n,L}$, the edge set $E_L(H)$ is a disjoint union of whole short cycles, so its Eulerian subsets are exactly the unions of those cycles, and \Cref{lem:exact-expansion}(c) with $E'=E_L(H)$ gives the density ratio $\widetilde L_H^{(L)}$; off $\mathcal G_{n,L}$ the variables vanish identically and the ratio is $1$. Hence $\widehat L_H^{(L)}=\widetilde L_H^{(L)}\ind[\mathcal G_{n,L}]+\ind[\mathcal G_{n,L}^c]$ exactly. Since $\Pno(\mathcal G_{n,L}^c)=O_L(n^{-1})$, the factor $1-\widetilde L_H^{(L)}$ has bounded second moment and $\ind[\mathcal G_{n,L}^c]$ has $L^2$-norm $O_L(n^{-1/2})$; applying Cauchy--Schwarz to $\widehat L_H^{(L)}-\widetilde L_H^{(L)}=(1-\widetilde L_H^{(L)})\ind[\mathcal G_{n,L}^c]$ gives $\E_{\NO}|\widehat L_H^{(L)}-\widetilde L_H^{(L)}|=O_L(n^{-1/2})$. Data processing therefore yields
\[
  \TV(\Pyes,\Pno)\ge\tfrac12\E_{\NO}\bigl|\widetilde L_H^{(L)}-1\bigr|-o_L(1).
\]
For fixed $L$ the projection converges in law to $W_L=\prod_{\ell\le L}(1+\rhoPar^{2\ell})^{Z_\ell^+}(1-\rhoPar^{2\ell})^{Z_\ell^-}$ and is uniformly integrable because its second moment converges to the finite constant $\E W_L^2$. Hence
\[
  \liminf_{n\to\infty}\TV(\Pyes,\Pno)\ge1-\E[\min(W_L,1)].
\]
It remains to let $L\to\infty$. If $\rhoPar=1$, then $\kap=1$ and $W_L=0$ unless every $Z_\ell^-$, $\ell\le L$, vanishes. That probability is $\exp(-\tfrac12\sum_{\ell\le L}\mu_\ell)\to0$ because $\sum\mu_\ell=\infty$. If $\rhoPar<1$, set $\xi_\ell=Z_\ell^+\ln(1+\rhoPar^{2\ell})+Z_\ell^-\ln(1-\rhoPar^{2\ell})$ and $S_L=\sum_{\ell\le L}\xi_\ell$. Then $\E\xi_\ell=\tfrac12\mu_\ell\ln(1-\rhoPar^{4\ell})\le-\tfrac12\mu_\ell\rhoPar^{4\ell}\le-1/(4\ell)$, so $\E S_L\le-\tfrac14\log L$. The variance of $\xi_\ell$ is $O_{\alpha,K,\rhoPar}(\mu_\ell\rhoPar^{4\ell})$, hence $\Var(S_L)=O(\log L)$. Chebyshev's inequality gives $S_L\to-\infty$ in probability, so $W_L=\exp(S_L)\to0$ in probability. In both cases $\E[\min(W_L,1)]\to0$. Therefore $\TV\to1$.
\end{proof}

Strong detection leaves the scale of the second moment open; the next proof locates the truncated likelihood ratio on its log scale.

\CriticalScale*

\begin{proof}[Proof of \Cref{thm:critical-scale}]
The hypothesis forces $\kap>1$ and $\alpha\rhoPar^2=1/(K-1)<1$. Hence
\[
  \mu_\ell\rhoPar^{4\ell}=\frac{1+(K-1)^{1-2\ell}}{2\ell}=\frac1{2\ell}+O(\theta^\ell)
\]
for some $\theta=\theta(K)<1$. Let $a_\ell=\rhoPar^{2\ell}$ and let $\xi_\ell$ be the Poisson summand $Z_\ell^+\ln(1+a_\ell)+Z_\ell^-\ln(1-a_\ell)$. Then $\E\xi_\ell=\tfrac12\mu_\ell\ln(1-a_\ell^2)=-\mu_\ell\rhoPar^{4\ell}/2+O(\mu_\ell\rhoPar^{8\ell})$, so
\[
  \sum_{\ell\le L}\E\xi_\ell=-\tfrac14\log L+C_{\alpha,K,\rhoPar}+o(1).
\]
Likewise $\Var(\xi_\ell)=\mu_\ell\rhoPar^{4\ell}+O(\mu_\ell\rhoPar^{8\ell})$, and $\sum_{\ell\le L}\Var(\xi_\ell)=\tfrac12\log L+C'+o(1)$. The summands are independent. We verify Lyapunov's fourth-moment condition directly. Put $C_\rho:=-\ln(1-\rhoPar^2)/\rhoPar^2$, so that $\abs{\ln(1\pm a_\ell)}\le C_\rho a_\ell$. For a Poisson variable $Z$ of mean $\lambda$, $\E(Z-\lambda)^4=\lambda+3\lambda^2$; here $Z_\ell^\pm$ has mean $\mu_\ell/2$, so for a constant $C'_\rho$,
\[
  \E(\xi_\ell-\E\xi_\ell)^4\le C'_\rho a_\ell^4(\mu_\ell+\mu_\ell^2).
\]
On the critical line $\mu_\ell a_\ell^2=\lambda_\ell\le1/\ell$, hence
\[
  \sum_{\ell\ge1}\mu_\ell a_\ell^4\le\sum_{\ell\ge1}\frac{\rhoPar^{4\ell}}{\ell}<\infty,\qquad
  \sum_{\ell\ge1}\mu_\ell^2a_\ell^4\le\sum_{\ell\ge1}\frac1{\ell^2}<\infty.
\]
Thus $\sum_{\ell\le L}\E(\xi_\ell-\E\xi_\ell)^4=O_\rho(1)$ while $(\sum_{\ell\le L}\Var\xi_\ell)^2=\Theta((\log L)^2)\to\infty$, so Lyapunov's condition holds and the normalized Poisson sum converges to $\mathcal N(0,1)$.

For the finite graph, condition on $H$. On the event that all cycles of length at most $2L_n$ are pairwise vertex-disjoint, the projection is exactly $\exp(S_n)$ with
\[
  S_n=\sum_{\ell\le L_n}\sum_{C\in\Cyc_\ell(H)}\eta_C,
\]
where the $\eta_C$ are independent, equal to $\ln(1\pm a_\ell)$ with equal probability, conditionally on $H$. Writing $X_\ell:=|\Cyc_\ell(H)|$, the conditional mean is $\sum_{\ell\le L_n}X_\ell\cdot\tfrac12\ln(1-a_\ell^2)$. By \Cref{app:cycle-packings}, an ordered pair of cycles of lengths $2\ell,2\ell'$ with $\ell,\ell'\le L_n$ has expected contribution at most $(C(\ell+\ell'))^{C(\ell+\ell')}/n$, where the exponential slot-coloring and density factors $(\alpha K)^{O(\ell+\ell')}$ are absorbed into $C$; this is legitimate because $(CL_n)^{CL_n}=n^{o(1)}$ for $L_n=\lfloor\log n/(\log\log n)^2\rfloor$. Summing over $\ell,\ell'\le L_n$ gives $n^{-1+o(1)}\to0$, so this event holds with probability $1-o(1)$. For these lengths, $\ell^2\mu_\ell+(C\ell)^{C\ell}\le n$, and the second-moment display in \Cref{app:cycle-packings} gives $\Var(X_\ell)\le2\mu_\ell$ for $\ell\le L_n$ and large $n$. Therefore
\[
  \sum_{\ell\le L_n}\sqrt{\Var(X_\ell)}\,|\ln(1-a_\ell^2)|
  \le\sum_{\ell\ge1}O(\kappa^{-\ell}\ell^{-1/2})<\infty.
\]
The conditional mean and conditional variance consequently differ from the Poisson mean and variance by $O_p(1)=o_p(\sqrt{\log L_n})$.

We now compare conditional characteristic functions. Put
\[
  \delta_\ell:=\tfrac12\log(1-a_\ell^2),\qquad c_\ell:=\tfrac12\log\frac{1+a_\ell}{1-a_\ell},
\]
so that $\log(1+a_\ell\eta)=\delta_\ell+c_\ell\eta$ for $\eta\in\{\pm1\}$. Conditional on $H$ and on $\mathcal G_{n,L_n}$, the characters of the vertex-disjoint short cycles are independent uniform signs, and
\[
  S_n=\sum_{\ell\le L_n}\Bigl(X_\ell\delta_\ell+c_\ell\sum_{i=1}^{X_\ell}\eta_{\ell,i}\Bigr),\qquad
  \Phi_n(t):=\E[e^{itS_n}\mid H]=\prod_{\ell\le L_n}\bigl(e^{it\delta_\ell}\cos(tc_\ell)\bigr)^{X_\ell},
\]
Since $\mathcal G_{n,L_n}$ is $H$-measurable, $S_n=0$ on its complement, so $\Phi_n(t)=1$ there automatically.
Let $\psi_\ell(t):=e^{it\delta_\ell}\cos(tc_\ell)-1$, $w_n(t):=\sum_{\ell\le L_n}\mu_\ell\psi_\ell(t)$, and $\Phi_P(t):=e^{w_n(t)}$, the characteristic function of the Poisson model in which $X_\ell\sim\mathrm{Pois}(\mu_\ell)$ and the signs are independent, by the Poisson identity $\E[z^{X_\ell}]=\exp(\mu_\ell(z-1))$. For $|t|\le(4C_\rho)^{-1}$, the bounds $|\delta_\ell|\le C_\rho a_\ell^2$ and $c_\ell\le C_\rho a_\ell$ give $|\psi_\ell(t)|\le\tfrac12$ and $\cos(tc_\ell)>0$ for every $\ell\le L_n$; hence the principal logarithm satisfies $|\log(1+\psi_\ell(t))|\le2|\psi_\ell(t)|$, and on $\mathcal G_{n,L_n}$, expanding $\log\Phi_n(t)=\sum_{\ell\le L_n}X_\ell\log(1+\psi_\ell(t))$ and subtracting $w_n(t)$ gives the identity
\[
  \log\Phi_n(t)-w_n(t)
  =\sum_{\ell\le L_n}(X_\ell-\mu_\ell)\log\bigl(1+\psi_\ell(t)\bigr)
  +\sum_{\ell\le L_n}\mu_\ell\bigl(\log(1+\psi_\ell(t))-\psi_\ell(t)\bigr).
\]
The second sum is deterministic. Since $|\psi_\ell(t)|\le\tfrac12$ and, using $|t|\le(4C_\rho)^{-1}$ so that $t^2=O_\rho(|t|)$, $|\psi_\ell(t)|\le2C_\rho|t|a_\ell^2$ (the factor $9/8$ from $t^2\le|t|/(4C_\rho)$ is absorbed), the inequality $|\log(1+z)-z|\le|z|^2$ for $|z|\le\tfrac12$ bounds it by
\[
  4C_\rho^2t^2\sum_{\ell\le L_n}\mu_\ell a_\ell^4
  =4C_\rho^2t^2\sum_{\ell\le L_n}\frac{\rhoPar^{4\ell}\bigl(1+(K-1)^{1-2\ell}\bigr)}{2\ell}=O(t^2),
\]
the series being summable because $\rhoPar<1$. For the first sum, the triangle inequality, $\E|X_\ell-\mu_\ell|\le\sqrt{\Var(X_\ell)}+|\E X_\ell-\mu_\ell|$, $\Var(X_\ell)\le2\mu_\ell$ from \Cref{app:cycle-packings}, and $|\E X_\ell-\mu_\ell|\le A\ell^2\mu_\ell/n$ from \Cref{prop:cycle-count}(b) give, without any independence between different cycle counts,
\[
  \E\bigl[\bigl|\log\Phi_n(t)-w_n(t)\bigr|\ind[\mathcal G_{n,L_n}]\bigr]
  \le8C_\rho|t|\sum_{\ell\le L_n}a_\ell^2\Bigl(\sqrt{2\mu_\ell}+\frac{A\ell^2\mu_\ell}{n}\Bigr)+O(t^2)=O(|t|)+O(t^2),
\]
because on the critical line $\mu_\ell a_\ell^2=(1+(K-1)^{1-2\ell})/(2\ell)$, so $\sqrt{\mu_\ell}\,a_\ell^2=\rhoPar^{2\ell}\sqrt{(1+(K-1)^{1-2\ell})/(2\ell)}$ is summable and $\sum_{\ell\le L_n}\ell^2\mu_\ell a_\ell^2/n=O(L_n^2/n)=o(1)$. On $\mathcal G_{n,L_n}$ both $\log\Phi_n$ and $w_n$ have nonpositive real part, so integrating $e^z$ along the segment between them gives $|\Phi_n(t)-\Phi_P(t)|\le|\log\Phi_n(t)-w_n(t)|$. Adding $2\Pr(\mathcal G_{n,L_n}^c)=o(1)$ yields $\E|\Phi_n(t)-\Phi_P(t)|=O(|t|)+o(1)$, which is $o(1)$ at $t=s/\sqrt{V_n}$ with $V_n=\tfrac12\log L_n$.
It remains to track the centering. The Poisson sum $S_P:=\sum_{\ell\le L_n}\xi_\ell$ has mean $m_P=\sum_{\ell\le L_n}\E\xi_\ell=-\tfrac14\log L_n+O(1)$ and variance $V_n+O(1)$, and the Lyapunov argument above gives $(S_P-m_P)/\sqrt{V_n}\Rightarrow\mathcal N(0,1)$. Since $|m_P+\tfrac14\log L_n|=O(1)=o(\sqrt{V_n})$, at $t=s/\sqrt{V_n}$ the unimodular factor satisfies $e^{-itm_P}\Phi_P(t)\to e^{-s^2/2}$, and L\'evy's continuity theorem transfers the Gaussian limit to $(S_n+\tfrac14\log L_n)/\sqrt{V_n}$.
\end{proof}

The Gaussian limit concerns a truncation; the next proof determines the polynomial rate of the untruncated second moment at low density.

\CriticalBracket*

\begin{proof}[Proof of \Cref{cor:critical-bracket}]
Write $\lambda_\ell=\bigl(1+(K-1)^{1-2\ell}\bigr)/(2\ell)$ and $R_\ell=(K-1)^{2\ell}+K-1$, so $\mu_\ell\rhoPar^{4\ell}=\lambda_\ell$ on the critical line. For a geometric $2\ell$-cycle, \Cref{lem:matching-exposure}(b) gives exposure at most $(\alpha/n)^{2\ell}$. There are $(n)_\ell^2/(2\ell)$ such cycles and $R_\ell$ proper colorings, hence their total weight is at most
\[
  \frac{(n)_\ell^2}{n^{2\ell}}\lambda_\ell\le e^{-\ell(\ell-1)/n}\lambda_\ell,
\]
where $(n)_\ell/n^\ell\le\exp(-\ell(\ell-1)/(2n))$. The secondary series $\sum_{\ell\ge1}(K-1)^{1-2\ell}/(2\ell)$ converges. Split the leading harmonic sum at $\lfloor\sqrt n\rfloor$: it contributes at most $\tfrac12\log n^{1/2}+1=\tfrac14\log n+1$. For $\ell>\sqrt n$ and $n\ge4$, $\ell(\ell-1)/n\ge\ell^2/(2n)$. Since $x\mapsto e^{-x^2/(2n)}/(2x)$ decreases,
\[
  \sum_{\ell>\sqrt n}\frac{e^{-\ell^2/(2n)}}{2\ell}
  \le\int_{\sqrt n}^\infty\frac{e^{-x^2/(2n)}}{2x}\,dx+\frac1{2\sqrt n}.
\]
The substitution $u=x^2/(2n)$ turns the integral into $\tfrac14\int_{1/2}^\infty e^{-u}/u\,du\le\tfrac12 e^{-1/2}\le1$. Thus every simple-cycle weight sums to at most $\tfrac14\log n+C_K'$.

Within one matching of size $m\le n/2$, take disjoint edge sets of sizes $a,b$ with $a+b\le m$. Then
\[
  \frac{(m)_{a+b}}{(n)_{a+b}^2}
  =\frac{(m)_a}{(n)_a^2}\frac{(m)_b}{(n)_b^2}
  \cdot\frac{(m-a)_b}{(m)_b}\cdot\frac{(n)_b^2}{(n-a)_b^2}.
\]
The identity $(n)_b/(n-a)_b=(n)_a/(n-b)_a$, together with $(m-a)_b/(m)_b=(m-b)_a/(m)_a=\prod_{i<a}(m-b-i)/(m-i)$, rewrites the last two factors as $(m-a)_b/(m)_b$ divided by $[(n-b)_a/(n)_a]^2$. For each $i<a$, the corresponding factors $(x-b)/x$ and $(y-b)/y$, with $x=m-i$ and $y=n-i$, satisfy $(y-x)^2\ge x(x-b)$ because $y-x=n-m\ge m-i=x$. Since $x(y-b)^2-(x-b)y^2=b\bigl[(y-x)^2-x(x-b)\bigr]\ge0$, we get $\frac{(x-b)/x}{((y-b)/y)^2}\le1$ for every $i<a$, and hence the union is at most the product. If $a+b>m$ the union has exposure zero. Induction on the cycles, applied separately in each slot, yields $P(F\subseteq E(H))\le\prod_{C\subseteq F}P(C\subseteq E(H))$ for every vertex-disjoint cycle pack $F$. The same slot calculation does not use simplicity of the two sets. Thus for any matching-consistent edge sets $A,B$ whose union is matching-consistent, $\PH(A\cup B\subseteq E(H))\le\PH(A\subseteq E(H))\PH(B\subseteq E(H))$, and the union has probability zero otherwise. Every nonempty Eulerian set $F$ decomposes into edge-disjoint simple cycles: while $F$ is nonempty, even degrees provide a simple cycle, and deleting it preserves even degrees. Induction therefore gives $\rhoPar^{2\abs F}\PH(F\subseteq E(H))\le\prod_i\rhoPar^{2\abs{C_i}}\PH(C_i\subseteq E(H))$. Choose one such decomposition for each Eulerian $F$. Distinct sets $F$ have distinct unions, so this choice is injective. Hence, writing $w(C)=\rhoPar^{2\abs C}\PH(C\subseteq E(H))$,
\[
  \sum_F w(F)
  \le\prod_C\bigl(1+w(C)\bigr)
  \le\exp\Bigl(\sum_C w(C)\Bigr).
\]
The empty set supplies the summand $1$. This yields
\[
  1+\ChiSq(\Pyes\,\|\,\Pno)
  \le\exp\Bigl(\sum_C\rhoPar^{2\abs C}\PH(C\subseteq E(H))\Bigr)
  \le C n^{1/4}.
\]
For $K=3$ the same conclusion is structural: even degree at most $3$ forces degree at most $2$, so every Eulerian set is already a vertex-disjoint cycle pack. With $\alpha\le1/2$ and $\rhoPar<1$ one has $\kap\rhoPar^2\le\rhoPar^2<1$, so the only such point is $\alpha=1/2$, $\rhoPar=1$.

For the lower bound set $L=M=\lfloor\sqrt n\rfloor$. Consider types $\mathbf r$ supported on lengths $\ell\le L$ with $N=\sum_{\ell\le L}\ell r_\ell\le M$. For large $n$, $M\le\alpha n/4$. Ordering $N$ vertices in each part and grouping them into rooted oriented cycles, as in \Cref{lem:cycle-packings}, produces exactly
\[
  (n)_N^2\prod_\ell\frac{R_\ell^{r_\ell}}{r_\ell!(2\ell)^{r_\ell}}
\]
colored packs of type $\mathbf r$. Every slot total satisfies $D_j\le N\le m/2$, and $\sum_j D_j^2\le2N^2$. For $t\le1/2$, $-\log(1-t)\le2t$, so $(m)_D/m^D\ge e^{-D^2/m}$. For large $n$, $m\ge\alpha n/2$ and $(n)_N/n^N\ge e^{-N^2/n}$. The vertex factor therefore contributes at least $e^{-2N^2/n}$, and every coloring has exposure at least $(\alpha/n)^{2N}\exp(-4N^2/(\alpha n)-4N/(\alpha n))$. Once $M\ge4/\alpha$, the linear term $4N/(\alpha n)$ is at most $M^2/n\le1$. Multiplying by $\rhoPar^{4N}$ produces total weight at least $e^{-C_\alpha}\prod_\ell\lambda_\ell^{r_\ell}/r_\ell!$, where $C_\alpha=3+4/\alpha$, because $N^2/n\le1$. The total length $S=\sum_{\ell\le L}\ell Z_\ell$ of independent Poisson random variables with means $\lambda_\ell$ has expectation at most $L/2+O(1)$. Since $M=L$, $\Pr(S>M)\le2/3$ for large $n$. Also $\sum_{\ell\le L}\lambda_\ell\ge\tfrac12\log L-O(1)=\tfrac14\log n-O(1)$. The retained packs therefore weigh at least $c\,n^{1/4}$.
\end{proof}

This closes the centralized phase diagram. The final group of proofs concerns the local-access models of \Cref{sec:local}.

\subsection{Blind probes and the birthday barrier}
\label{app:local-proofs}
\label{app:blind-probe-proofs}

We turn to the local models. The blind-probe bound reduces to the probability that the revealed subgraph contains a cycle.

\VertexProbe*

\begin{proof}[Proof of \Cref{thm:vertex-probe}]
Condition on fixed roots and take expectations afterward. On a forest, \Cref{lem:exact-expansion}(c) makes the conditional label laws identical, so $\TV\le\Pr(H[S]\text{ contains a cycle})$. Construct a multi-source BFS forest $F_0$ on $H[S]$, with vertex-disjoint trees $T_i$ rooted at the distinct $w_i$. For a non-tree edge $e=(u,v,j)$ inside $T_i$, the unique tree path between $u$ and $v$ closes a vertex-simple cycle. Bipartiteness makes $\distH(w_i,u)$ and $\distH(w_i,v)$ have opposite parity, so their sum is at most $2R-1$; hence the cycle has length at most $2R$, including a parallel $2$-cycle when applicable. Define $\mathcal S_R(H):=\bigcup_{\ell=1}^R\bigcup_{C\in\Cyc_\ell(H)}\bigcup_{v\in V(C)}\Ball(v,R)$, the vertices whose radius-$R$ balls meet a short cycle. By vertex-transitivity under independent part permutations and part exchange, every root $w$ satisfies $\Pr(w\in\mathcal S_R(H))=\E_H\abs{\mathcal S_R(H)}/(2n)$. Since $\abs{\mathcal S_R(H)}\le K^{R+1}\sum_{\ell=1}^R2\ell\abs{\Cyc_\ell(H)}$, a union bound over the $s$ roots gives the first term in the theorem.

Otherwise, contracting every $T_i$ to one vertex leaves a simple cycle on $k\ge2$ trees. Let its cross edges be $e_r=(b_r,a_{r+1})$, where $b_r\in T_{i_r}$ and $a_{r+1}\in T_{i_{r+1}}$. In each $T_{i_r}$, let $z_r:=\operatorname{lca}(a_r,b_r)$, let $P_r$ be the root-to-$z_r$ path of length $d_r\in[0,R]$, and let $S_r$ be the path from $z_r$ through $b_r,e_r,a_{r+1}$ to $z_{r+1}$ of length $L_r\in[1,2R+1]$. By the LCA property, the paths $P_r,z_r\to a_r,z_r\to b_r$ are edge-disjoint; different trees are vertex-disjoint and the cross edges are distinct. Thus all $2k$ path segments are edge-disjoint, and the whole witness has $\sum_r(d_r+L_r)$ edges.

There are at most $s^k$ ordered tree-index cycles. Dividing by the $2k$ dihedral symmetries is free in all cases, including $k=2$, because the two tree indices and the two cross edges are distinct; equivalently, this gives at most $s^k/(2k)$ rooted cycles up to rotation and direction. For each $P_r$, the root is fixed and bipartiteness fixes the part of every vertex along the path, so each of its $d_r$ free vertices has at most $n$ (not $2n$) choices; its count is therefore at most $n^{d_r}K^{d_r}(\alpha/n)^{d_r}$. For each $S_r$, its two endpoints are fixed, leaving $L_r-1$ free vertices, so its count is at most $n^{L_r-1}K^{L_r}(\alpha/n)^{L_r}$. Matching exposure bounds the whole witness by $(\alpha/n)^{\sum_r(d_r+L_r)}$. Summing over $d_r,L_r$ gives at most $(A_RB_R/n)^k$ witnesses per tree-index cycle. Therefore the cross-tree probability is at most
\[
  \sum_{k\ge2}\frac1{2k}\left(\frac{C_{\alpha,K,R}s}{n}\right)^k
  =\frac12\left[-\ln(1-C_{\alpha,K,R}s/n)-C_{\alpha,K,R}s/n\right].
\]
Adding the within-tree term proves the displayed bound. For $C_{\alpha,K,R}s/n\le1/2$, we also have $-\ln(1-z)-z\le z^2$ for $z=C_{\alpha,K,R}s/n$, so the cross term is $O(s^2/n^2)$. If $C_{\alpha,K,R}s/n>1/2$, the trivial bound $\TV\le1<4C_{\alpha,K,R}^2s^2/n^2=O(s^2/n^2)$ suffices. Thus the advantage is $O(s/n+s^2/n^2)$ for every $s$. If $s=o(n)$, both terms tend to zero, so constant advantage requires $s=\Omega(n)$.
\end{proof}

The radius-zero case allows an exact count of parallel $2$-cycles, which gives the constant-advantage statement.

\VertexProbeExact*

\begin{proof}[Proof of \Cref{cor:vertex-probe-exact}]
The expectation bound is the radius-zero specialization: a cycle uses $\ell$ distinct selected vertices in each part, has $2\ell$ descriptions, and exposure at most $(\alpha/n)^{2\ell}$. Using $(s_U)_\ell(s_V)_\ell\le(s^2/4)^\ell$ and evaluating the chromatic formula gives $\sum_{\ell\ge1}\mu_\ell x^\ell$.

For $s=\lfloor cn\rfloor$ split evenly, let $M_1:=\abs{\Cyc_1(H[S])}$ and $N:=\E_HM_1=s_Us_V\binom K2(m/n^2)^2=\Theta(c^2)$. The same pair calculation gives $\E_H[M_1^2]=N+N^2+O_{\alpha,K}(c^2n^{-1})$; in particular, $N^2/\E_H[M_1^2]=N/(1+N)-O_{\alpha,K}(n^{-1})$ uniformly for $c\in(0,2]$. Define $A$ to be the event that $M_1\ge1$ and the lexicographically least parallel $2$-cycle $C^*$ has character $+1$. Conditional on $H$, the probability is $0$ when $M_1=0$, $1/2$ under the null, and $(1+\rhoPar^2)/2$ under the planted law. Thus
\[
  \TV(\Pyes(O_S),\Pno(O_S))\ge\Pyes(A)-\Pno(A)=\frac{\rhoPar^2}{2}\Pr_H(M_1\ge1).
\]
Paley--Zygmund now gives
\[
  \Pr_H(M_1\ge1)\ge\frac{N^2}{\E_H[M_1^2]}=\frac{N}{1+N}-O(n^{-1}),
\]
which proves the stated constant lower bound.
\end{proof}

Adaptive queries choose roots from the history, so the next proof couples the two observation histories until the first cycle appears.

\AdaptiveProbe*

\begin{proof}[Proof of \Cref{thm:adaptive-probe}]
We couple the observation histories. Whenever the currently revealed graph is a forest, \Cref{lem:exact-expansion}(c) shows that all revealed labels have the same law under both hypotheses. The next support query has the same distribution under both, and if the enlarged graph remains a forest, its new labels again have the same law. Hence the observation histories have a coupling that coincides until the first cycle is revealed, and $\TV(\Pyes(\Pi_q),\Pno(\Pi_q))\le\Pr(H_q\text{ contains a cycle})$.

The support calculations below may be made under $\Pno$, whose labels are independent of $H$, so the revealed label history does not bias the unrevealed matchings. If the slot-$j$ edge of the queried vertex was already revealed, the query exposes nothing new and cannot close a cycle, so assume it is unrevealed. At round $t$ in slot $j$, at most $t-1$ opposite vertices have then been excluded in that slot: a same-side query in slot $j$ reveals at most one slot-$j$ edge and excludes its partner, an opposite-side query excludes the queried vertex itself whether or not it is matched, and earlier slots are independent matchings that exclude nothing in slot $j$. If the queried vertex is matched, its partner is uniform among at least $n-(t-1)$ remaining exchangeable opposite vertices by matching exchangeability. At most $(K+1)t$ vertices have been seen, including the current vertex and newly revealed neighbors. Thus the probability of closing a cycle in this slot is at most $(K+1)t/(n-(t-1))$. Since $t-1\le(K+1)q\le n/2$, this is at most $2(K+1)t/n$. Summing over all $K$ slots and $t\in[q]$ gives
\[
  \Pr(H_q\text{ contains a cycle})
  \le\sum_{t=1}^q\sum_{j=1}^K\frac{2(K+1)t}{n}
  =\frac{K(K+1)q(q+1)}n
  \le\frac{2K(K+1)q^2}{n}.
\]
The final assertion follows because $K$ is fixed.
\end{proof}

\subsection{The fixed-noise lower bound: posterior kernels}
\label{app:noisy-lower-proofs}

The kernel bound is applied on the girth event, where a truncated second-moment argument yields the logarithmic factor.

\AdaptiveNoisyLogBarrier*

\begin{proof}[Proof of \Cref{thm:adaptive-noisy-log-barrier}]
The case $\rhoPar=0$ is trivial because the two laws coincide, so assume $\rhoPar\in(0,1)$. Let $A:=A_{K,\rhoPar}$ be the constant of \Cref{lem:adaptive-kernel-bound}, let
\[
  c:=c_{K,\rhoPar}=\Bigl(\frac{\log(1/\rhoPar)}{64K(K+1)\log K\log A}\Bigr)^{1/2},
\]
and suppose $q\le c\sqrt{n\log n}$; the case $q=o(\sqrt{n\log n})$ is contained in this. We first bound the cycle rank and the short-cycle probability. Expose the $K$ slots of each query sequentially. At round $t$, a new partner is uniform among at least $n-(t-1)$ available opposite vertices by matching exchangeability. At most $(K+1)t$ vertices have been seen. Consequently, the conditional probability that a slot increases the cycle rank is at most $2(K+1)t/n$, whether or not previous cycles exist. Each slot increases the cycle rank by at most one. Thus $\beta_q$ is stochastically dominated by a sum of conditional Bernoulli variables whose parameters sum to
\begin{equation}
  \eta:=\frac{K(K+1)q(q+1)}n\le2K(K+1)c^2\log n,
  \qquad
  \E e^{\theta\beta_q}\le\exp((e^\theta-1)\eta)\quad(\theta\ge0).
  \label{eq:beta-mgf}
\end{equation}
The same bound holds under both label laws by the conditional support-transition argument in \Cref{lem:adaptive-kernel-bound}.

For the short-cycle event, consider the last revealed edge of a cycle of length at most $2L$. Immediately before its revelation, its new partner must be the endpoint of a revealed path of length at most $2L-1$ from the queried vertex. Bounded degree gives at most $\sum_{1\le r\le 2L-1}K^r\le K^{2L}$ such candidates ($r=0$ is excluded since a path starts at the queried vertex). Conditionally on $\mathcal F_{t-1}$, matching exchangeability bounds the probability that the new partner in a given slot is a prescribed available vertex by $2/n$ almost surely, and Step~1 of the proof of \Cref{lem:adaptive-kernel-bound} shows that the conditional law of $S_t$ given $\mathcal F_{t-1}$ is the same under $\Pyes$ and $\Pno$ (the law of $\mathcal F_{t-1}$ itself need not be, because the algorithm is label-adaptive). Taking the conditional expectation and union bounding over all $Kq$ slot exposures therefore gives, under either hypothesis,
\begin{equation}
  \Pr(\mathcal B_{q,L})\le\frac{2KqK^{2L}}n,
  \label{eq:short-cycle}
\end{equation}
where $\mathcal B_{q,L}$ is the event that $G_q$ contains a cycle of length at most $2L$.

Choose
\[
  L:=\left\lfloor\frac{\log n}{8\log K}\right\rfloor,
  \qquad b_n:=\log\log\log n,
  \qquad B:=\left\lceil C_0(\eta+b_n)\right\rceil,
\]
with $C_0:=2>e-1$. Then $K^{2L}\le n^{1/4}$ and \eqref{eq:short-cycle} is $O(n^{-1/4}\sqrt{\log n})=o(1)$. Applying \eqref{eq:beta-mgf} with $\theta=1$ gives, under both hypotheses,
\begin{equation}
  \Pr(\beta_q\ge B)
  \le \exp((e-1)\eta-B)
  \le \exp\bigl(-(C_0-(e-1))\eta-C_0b_n\bigr)
  \le(\log\log n)^{-C_0}\to0.
  \label{eq:beta-tail}
\end{equation}
Put $\mathcal G:=\mathcal G_{q,L,B}$. Both $P:=\Pyes(\Pi_q)$ and $Q:=\Pno(\Pi_q)$ therefore assign $\mathcal G^c$ probability $o(1)$. For the truncated second moment, $B+1\le C_0\eta+C_0b_n+2\le 2K(K+1)C_0c^2\log n+o(\log n)\le4K(K+1)C_0c^2\log n$ eventually, and, for all sufficiently large $n$ (since $4L=(\log n)/(2\log K)-O(1)$), $4L\log(1/\rhoPar)\ge\frac{\log(1/\rhoPar)}{4\log K}\log n$; hence, with $\varepsilon_n:=BA^{B+1}\rhoPar^{4L}$,
\begin{align*}
  \log\varepsilon_n
  &=\log B+(B+1)\log A-4L\log(1/\rhoPar)\\
  &\le\Bigl(4K(K+1)C_0c^2\log A-\frac{\log(1/\rhoPar)}{4\log K}\Bigr)\log n+o(\log n)
  =-\frac{\log(1/\rhoPar)}{8\log K}\log n+o(\log n),
\end{align*}
which tends to $-\infty$. Thus $\varepsilon_n\to0$. Writing $L_q=dP/dQ$, \Cref{lem:adaptive-kernel-bound} and Cauchy--Schwarz give
\begin{align*}
  \TV(P,Q)
  &\le \tfrac12\{P(\mathcal G^c)+Q(\mathcal G^c)\}
     +\tfrac12\sqrt{\E_Q[(L_q-1)^2\ind[\mathcal G]]},\\
  \E_Q[(L_q-1)^2\ind[\mathcal G]]
  &=\E_Q[L_q^2\ind[\mathcal G]]-2P(\mathcal G)+Q(\mathcal G)\\
  &\le e^{\varepsilon_n}-2P(\mathcal G)+Q(\mathcal G)\to0.
\end{align*}
The last expression is nonnegative and its upper limit is $1-2+1=0$. Thus $\TV(P,Q)\to0$. For a randomized algorithm, condition on its independent private randomness: the deterministic bounds are uniform over deterministic algorithms, so averaging them over the private randomness (by convexity of $\TV$) gives the same conclusion.

It remains to justify the constant. In the proof of \Cref{lem:adaptive-kernel-bound}, \eqref{eq:kernel-ratio} contributes $(1-\rhoPar)^{-2\beta_t}$ and the subset and forest counts contribute $\exp(O_K(\beta_t))$ on $\mathcal G_{t,L,B}$; hence one may take $A_{K,\rhoPar}=C_K(1-\rhoPar)^{-2}$ with $C_K\ge1$, so $\log A=\log C_K+2\log(1/(1-\rhoPar))=\Theta_K(\log(e/(1-\rhoPar)))$ uniformly in $\rhoPar\in(0,1)$ and $c_{K,\rhoPar}=\Theta_K\bigl(\sqrt{\log(1/\rhoPar)/\log(e/(1-\rhoPar))}\bigr)$. As $\rhoPar\uparrow1$, $\log(1/\rhoPar)\asymp1-\rhoPar$, so $c_{K,\rhoPar}^2\asymp_K(1-\rhoPar)/\log(1/(1-\rhoPar))\to0$; as $\rhoPar\downarrow0$, $c_{K,\rhoPar}=\Theta_K(\sqrt{\log(1/\rhoPar)})$. Since $\log(1/\rhoPar)/\log\kappa$ is the exponent $c$ of \Cref{sec:two-root-heuristic}, the constant is a function of $K$ and $c$ alone.
\end{proof}

\subsection{The sublinear detector and the endpoints}
\label{app:local-upper-proofs}

The lower bound is not tight without noise; the next proof builds the two-root exploration that attains the birthday scale at $\rhoPar=1$.

\AdaptiveNoiselessUpper*

\begin{proof}[Proof of \Cref{thm:adaptive-noiseless-upper}]
We first establish the exploration estimate used above. Take $q$ large and set $\varepsilon=\varepsilon_q:=1/\log q$, $p_-:=\alpha-\varepsilon$, $p_+:=\min(1,\alpha+\varepsilon)$, and $\nu_\pm:=(K-1)p_\pm$. For large $q$, $1<\nu_-<\nu_+\le K-1$. Grow a tree from a root, using all $K$ slots at the root and the $K-1$ non-parent slots at every other vertex. Let $\tau:=\min\{\text{generation }r\text{ is reached},\ Cq\text{ queries made}\}$, with $r$ and $C$ fixed below, and couple the exploration only up to $\tau$. The lower coupling counts only partners outside the set of discovered vertices. If a partner already lies in the tree being grown, the new edge closes a cycle; this is already a success event for the certificate rule at the end of the proof, so we may work on the event that no such collision occurs before generation $r$, on which the revealed graph is a tree and $Z_k\ge Z_k^-$ holds for all $k\le r$. Before $\tau$, at most $O(q)$ partners have been consumed and at most $O(q)$ vertices discovered, so whenever a slot is exposed, the conditional probability that its partner is new differs from $\alpha$ by $O_K(q/n)$. Since $q/n=o(\varepsilon_q)$ for $q=\Theta(\sqrt n)$, sequential exposure up to $\tau$ therefore gives two Galton--Watson couplings in which generation sizes are bounded below and above by offspring distributions $\mathrm{Bin}(K-1,p_-)$ and $\mathrm{Bin}(K-1,p_+)$, respectively, except that the root of the upper coupling has offspring $\mathrm{Bin}(K,p_+)$; this multiplies $\E W_r$ by at most $K/(K-1)$ and leaves it $O(q)$.

For a Galton--Watson tree with offspring mean $\nu>1$ and variance $\sigma^2$, let $Z_r$ be generation $r$ and $W_r:=\sum_{i<r}Z_i$. Then
\[
  \E Z_r=\nu^r,\qquad
  \Var Z_r=\frac{\sigma^2\nu^{r-1}(\nu^r-1)}{\nu-1}.
\]
Paley--Zygmund gives $\Pr(Z_r\ge\nu^r/2)\ge\nu^{2r}/(4\E Z_r^2)$, which has a positive limit as $r\to\infty$. Choose $r:=\lceil\log_{\nu_-}(4q)\rceil$. Applying this to the lower coupling gives $Z_r\ge2q$ with probability at least $2\zeta>0$, where $\zeta=\zeta(\alpha,K)$. For the upper coupling, $\log\nu_+/\log\nu_-=1+O(1/\log q)$, so $\nu_+^r=O(q)$ and hence $\E W_r=O(q)$. Markov with a sufficiently large constant threshold gives $W_r\le Cq$ with probability at least $1-\zeta$. Thus, with probability at least $\zeta$, the event $\{Z_r^-\ge2q\}\cap\{W_r^+\le Cq\}$ holds, and on it the exploration reaches generation $r$ with at least $2q$ frontier vertices before $Cq$ queries are made; hence $\tau$ is reached at generation $r$, and the coupling bounds are in force throughout.

Run this exploration from one root in each part; when growing the second tree, the $O(q)$ vertices discovered by the first are included in the discovered set, which changes each partner-new probability by only $O_K(q/n)$ and leaves both couplings in force. Sequential application gives a good event of probability at least $\zeta^2$ on which both trees have at most $Cq$ explored vertices and frontiers of size at least $2q$. The implementation may restart an exhausted tree at the least unseen vertex in its part; the lower bound already uses only the event that its initial exploration is good. Continue for $q$ further queries, alternating between the two frontiers. Each frontier then remains of size at least $q$. Both trees are grown to the same generation, so their frontiers lie in opposite parts of the bipartition. If a cross-tree edge already appeared during growth, the two trees are joined by a single edge and the next cross-tree edge closes a cycle; the domination below is unchanged.

The alternating phase never queries a vertex already incident to a revealed cross-tree edge: before a cycle closes there is at most one such vertex per frontier, so each queried vertex has $K-1$ unrevealed slots and each frontier keeps at least $q-1$ untouched vertices. This matters at $K=3$, where querying such an endpoint would leave a single unrevealed slot. Suppose the next queried vertex is in one tree and the other tree has untouched frontier $F$. For each vertex of $F$, only its parent slot is already known. If $J$ denotes the $K-1$ currently unrevealed slots of the queried vertex and $f_j$ is the number of available partners in $F$ in slot $j$, then of the $(K-1)|F|$ unrevealed slot incidences on $F$ at most $|F|$ fall outside $J$, namely in the queried vertex's parent slot, so
\[
  \sum_{j\in J}f_j\ge(K-1)|F|-|F|=(K-2)|F|\ge(K-2)(q-1)\ge\tfrac12(K-2)q.
\]
Sequentially exposing the slots and applying matching exchangeability at each step makes the probability of no cross-tree edge in this query at most $\prod_{j\in J}\bigl(1-(\alpha-O_K(q/n))f_j/n\bigr)\le\exp(-\tfrac14\alpha(K-2)q/n)$ for large $n$: conditional on the history, the queried vertex is matched in slot $j$ with probability $\alpha-O_K(q/n)$, and its partner is then uniform among at most $n$ remaining opposite vertices, of which $f_j$ lie in $F$. Here $f_j$ is evaluated at its exposure step and the displayed sum remains a lower bound. Thus each query produces a cross-tree edge with conditional probability at least $\mu_{\mathrm{cross}}q/n$ for some $\mu_{\mathrm{cross}}=\mu_{\mathrm{cross}}(\alpha,K)>0$; here $K\ge3$ is essential. Before the trees are connected, the first such edge joins them; after that, another such edge closes a cycle. If a cycle already appeared during growth, there is nothing further to prove.

The number of cross-tree edges therefore stochastically dominates a binomial count with $q$ trials and success probability $\mu_{\mathrm{cross}}q/n$. Its mean is at least $\lambda_{\mathrm{cross}}:=\mu_{\mathrm{cross}}q^2/n$. Choosing $q=\lceil c_0\sqrt n\rceil$ with $c_0$ large makes $\lambda_{\mathrm{cross}}\ge3$, and, since $p:=\mu_{\mathrm{cross}}q/n=o(1)$, the probability of fewer than two cross edges is at most $(1-p)^q+qp(1-p)^{q-1}\le(1+\lambda_{\mathrm{cross}}/(1-p))e^{-\lambda_{\mathrm{cross}}}\le7e^{-3}<3e^{-2}$ for large $n$. Consequently, the total $O(q)=O(\sqrt n)$ exploration reveals a cycle with probability at least $\zeta^2(1-3e^{-2})$, a positive constant.

Stop at the first revealed cycle, processing the $K$ newly revealed slots in the order $j=1,\dots,K$ within each query and stopping at the first slot that closes a cycle. Its final exposed label is uniform under $\Pno$ conditional on the preceding history, including the smaller slots of the same query, so its character is negative with probability $1/2$ under $\Pno$. At $\rhoPar=1$, every cycle has positive character under $\Pyes$. Outputting a negative-cycle certificate precisely when this first character is negative therefore gives the claimed constant null success probability and zero planted false-certificate probability.
\end{proof}

\AdaptiveNoisyUpper*

\begin{proof}[Proof of \Cref{thm:adaptive-noisy-upper}]
Recall $\kappa=\kap=\alpha(K-1)>1$ and put $c:=\log(1/\rhoPar)/\log\kappa\in(0,\tfrac14)$, so $\rhoPar=\kappa^{-c}$, and fix $\varepsilon\in(0,\tfrac12-2c)$ and $\varepsilon':=\varepsilon/2$, so that $2c+\varepsilon'<\tfrac12$ and $\log n\le n^{\varepsilon'}$ for large $n$. All constants below depend only on $\alpha,K$. The algorithm is label-blind: queries depend only on the revealed support, labels are stored unread, and a single test is performed at the end of the first successful run. Consequently the entire support exploration---including the harvested cycles, their lengths, and the run outcomes---is a function of $H$ alone, with the same law under $\Pyes$ and $\Pno$; only the final characters $\chi_i=\prod_{e\in C_i}Y_e$ depend on the hypothesis. We describe one run and bound its cost and its success probability conditionally on the past; the algorithm performs $n_{\mathrm{run}}:=\lceil C'\log n\rceil$ runs, each started at the least unqueried vertex of $U$ (which exists because the total number of queries is $o(n)$, see Step~6), applies the test below to the first successful run, and outputs $\NO$ if no run succeeds.

\emph{Parameters.}
Choose the integer $s=s(n)\ge1$ with $\kappa^{2s}\in[C_Kn,\kappa^2C_Kn)$, where $C_K\ge1$ is the constant fixed in Step~2, so that
\[
  \kappa^s\asymp\sqrt{C_Kn},
  \qquad
  \rhoPar^{-4s}=\kappa^{4cs}=(\kappa^s)^{4c}\asymp(C_Kn)^{2c}\asymp n^{2c},
\]
the last equivalence because $C_K$ is a constant and $2c>0$. Put
\[
  N_0:=\bigl\lceil40\rhoPar^{-4s-4}\log n\bigr\rceil\asymp n^{2c}\log n,
\]
and let $d\ge0$ be the integer with $\kappa^d\asymp n^{2c+\varepsilon'}$ chosen so that, in particular, $\kappa^{d+s}\asymp n^{1/2+2c+\varepsilon'}$; since $2c+\varepsilon'<\tfrac12$ we have $d\le s$ for large $n$ and, by \eqref{eq:noisy-upper-ratio} below, $\kappa^{2d}=o(\kappa^{2s})$ so this is consistent. The key ratios are
\begin{equation}
  \frac{\kappa^d}{N_0}\ \asymp\ \frac{n^{\varepsilon'}}{\log n}\ \longrightarrow\ \infty,
  \qquad
  \kappa^{d+s}\ \asymp\ n^{1/2+2c+\varepsilon'}.
  \label{eq:noisy-upper-ratio}
\end{equation}

\emph{The exploration within one run.}
\emph{(i) Skeleton.} Query a root $u_0\in U$ and grow a BFS tree from $u_0$ to depth $d$: the root exposes all $K$ slots, every other vertex the $K-1$ non-parent slots, and any edge whose partner is already discovered is recorded but \emph{ignored}---it is not a tree edge and its endpoint is not enqueued. Let $Z_d$ be the set of depth-$d$ tree vertices, in BFS order. If the skeleton exceeds $C_6\kappa^d$ vertices ($C_6$ is the constant of Step~0), abort the current run; together with the truncation of each $S_v$ below, this makes the per-run query bound of Step~6 deterministic.
\emph{(ii) Harvest.} For each $v\in Z_d$ in turn, grow $S_v$ from $v$ to depth $s$ using the $K-1$ non-parent slots, ignoring every edge whose partner is already discovered---in the skeleton, in an earlier subtree, or earlier in $S_v$ itself---so that $S_v$ is a tree and distinct subtrees have disjoint vertex sets. If an exposure during this growth creates a cycle inside $S_v$ (its partner lies in $S_v$), record that cycle as a successful harvest and stop $S_v$ at once; if $|S_v|>C\kappa^s$, abort $S_v$ without a cycle. Otherwise all non-parent slots of every depth-$s$ vertex $x_h$ are still unrevealed. Query $x_1,\dots,x_Z$ in order, exposing the unrevealed slots one at a time, and \emph{stop} $S_v$ at the first exposure whose partner is an already discovered depth-$(s+1)$ child of $S_v$ (a child of an earlier $x_h$, or of $x_i$ itself via another slot), recording the resulting cycle. Here a \emph{depth-$(s+1)$ child} means a newly discovered partner of some $x_h$ lying outside the skeleton, every earlier subtree (including their depth-$(s+1)$ layers) and $S_v$ itself, so that every recorded cycle lies inside $S_v$ plus its fresh depth-$(s+1)$ layer and is vertex-disjoint from all earlier subtrees; a partner that is not fresh is ignored and creates no cycle. If no such exposure occurs, stop $S_v$ without a cycle after at most $C\kappa^s$ depth-$s$ queries. The run succeeds iff it records at least $N_0$ cycles.

\emph{Step 0: depletion is negligible.}
During one run at most $C_2Q$ slot exposures are made, where $Q:=\lceil n^{1/2+2c+\varepsilon'}\rceil$ (Step~6), and over the $n_{\mathrm{run}}$ runs at most $R_n:=C_2n_{\mathrm{run}}Q$. In slot $j$, conditional on the revealed history, a vertex is matched with probability in $[\alpha-\delta_n,\alpha+\delta_n]$ and, if matched, its partner is uniform among the at least $n/2$ opposite vertices not yet excluded in slot $j$, where $\delta_n:=C_3R_n/n$; this is the matching exchangeability argument of the proof of \Cref{thm:adaptive-noiseless-upper}, since the number of slot-$j$ exposures bounds the number of matched vertices consumed in that slot. Since $n_{\mathrm{run}}Q\le n^{1/2+2c+\varepsilon}\log n$ and $2c+\varepsilon<\tfrac12$,
\[
  \delta_n=O\!\left(\frac{n_{\mathrm{run}}Q}{n}\right)=O\!\left(\frac{\log n}{n^{1/2-2c-\varepsilon}}\right)=o\!\left(\frac1{\log Q}\right).
  \label{eq:noisy-upper-depletion}
\]
Hence, with $\varepsilon_n:=1/\log Q$, the sequential exploration of any tree below is coupled between Galton--Watson trees with offspring laws $\mathrm{Bin}(K-1,\alpha\pm\varepsilon_n)$ (and $\mathrm{Bin}(K,\alpha+\varepsilon_n)$ at a root), exactly as in the proof of \Cref{thm:adaptive-noiseless-upper}: the lower coupling counts only partners outside the discovered set (an in-tree collision is ignored, which only shrinks the tree), while the upper coupling over-counts. We reuse the two estimates of that proof: for a Galton--Watson tree with offspring mean $\nu>1$ and variance $\sigma^2$, $\E Z_r=\nu^r$ and $\E Z_r^2=\nu^{2r}+\sigma^2\nu^{r-1}(\nu^r-1)/(\nu-1)$, so Paley--Zygmund gives, for the lower coupling with $\nu_-:=(K-1)(\alpha-\varepsilon_n)$,
\[
  \Pr\bigl(Z_r\ge\tfrac12\nu_-^r\bigr)\ \ge\ \frac{\nu_-^{2r}}{4\,\E Z_r^2}
  \ \ge\ \frac{1}{4\bigl(1+\sigma_-^2/(\nu_-(\nu_--1))\bigr)}
  \ \ge\ \zeta_1:=\frac{1}{4\bigl(1+\sigma^2/(\kappa(\kappa-1))\bigr)}
  \qquad(r\ge1),
  \label{eq:noisy-upper-pz}
\]
where $\sigma^2:=(K-1)\alpha(1-\alpha)$, since $\nu_-\le\kappa$ and $\nu_-\downarrow\kappa$; and for the upper coupling with $\nu_+:=(K-1)(\alpha+\varepsilon_n)$, $\E\sum_{i\le r}Z_i=O(\nu_+^r)$, so by Markov $\sum_{i\le r}Z_i\le C_6\nu_+^r$ with probability at least $1-\zeta_1/4$, for a constant $C_6=C_6(\alpha,K)$.

\emph{Step 1: the skeleton.}
Applying Step~0 to the skeleton tree, with $(\nu_-/\kappa)^d\ge1/2$ for large $n$,
\[
  \Pr\bigl(Z_d\ge\tfrac14\kappa^d\bigr)\ \ge\ \Pr\bigl(Z_d\ge\tfrac12\nu_-^d\bigr)\ \ge\ \zeta_1,
  \qquad
  \Pr\bigl(|T|\le C_6\kappa^d\bigr)\ \ge\ 1-\tfrac{\zeta_1}{4},
\]
where $T$ is the whole skeleton tree, whose size is at most $\sum_{i\le d}Z_i\le C_6\kappa^d$ on the second event. Hence $\mathcal S_k:=\{\kappa^d/4\le Z_d\le C_6\kappa^d\}$ has conditional probability at least $\zeta_{\mathrm{sk}}:=\zeta_1/4$ given the past, and on $\mathcal S_k$ the skeleton uses $O(\kappa^d)$ queries.

\emph{Step 2: harvesting one cycle per subtree.}
Fix $v\in Z_d$. By Step~0 applied conditionally on the past, with $(\nu_-/\kappa)^s\ge1/2$,
\[
  \Pr\bigl(Z:=Z_s^{(v)}\ge\tfrac18\kappa^s\mid\text{past}\bigr)\ \ge\ \zeta_2:=\frac{\zeta_1}{2},
  \qquad
  \Pr\bigl(|S_v|>C\kappa^s\mid\text{past}\bigr)\ \le\ \frac{\zeta_2}{4}
\]
for $C$ large enough. Since every slot of every vertex of $S_v$ at depth $<s$ has been revealed and the parts alternate, no partner of a depth-$s$ vertex $x_i$ can lie in $S_v$ at depth $\le s$; so the only way an exposure at $x_i$ hits $S_v$ is to hit a depth-$(s+1)$ child discovered at an earlier exposure, or to return a child of $x_i$ itself in another slot. The first case yields a cycle $x_i\to y\to x_h\to\cdots\to\mathrm{LCA}(x_i,x_h)\to\cdots\to x_i$ of length at most $2s+2$, the second a parallel $2$-cycle; both have length at most $2s+2$, lie entirely inside $S_v$, and stop $S_v$.

We bound the probability that no such exposure occurs. Condition on the history $\mathcal F_s$ after the depth-$s$ discovery, so that $S_v$, $Z$ and all slots at depth $<s$ are fixed; by construction no internal cycle was recorded during the growth of $S_v$, so the non-parent slots of every $x_h$ are unrevealed at this point. For $h\le Z$ let $c_h$ be the number of matched non-parent slots of $x_h$ whose partner is a fresh depth-$(s+1)$ child, $D_i:=\sum_{h<i}c_h$ the number of fresh children of $x_1,\dots,x_{i-1}$, and $z:=\sum_{h\le Z}c_h$. Let $\mathcal H_{i-1}$ be the history just before the slots of $x_i$ are exposed and let $A_i$ be the event that no slot of $x_i$ produces a cycle. If slot $j\ne\mathrm{par}(x_i)$ of $x_i$ is matched, its partner is uniform over the available opposite vertices, of which there are at most $n$, so it hits one of the $D_i$ existing children with conditional probability at least $(D_i-c_{ij})/n$, where $c_{ij}$ counts those children whose parent slot is $j$ (unavailable in slot $j$, since a slot is a matching). Since $D_i$ and $c_{ij}$ are $\mathcal H_{i-1}$-measurable and $\Pr(\text{slot }j\text{ matched}\mid\mathcal H_{i-1})\ge\alpha-\delta_n$, the conditional probability that no slot of $x_i$ produces a cycle is at most
\begin{equation}
  \prod_{j\ne\mathrm{par}(x_i)}\Bigl(1-(\alpha-\delta_n)\frac{D_i-c_{ij}}{n}\Bigr)
  \le\exp\Bigl(-\frac{\alpha-\delta_n}{n}\sum_{j\ne\mathrm{par}(x_i)}(D_i-c_{ij})\Bigr)
  \le e^{-\gamma D_i},
  \qquad \gamma:=\frac{(\alpha-\delta_n)(K-2)}{n},
  \label{eq:noisy-upper-B3}
\end{equation}
because $\sum_{j\ne\mathrm{par}(x_i)}c_{ij}=D_i-c_{i,\mathrm{par}}\le D_i$ with $K-1$ terms in the sum, so $\sum_{j\ne\mathrm{par}(x_i)}(D_i-c_{ij})=(K-1)D_i-(D_i-c_{i,\mathrm{par}})\ge(K-2)D_i$; this is where $K\ge3$ is essential. The events $A_i$ and the quantities $D_i$ are sequential, so we do not multiply conditional probabilities but use a supermartingale. Put $M_t:=\ind[\bigcap_{i\le t}A_i]\exp(\gamma\sum_{i\le t}D_i)$. Since $D_t$ and $\sum_{i\le t}D_i$ are $\mathcal H_{t-1}$-measurable,
\[
  \E[M_t\mid\mathcal H_{t-1}]
  =\ind\Bigl[\bigcap_{i<t}A_i\Bigr]e^{\gamma\sum_{i\le t}D_i}\,\Pr(A_t\mid\mathcal H_{t-1})
  \le M_{t-1},
\]
so $(M_t)_{t\ge0}$ is a nonnegative supermartingale and $\E[M_Z\mid\mathcal F_s]\le1$. On $\{\bigcap_{i\le Z}A_i\}\cap\{\sum_{i\le Z}D_i\ge T_0\}$ we have $M_Z\ge e^{\gamma T_0}$, so Markov's inequality gives
\begin{equation}
  \Pr\Bigl(\text{no cycle in }S_v\ \text{and}\ \textstyle\sum_{i\le Z}D_i\ge T_0\,\Big|\,\mathcal F_s\Bigr)\ \le\ e^{-\gamma T_0}.
  \label{eq:noisy-upper-allmiss}
\end{equation}
Since $D_i=\sum_{h<i}c_h$, we have $\sum_{i\le Z}D_i=\sum_{h\le Z}c_h(Z-h)$. The weights $Z-h$ decrease in $h$, so subject to $0\le c_h\le K-1$ and $\sum_{h\le Z}c_h=z$ this weighted sum is minimized by concentrating the mass on the \emph{last} indices: writing $z=(K-1)J+a$ with $J=\lfloor z/(K-1)\rfloor\le Z$ and $0\le a<K-1$, the minimum is attained at $c_h=K-1$ for $h=Z-J+1,\dots,Z$ and $c_{Z-J}=a$. Hence, for $z\ge4(K-1)$ (so $J\ge3$, $J-1\ge2J/3$ and $J\ge3z/(4(K-1))$),
\begin{equation}
  \sum_{i\le Z}D_i\ \ge\ \sum_{r=0}^{J-1}(K-1)r+aJ\ \ge\ \frac{(K-1)J(J-1)}{2}\ \ge\ \frac{(K-1)J^2}{3}\ \ge\ \frac{3z^2}{16(K-1)}\ \ge\ \frac{z^2}{8(K-1)}.
  \label{eq:noisy-upper-B5}
\end{equation}
By Step~0, $z$ stochastically dominates $\mathrm{Bin}(Z(K-1),\alpha-\delta_n)$, whose mean is $\kappa Z(1-o(1))$; Chernoff gives $\Pr(z<\kappa Z/2\mid\mathcal F_s)\le e^{-\kappa Z/64}$. On $Z\ge\kappa^s/8$ we have $z\ge\kappa Z/2\ge\kappa^{s+1}/16\ge4(K-1)$ for large $n$, and \eqref{eq:noisy-upper-B5} gives $T_0:=z^2/(8(K-1))\ge\kappa^2Z^2/(32(K-1))$; substituting this into \eqref{eq:noisy-upper-allmiss} yields
On $\mathcal G_Z:=\{Z\ge\kappa^s/8\}$ this gives
\[
  \Pr\bigl(\text{no cycle in }S_v,\ z\ge\tfrac{\kappa Z}{2}\mid\mathcal F_s\bigr)
  \ \le\ \exp\Bigl(-\frac{(\alpha-\delta_n)(K-2)\,\kappa^2Z^2}{32n(K-1)}\Bigr)
  \ \le\ \exp\Bigl(-\frac{\alpha^3(K-1)(K-2)C_K}{4096}\Bigr),
\]
using $\kappa^2=(K-1)^2\alpha^2$, $Z^2\ge\kappa^{2s}/64\ge C_Kn/64$, and $\alpha-\delta_n\ge\alpha/2$. Choose
\[
  C_K:=\max\Bigl\{1,\ \frac{4096\,(8\vee\log(8/\zeta_2))}{\alpha^3(K-1)(K-2)}\Bigr\},
\]
a constant depending only on $\alpha,K$, so that the exponent is at least $8\vee\log(8/\zeta_2)$. With $\mathcal E_{\mathrm{tree}}:=\{Z\ge\kappa^s/8,\ |S_v|\le C\kappa^s\}$, Step~0 gives $\Pr(\mathcal E_{\mathrm{tree}}\mid\text{past})\ge\zeta_2-\zeta_2/4=3\zeta_2/4$. If the leaf phase is reached and $\mathcal E_{\mathrm{tree}}\cap\{z\ge\kappa Z/2\}$ holds but no cycle is recorded, the preceding display applies, while $\Pr(z<\kappa Z/2,\ Z\ge\kappa^s/8\mid\text{past})\le e^{-\kappa^{s+1}/64}$; if the leaf phase is not reached, an internal cycle was recorded and $E_v$ holds. Consequently
\begin{equation}
  \Pr(E_v\mid\text{past})
  \ \ge\ \frac{3\zeta_2}{4}-e^{-8}-e^{-\kappa^{s+1}/64}
  \ \ge\ \frac{3\zeta_2}{4}-\frac{\zeta_2}{8}-\frac{\zeta_2}{8}
  \ \ge\ \frac{\zeta_2}{2}\ >\ p_K:=\frac{\zeta_2}{4},
  \label{eq:noisy-upper-pK}
\end{equation}
where $e^{-8}\le\zeta_2/8$ by the choice of $C_K$ and $e^{-\kappa^{s+1}/64}\le\zeta_2/8$ for large $n$ since $\kappa^{s+1}\to\infty$.

\emph{Step 3: many independent cycles per run.}
The events $E_v$ for $v\in Z_d$ are not independent, because the subtrees share the depleted matching. We argue by sequential conditioning: growing the subtrees in BFS order of $Z_d$, the bound \eqref{eq:noisy-upper-pK} holds conditionally on the entire past (the earlier subtrees are part of ``past''), and the constant $p_K$ is uniform. Hence the number $N$ of recorded cycles stochastically dominates a binomial random variable $\mathrm{Bin}(Z_d,p_K)$: by induction on the BFS order, the conditional probability that the $i$-th subtree yields a cycle given all previous outcomes is at least $p_K$, and a standard coupling (draw an independent uniform $U_i$ for each subtree and declare success if $U_i\le p_K$ on the success event, extended monotonically) gives the domination. In particular, conditionally on $\mathcal S_k$,
\[
  N\ \succeq\ \mathrm{Bin}\bigl(\lceil\kappa^d/4\rceil,p_K\bigr),
  \qquad
  \E[N\mid\mathcal S_k]\ \ge\ \frac{p_K\kappa^d}{4}\ \ge\ \frac{p_K}{4}\cdot\frac{N_0n^{\varepsilon'}}{\log n},
\]
by \eqref{eq:noisy-upper-ratio}. Chernoff's inequality for the lower tail (valid since $\E[N\mid\mathcal S_k]\to\infty$) gives
\[
  \Pr\bigl(N<N_0\mid\mathcal S_k\bigr)\ \le\ \Pr\bigl(N<\tfrac14\E[N\mid\mathcal S_k]\mid\mathcal S_k\bigr)
  \ \le\ e^{-\E[N\mid\mathcal S_k]/8}\ =\ \exp\bigl(-\Omega(n^{\varepsilon'}/\log n)\bigr)\ =:\ \pi_n\ \to\ 0.
  \label{eq:noisy-upper-N}
\]
Recorded cycles lie inside single subtrees, and distinct subtrees have disjoint vertex sets, so the cycles $C_1,\dots,C_N$ are vertex-disjoint; in particular they are edge-disjoint. Let $S:=\sum_{i\le N}\rhoPar^{|C_i|}$ and $T:=\sum_{i\le N}\chi_i$. Conditional on $H$, under $\Pno$ the labels are independent uniform signs, so $(\chi_i)$ are i.i.d.\ Rademacher and $\E[T\mid H]=0$, $\Var(T\mid H)=N$. Under $\Pyes$, the labels on \emph{disjoint} edge sets are still dependent through the vertex signs, but characters of vertex-disjoint cycles are independent: $\E[\chi_i\mid H,\sigma]=\prod_{e\in C_i}\rhoPar\sigma_u\sigma_v=\rhoPar^{|C_i|}\prod_{v\in C_i}\sigma_v^{2}=\rhoPar^{|C_i|}$ since every vertex of a cycle has even degree, so $\E[\chi_i\mid H]=\rhoPar^{|C_i|}$; and for $i\ne j$ the cycles share no vertex, so $\chi_i$ and $\chi_j$ are functions of disjoint sets of labels and independent given $H$ (the signs are independent across vertices and the edge noise is independent across edges). Consequently
\[
  \E_{\YES}[T\mid H]=S,
  \qquad
  \Var_{\YES}(T\mid H)=\sum_{i\le N}(1-\rhoPar^{2|C_i|})\ \le\ N,
  \label{eq:noisy-upper-moments}
\]
and the pair $(N,S,T)$ has the same conditional law given $H$ under both hypotheses only through the characters; $(N,S)$ and the cycles themselves are $H$-measurable.

\emph{Step 4: the test.}
On a successful run ($N\ge N_0$) output $\YES$ iff $T\ge S/2$. Under $\Pyes$, Chebyshev and \eqref{eq:noisy-upper-moments} give
\[
  \Pyes\bigl(T<S/2\mid H\bigr)\ \le\ \frac{4\Var(T\mid H)}{S^2}\ \le\ \frac{4N}{S^2}\ \le\ \frac{4}{N\rhoPar^{4s+4}}\ \le\ \frac{1}{10\log n},
\]
because $|C_i|\le 2s+2$ so $S\ge N\rhoPar^{2s+2}$, and $N\ge N_0\ge40\rhoPar^{-4s-4}\log n$. Under $\Pno$, $T$ is a sum of $N$ i.i.d.\ Rademacher variables conditionally on $H$, so Hoeffding's inequality $\Pr(T\ge t\mid H)\le\exp(-t^2/(2N))$ at $t=S/2$ gives
\[
  \Pno\bigl(T\ge S/2\mid H\bigr)\ \le\ \exp\Bigl(-\frac{S^2}{8N}\Bigr)\ \le\ \exp\Bigl(-\frac{N\rhoPar^{4s+4}}{8}\Bigr)\ \le\ \exp\bigl(-5\log n\bigr)\ =\ n^{-5},
\]
using $N\ge N_0\ge40\rhoPar^{-4s-4}\log n$. Both bounds are deterministic functions of $H$ on the successful event, so they hold conditionally on any $H$-measurable event.

\emph{Step 5: repetition.}
Let $\mathcal A$ be the event that the run succeeds ($N\ge N_0$), and let $\mathrm{acc}$ be the event that the final test outputs $\YES$ on the first successful run (or that some run succeeds, for the $\Pno$ bound). By Steps~1--3, conditionally on the past,
\[
  \Pr(\mathcal A\mid\text{past})\ \ge\ \Pr(\mathcal S_k\mid\text{past})\,(1-\pi_n)\ \ge\ \tfrac{\zeta_{\mathrm{sk}}}{2}\ =:\ p_{\mathrm{run}}\ >\ 0
\]
for large $n$. The runs are started at the least unqueried vertex, so each run's conditional success probability given the past is at least $p_{\mathrm{run}}$; by induction, $\Pr(\text{all }n_{\mathrm{run}}\text{ runs fail})\le(1-p_{\mathrm{run}})^{n_{\mathrm{run}}}\le n^{-3}$ with $n_{\mathrm{run}}:=\lceil(3/p_{\mathrm{run}})\log n\rceil$ (this is where $C'$ in the definition of $n_{\mathrm{run}}$ is fixed). Under $\Pyes$, the test errs only if all runs fail or the first successful run has $T<S/2$; by Steps~3--4 and the conditional nature of the bounds,
\[
  \Pyes(\mathrm{Out}=\NO)\ \le\ n^{-3}+\frac{1}{10\log n}\ \to\ 0.
\]
Under $\Pno$, the exploration is label-blind, so the probability that some run succeeds is at most $n_{\mathrm{run}}$ times the conditional success probability of a run; on a successful run the test accepts with probability at most $n^{-5}$ by Step~4, and outside successful runs the algorithm outputs $\NO$. Hence
\[
  \Pno(\mathrm{Out}=\YES)\ \le\ n_{\mathrm{run}}\cdot n^{-5}\ \le\ n^{-4},
\]
where we used that the acceptance events are conditionally bounded by $n^{-5}$ given $H$ and we simply took expectations (no independence between runs is needed). Combining, $\TV(\Pyes(\mathrm{Out}),\Pno(\mathrm{Out}))\ge1-n^{-3}-n^{-4}-1/(10\log n)\to1$.

\emph{Step 6: cost.}
The skeleton uses at most $C_6\kappa^{d+1}/(\kappa-1)=O(\kappa^d)$ queries. Each subtree uses at most $C\kappa^{s+1}/(\kappa-1)=O(\kappa^s)$ queries, and there are $|Z_d|\le C_6\kappa^d$ subtrees, so one run uses at most $C_2\kappa^{d+s}$ queries for a constant $C_2=C_2(\alpha,K)$. Since $\kappa^{d+s}\asymp n^{1/2+2c+\varepsilon'}=n^{1/2+2c+\varepsilon}/n^{\varepsilon'}$ and $\log n\le n^{\varepsilon'}$, the total over $n_{\mathrm{run}}=O(\log n)$ runs is at most
\[
  C_2n_{\mathrm{run}}\kappa^{d+s}\ \le\ n^{1/2+2c+\varepsilon},
\]
which also justifies the bound $R_n\le C_2n_{\mathrm{run}}Q$ used in Step~0 (with $Q$ the displayed total budget) and guarantees that fresh roots exist in $U$, because $n_{\mathrm{run}}Q=o(n)$. This completes the proof.

\end{proof}

For $K=2$ the two matchings form a partial permutation, and before any cycle closes every revealed component is a path; the next proof derives the linear adaptive-query bound from this.

\TwoPerfectQuery*

\begin{proof}[Proof of \Cref{thm:two-perfect-query}]
The upper bound uses at most $2n$ queries to reveal the full support and labels, after which the centralized likelihood-ratio test applies: for $\kap\rhoPar^2>1$ its error tends to zero by \Cref{thm:centralized-positive}; for $\kap\rhoPar^2=1$ the same holds by \Cref{thm:critical-detection}; and for $\kap\rhoPar^2<1$ it has constant asymptotic advantage by \Cref{thm:sharp-subcritical}, nondegenerate here because $\Var(W)=\Bchi(\alpha,2,\rhoPar)=(1-\alpha^2\rhoPar^4)^{-1}-1>0$ for $\rhoPar>0$, so $\liminf_n\TV=\tfrac12\E\abs{W-1}>0$. For the lower bound, direct the first matching from $U$ to $V$ and the second from $V$ to $U$. This gives a partial permutation on $U$, whose components are precisely the paths and cycles of $H$; the perfect-matching case reduces to the permutation representation from \Cref{thm:perfect-two-matchings}. Until a cycle is completed, every revealed component is a path (including isolated vertices). A query at an interior vertex reveals nothing new. A query at a path endpoint can join two paths, but it can close a cycle only if it reveals the unique edge joining the two endpoints of the same path; if the queried vertex is isolated, a cycle closes only if its two slots return the same opposite vertex, whose conditional probability is at most $1/(n-t)$ and is also covered by $2/(n-t)$. At time $t<n$, matching exchangeability makes the conditional probability of this event at most $2/(n-t)$; the factor two also covers the two directions in which the current path may be presented. Consequently, the probability of any cycle completion by time $q$ is at most
\[
  \sum_{t=0}^{q-1}\frac{2}{n-t}\le\frac{2q}{n-q}.
\]
On the event of no completed cycle, the revealed graph is a forest. \Cref{lem:exact-expansion}(c) then makes the planted and null label laws identical. Thus total variation is at most $2q/(n-q)$, which tends to zero when $q=o(n)$. Randomized algorithms are handled by conditioning on their independent randomness.
\end{proof}

The vanishing-noise window follows from the two preceding proofs by tracking which constants depend on $\rhoPar$.

\NoiseWindow*

\begin{proof}[Proof of \Cref{cor:noise-window}]
Let $\rhoPar=\rhoPar_n\uparrow1$ and write $A_n:=A_{K,\rhoPar_n}$ for the constant of \Cref{lem:adaptive-kernel-bound}, which the proof of \Cref{thm:adaptive-noisy-log-barrier} allows us to take as $A_n=C_K(1-\rhoPar_n)^{-2}$, so that $\log A_n\asymp_K\log(1/(1-\rhoPar_n))=:\Lambda_n$. Then $c_n^2\asymp_K(1-\rhoPar_n)/\Lambda_n$ and $1-\rhoPar_n\asymp\log(1/\rhoPar_n)=:\ell_n$.

\emph{Part (a).}
Repeat the proof of \Cref{thm:adaptive-noisy-log-barrier} verbatim with $c=c_n$ and $q\le c_n\sqrt{n\log n}$, with one change: the truncation level $b_n$ is no longer $\log\log\log n$ but
\[
  b_n:=\sqrt{\frac{X_n}{\Lambda_n}},\qquad X_n:=\frac{\ell_n\log n}{\log K},
\]
so that $b_n\to\infty$ and $b_n\Lambda_n=o(X_n)$ by the hypothesis $(1-\rhoPar_n)\log n/\Lambda_n\to\infty$, since $\ell_n\asymp1-\rhoPar_n$. The short-cycle bound \eqref{eq:short-cycle} is $\rhoPar$-free: with $L=\lfloor\log n/(8\log K)\rfloor$ it is $O(n^{-1/4}\sqrt{\log n})=o(1)$. The cycle-rank tail \eqref{eq:beta-tail} holds verbatim with the new $b_n$: with $B=\lceil C_0(\eta+b_n)\rceil$ and $\eta\le2K(K+1)c_n^2\log n$,
\[
  \Pr(\beta_q\ge B)\le\exp\bigl(-(C_0-(e-1))\eta-C_0b_n\bigr)\le e^{-C_0b_n}\longrightarrow0.
\]
It remains to show that the truncated second moment exponent $\varepsilon_n:=BA_n^{B+1}\rhoPar_n^{4L}$ tends to zero. Since $b_n\to\infty$, we have $B+1\le2C_0(\eta+b_n)$ for large $n$, and $\log A_n\asymp_K\Lambda_n$. By the proof of \Cref{thm:adaptive-noisy-log-barrier}, the constant $c_{K,\rhoPar}$ is chosen so that $4K(K+1)C_0c_{K,\rhoPar}^2\log A_{K,\rhoPar}\le\log(1/\rhoPar)/(8\log K)$; applying this at $\rhoPar=\rhoPar_n$, where $\log(1/\rhoPar_n)=\ell_n$,
\[
  2C_0\eta\log A_n\ \le\ 4K(K+1)C_0c_n^2\log n\cdot\log A_n\ \le\ \frac{\ell_n\log n}{8\log K}\ =\ \frac{X_n}{8}.
\]
Moreover $2C_0b_n\log A_n=O_K(b_n\Lambda_n)=o(X_n)$, and $\log B=O(\log(\eta+b_n))=o(X_n)$ because $\eta=O_K(c_n^2\log n)=O_K(X_n/\Lambda_n)=o(X_n)$ and $\log X_n=o(X_n)$. Since $L=\lfloor\log n/(8\log K)\rfloor$ gives $4L\ell_n\ge X_n/2-O(\ell_n)$, altogether
\[
  \log\varepsilon_n\ \le\ \log B+(B+1)\log A_n-4L\ell_n\ \le\ -\tfrac{3X_n}{8}+o(X_n)\ \longrightarrow\ -\infty,
\]
so $\varepsilon_n\to0$ and the proof of \Cref{thm:adaptive-noisy-log-barrier} gives $\TV\to0$ for every deterministic adaptive algorithm with $q_n\le c_n\sqrt{n\log n}$; randomized algorithms are handled by conditioning. The displayed lower bound on $q_n$ is the same statement, and it is $\omega(\sqrt n)$ iff $c_n\sqrt{\log n}\to\infty$ iff $(1-\rhoPar_n)\log n/\Lambda_n\to\infty$; for $1-\rhoPar_n=(\log\log n)^{1+\delta}/\log n$ one has $\Lambda_n\asymp\log\log n$ and the ratio is $\asymp(\log\log n)^{\delta}\to\infty$.

\emph{Part (b).}
The exploration of \Cref{thm:adaptive-noiseless-upper} uses only the support: its queries depend on revealed slots alone and its success event is a function of $H$. Hence its success probability $\zeta^2(1-3e^{-2})$ is the same under $\Pyes$ and $\Pno$, and by construction the first cycle $C$ is found with at most $q=\Theta_{\alpha,K}(\sqrt n)$ queries. Its length is bounded by $4r+2$ where $r=\lceil\log_{\nu_-}(4q)\rceil$, so $|C|\le C''_{\alpha,K}\log n$ for a constant $C''$. Define the test $f:=\chi_C$ if a cycle is found, and an independent fair Rademacher coin if none is found, so that $\E_{\NO}[f]=0$ exactly (under $\Pno$ the coin is fair and $\E[\chi_C\mid H]=0$). Under $\Pyes$,
\[
  \E_{\YES}[f]\ \ge\ \zeta^2(1-3e^{-2})\,\rhoPar_n^{\,|C|}\ \ge\ \zeta^2(1-3e^{-2})\,\rhoPar_n^{\,C''\log n}
  \ \ge\ \zeta^2(1-3e^{-2})\,e^{-2C''c_0}\ =:\ a(c_0)\ >\ 0,
\]
using $\log\rhoPar_n\ge-2(1-\rhoPar_n)$ for $\rhoPar_n\ge1/2$ and $1-\rhoPar_n\le c_0/\log n$. Since $f\in\{\pm1\}$, $\TV\ge\tfrac12\E_{\YES}[f]-\tfrac12\E_{\NO}[f]=\tfrac12a(c_0)$, a constant advantage. Together with \Cref{thm:adaptive-probe} (whose $\rhoPar$-free constant already gives $\Omega_K(\sqrt n)$), this gives $\Theta(\sqrt n)$.

\emph{Part (c).}
Fix $\varepsilon\in(0,\tfrac12)$ and write $\gamma_n:=\log(1/\rhoPar_n)/\log\kap$ for the exponent of \Cref{thm:adaptive-noisy-upper}; this is \emph{not} the constant $c_n$ of part~(a), and $\gamma_n\to0$ as $\rhoPar_n\uparrow1$. Once $n$ is large enough that $\gamma_n\le\varepsilon/4$, \Cref{thm:adaptive-noisy-upper} applies with slack $\varepsilon/2<\tfrac12-2\gamma_n$ (note $\gamma_n<1/4$ also forces $\kap\rhoPar_n^4=\kappa^{1-4\gamma_n}>1$) and gives $\TV\to1$ with at most $n^{1/2+2\gamma_n+\varepsilon/2}\le n^{1/2+\varepsilon}$ queries. All constants in that theorem depend only on $\alpha,K$, so the convergence is uniform along the sequence.
\end{proof}